\documentclass[%
 reprint,
 amsmath,amssymb,
 aps,
 prb,
 floatfix,
 superscriptaddress,
]{revtex4-2}

\usepackage{graphicx}
\usepackage{dcolumn}
\usepackage{booktabs}
\usepackage{bm}
\usepackage[colorlinks,citecolor=blue]{hyperref}
\usepackage[export]{adjustbox}
\usepackage{longtable}
\usepackage{physics}
\usepackage{extarrows}
\usepackage{xcolor}

\hypersetup{
 colorlinks=true,
 linkcolor=magenta,
 filecolor=magenta,
 urlcolor=magenta,
 pdftitle={Lattice Model Construction of 4+1D Interacting Fermionic Symmetry-Protected Topological Phases: Towards a Complete Classification},
 pdfsubject={Decorated-domain-wall construction and fermionic obstruction formulas},
 pdfkeywords={fermionic SPT, Majorana chains, p+ip, Cartan-Adem, group cohomology}
}

\let\relsmile\smile
\renewcommand{\smile}{\mathord{\relsmile}}

\begin{document}
\setcounter{secnumdepth}{3}

\title{Lattice Model Construction of 4+1D Interacting Fermionic Symmetry-Protected Topological Phases: Towards a Complete Classification}

\author{Xing-Yu Ren}
\affiliation{Department of Physics, The Chinese University of Hong Kong, Shatin, New Territories, Hong Kong, China}
\author{Yu-An Chen}
\email{yuanchen@pku.edu.cn}
\affiliation{International Center for Quantum Materials, School of Physics, Peking University, Beijing 100871, China}
\author{Qing-Rui Wang}
\email{wangqr@mail.tsinghua.edu.cn}
\affiliation{Yau Mathematical Sciences Center, Tsinghua University, Beijing 100084, China}
\author{Zheng-Cheng Gu}
\email{zcgu@phy.cuhk.edu.hk}
\affiliation{Department of Physics, The Chinese University of Hong Kong, Shatin, New Territories, Hong Kong, China}

\date{\today}

\begin{abstract}
Fermionic symmetry-protected topological (FSPT) phases exhibit a rich interplay between symmetry and interactions, which can both reduce free-fermion classifications and give rise to intrinsically interacting phases with no free-fermion counterparts.
Over the past decade, a large class of interacting FSPT phases has been constructed within the fluctuating decorated domain-wall framework, in which lower-dimensional invertible fermionic states decorate symmetry domain walls and their junctions.
In this paper, we generalize this construction to $4+1$D FSPT phases protected by general discrete internal symmetries, including anti-unitary symmetries.
There are four layers: $p+ip$ superconductors, Majorana chains and complex fermions decorated on the domain walls, and the bosonic symmetry-protected topological phases.
For each layer we derive the explicit obstruction function, which tells us whether the decoration can be extended to a consistent RG fixed-point wave function.
The obstruction functions of the Majorana chain layer, and the first two obstruction functions of the $p+ip$ layer, are obtained by explicit physical lattice calculations, while the last obstruction function of the $p+ip$ layer is obtained by a mathematical cochain construction.
As applications, we compute the classification for several unitary symmetries, including non-Abelian ones.
Through anomaly inflow, our construction also provides lattice representatives of $3+1$D fermionic 't Hooft anomalies.
Moreover, gauging finite unitary symmetries turns these FSPT phases into $4+1$D topological orders, which can be used as the generalized symmetry input to study generic $3+1$D conformal field theories.
\end{abstract}

\maketitle

\tableofcontents

\section{Introduction}

Symmetry-protected topological (SPT) phases are short-range entangled states that cannot be connected to a trivial product state by symmetric local unitary transformations~\cite{gu2009tensor,Chen2010}.
For bosonic systems, group cohomology provides fixed-point wave functions and exactly solvable models for a large class of SPT phases in any dimension~\cite{Chen_2012,chen2011symmetry}.
The nontrivial bulk is reflected by the anomalous boundary, so the classification of SPT phases is also a classification of the 't Hooft anomalies one dimension lower~\cite{levin2012braiding,vishwanath2012physics,wen2013classifying}.

For fermionic systems, the story is much more complicated, because interactions can change the free-fermion classification.
For example, Fidkowski and Kitaev showed that eight copies of the Majorana chain can be connected to a trivial state by interactions, so the free-fermion classification $\mathbb Z$ reduces to $\mathbb Z_8$~\cite{fidkowski2009effects,fidkowski2010topological,turner2010topological}.
Similarly, the $3+1$D time-reversal invariant topological superconductors are reduced to $\mathbb Z_{16}$~\cite{fidkowski2013non,metlitski2014interaction,Kitaev2015Talk}, and such reductions also appear in other symmetry classes~\cite{you2014symmetry,morimoto2015breakdown}.
On the other hand, interactions can also give rise to new phases that have no free-fermion counterpart~\cite{wang2013classification,wang2014interacting}, including intrinsically fermionic phases which can not be obtained by stacking free-fermion states and bosonic SPT states~\cite{Wang_2017}.
Therefore, a complete classification of interacting fermionic SPT (FSPT) phases requires a genuinely many-body construction~\cite{chen2018free}.

The decorated domain wall picture provides such a construction~\cite{Chen2014}.
Roughly speaking, we decorate lower-dimensional invertible states on the symmetry domain walls and their intersections, and then let the domain walls fluctuate to restore the symmetry.
The Gu--Wen supercohomology theory decorates complex fermions and takes their fermion signs into account~\cite{gu2012symmetry}.
By further decorating Majorana chains on the domain walls, where the spin structure controls the fermion parity, Wang and Gu constructed general fixed-point wave functions of FSPT phases up to $3+1$D~\cite{tarantino2016discrete,wang2017exactly,Wang2018,Wang2020}.
Ref.~\cite{ren2023stacking} derived the stacking group structure up to $2+1$D, including anti-unitary symmetries, and Ref.~\cite{ning2025classification} computed the Majorana chain phase for general discrete symmetries in $3+1$D, with applications to interacting topological crystalline superconductors.
Mathematically, this construction coincides with the Atiyah--Hirzebruch spectral sequence (AHSS)~\cite{Kitaev2015Talk,Gaiotto2019,shiozaki2018generalized,wang2021domain}: each layer must be compatible with the lower layers, and the \textit{obstruction functions} play the role of the differentials.
Note that a decoration passing the first obstruction may still be obstructed by the later ones, which depend on how the earlier obstructions are canceled.
Also, an obstructed decoration in one lower dimension can trivialize some decoration data, so the trivializations should be considered as well~\cite{Wang2020,wang2018anomalous}.

In this paper, we generalize the above construction to $4+1$D.
The most important new ingredient is the $p+ip$ superconductor layer.
For a finite unitary symmetry, the $p+ip$ decoration in $3+1$D is absent since $H^1(G_b,\mathbb Z)=0$~\cite{ning2025classification}.
However, in $4+1$D the $p+ip$ decoration is described by $H^2(G_b,\mathbb Z)$, which can be nontrivial even for finite unitary symmetries.
So the layers of $p+ip$ superconductors contribute essentially to the classification.
Each layer carries chiral Majorana modes on its boundary~\cite{read1999paired}, and gapping these modes couples the $p+ip$ layer to the Majorana chain and complex fermion layers.
Anti-unitary symmetries reverse the chirality of the layers and complex conjugate the amplitudes, which should be taken into account throughout the construction.

Four spatial dimensions are also physically interesting.
Through anomaly inflow, a $4+1$D FSPT bulk describes a symmetry anomaly of its $3+1$D boundary~\cite{wen2013classifying,freed2012relative,witten2015fermion}.
So our classification provides bulk data for $3+1$D anomalous symmetries, including the discrete symmetries of chiral gauge theories and the Standard Model~\cite{hsieh2018discrete,WangWanYou2022StandardModel,putrov2023categorical}.
Such anomalies also constrain generic $3+1$D conformal field theories (CFTs) with these symmetries.
For example, some anomalies forbid a symmetric gapped ground state, so a boundary preserving the symmetry must be gapless~\cite{crdova2019anomaly,crdova2019anomalyconstraints}.
Moreover, gauging a finite unitary symmetry turns the FSPT bulk into a $4+1$D topological order, and the $3+1$D theories with the anomalous symmetry can be viewed as its boundaries~\cite{kong2020algebraic,ChatterjeeWen2023,apruzzi2021symmetry,freed2022topological}.
Based on this picture, Hung and collaborators constructed CFT partition functions from the state sum of such a topological order on a triangulation~\cite{chen2022cft,ji2024simplex,cheng2026discretising}.
So our fixed-point wave functions, after gauging, provide the explicit $4+1$D input for studying $3+1$D fermionic CFTs.

The main results of this paper are the explicit obstruction functions for all four layers, including the mixed contributions between different layers.
The Majorana chain layer and the first two obstruction functions of the $p+ip$ layer are derived from explicit physical lattice calculations.
The last obstruction function of the $p+ip$ layer is obtained by a mathematical cochain construction based on the Cartan formula and the Adem relation.
Once the symmetry data are given, all these equations can be solved by computer.

The rest of the paper is organized as follows.
We first review the previous results and summarize our results in the remaining part of this section.
In Sec.~\ref{sec:setup}, we introduce the degrees of freedom of the lattice model and the basic tools of Majorana pairings.
In Sec.~\ref{sec:classification}, we derive the obstruction functions without the $p+ip$ decoration.
In Sec.~\ref{sec:pip}, we add the $p+ip$ decoration, gap its boundary modes by mass terms, and derive its first two obstruction functions by counting the effective Majorana zero modes; some details are left to Appendix~\ref{app:pip_physical}.
In Sec.~\ref{app:obstruction-construction}, we explain how the obstruction functions are written as mathematical cochain formulas, including the last obstruction function of the $p+ip$ layer, and the complete derivation is given in Appendix~\ref{app:construction-details}.
Examples are given in Sec.~\ref{sec:examples}, and we summarize in Sec.~\ref{sec:discussion}.

\subsection{Review of previous results}
\label{sec:intro-review}

We give a brief review of the previous results obtained under this theoretical framework of domain wall decoration construction for interacting FSPT protected by internal discrete symmetries in Refs.~\cite{Wang2018,Wang2020,ren2023stacking,ning2025classification,Ren3DFSPT2026}.

\subsubsection{Symmetry data and cochain operations}
\label{sec:intro_notation}

Because fermion parity symmetry $\mathbb Z_2^{f}$ is distinct in fermionic systems, the fermionic symmetry $G_f$ is specified by
\begin{equation}
 G_f=(G_b,\omega_2,s_1),
 \label{eq:intro_symmetry_data}
\end{equation}
where $G_b=G_f/\mathbb Z_2^f$ is the bosonic quotient of the total fermionic symmetry $G_f$ by fermion parity, which fits into the short exact sequence
\begin{equation}
1 \rightarrow \mathbb Z_{2}^{f} \rightarrow G_{f} \rightarrow G_{b} \rightarrow 1.
\end{equation}
The above short exact sequence is characterized by an extension $\omega_2 \in H^2(G_b, \mathbb Z_2)$, which is a cocycle that records the fermion-parity sign in composing two symmetry operations. The value $s_1(g)=0$ or $1$ distinguishes a unitary or anti-unitary group element, and it is a 1-cocycle in $H^1(G_b, \mathbb Z_2)$. For technical reasons, we only consider the case where the group $G_b$ is a finite group, and the crystalline FSPT involving spatial symmetries~\cite{Else2018,Debray2021} is not considered in this paper. An anti-unitary element reverses the sign of an integer $p+ip$ decoration and complex conjugates a $U(1)$ phase. We denote these coefficient groups by $\mathbb Z_T$ and $U(1)_T$, where the subscript $T$ indicates the action specified by $s_1$. We identify $U(1)$ with $\mathbb R/\mathbb Z$ through $x\mapsto \mathrm{e}^{2\pi \mathrm{i} x}$, so a phase can be written either multiplicatively as $\mathrm{e}^{2\pi \mathrm{i} x}$ or additively as $x\bmod 1$. For example, the phases $-1$ and $\pm \mathrm{i}$ are written additively as $\frac12$ and $\pm\frac14$.

We use the same symbol $\nu_k$ for a $U(1)_T$-valued $k$-cochain in both multiplicative and additive notation. When written additively, all equations for $\nu_k$ are understood \mbox{\textit{modulo one}}. In what follows, we generally omit $(\mathrm{mod}\mkern6mu 1)$ at the end of such equations.

In additive notation, the twisted coboundary of a cochain $x$ with values in $U(1)_T$ or $\mathbb Z_T$ is
\begin{align}
 \mathrm{d}_{s_1}x&=\mathrm{d}x-2s_1\smile x.
 \label{eq:intro_twisted_differential}
\end{align}
Here $\mathrm{d}$ and $\smile$ are untwisted, and $s_1$ is lifted to the integer values $0,1$. The extra term vanishes modulo two, so we simply write $\mathrm{d}$ for $\mathbb Z_2$-valued cochains. For an inhomogeneous $q$-cochain $x$, the anti-unitary symmetry twists only the first term of the coboundary. It becomes $(-1)^{s_1(g_1)}x(g_2,\ldots,g_{q+1})$, which equals $[1-2s_1(g_1)]x(g_2,\ldots,g_{q+1})$. In terms of the cup product, this is $x(g_2,\ldots,g_{q+1})-2(s_1\smile x)(g_1,\ldots,g_{q+1})$, giving Eq.~\eqref{eq:intro_twisted_differential}.

We now turn to the cochain products that appear in the classification equations. The cup product $\smile$ and the higher cup product $\smile_1$ are evaluated on a simplex by a simple \textit{cutting rule}, which also defines the more general \textit{May--Steenrod products} (or \textit{word products}) used below~\cite{Steen1974,may1972geometry,BergerFresse2004,KaufmannMedinaMardones2021}. Let us first look at the simplest example, the cup product $x\smile y$ of a $p$-cochain $x$ and a $q$-cochain $y$, which is denoted by the word $12$. Here the letters of a word label the inputs rather than the vertices: the letter $1$ stands for the first input $x$, and the letter $2$ for the second input $y$. The word $12$ means that we cut the ordered vertices $0,1,\ldots,p+q$ of the simplex into two consecutive pieces $0\cdots p$ and $p\cdots p+q$ (the two pieces share the vertex $p$), and give the first piece to the input $1$, namely $x$, and the second piece to the input $2$, namely $y$. Then $x$ and $y$ are evaluated on their own vertices, namely $(x\smile y)(0\cdots p+q)=x(0\cdots p)\,y(p\cdots p+q)$. Next, the cup-1 product $a\smile_1b$ of two 2-cochains $a$ and $b$ is denoted by the word $121$, where again the letter $1$ stands for $a$ and the letter $2$ for $b$. It means that we cut the vertices $0123$ into three consecutive pieces and give them to $a$, $b$ and $a$ in order, namely $a$ gets the first and the third pieces, and $b$ gets the middle piece. Then $a$ is evaluated on the vertices of its two pieces put together. Since $a$ and $b$ are 2-cochains, each of them must get exactly three vertices, so there are only two ways to cut: $0\,|\,012\,|\,23$, where $a$ gets $0$ and $23$, namely $023$, and $b$ gets $012$; and $01\,|\,123\,|\,3$, where $a$ gets $013$ and $b$ gets $123$. Summing over the two cuts modulo two, we get
\begin{align}
 (a\smile_1b)(0123)
 &=a(023)b(012)+a(013)b(123).
 \label{eq:app-ca-cup1-simplex-expansion}
\end{align}
In general, a word tells us how many pieces we cut and which input each piece is given to, and we sum over all the cuts such that every input gets the right number of vertices. We emphasize again that the letters of a word only label the inputs, and they have nothing to do with the labels $0,1,2,\ldots$ of the vertices. Note that a piece can be a single vertex, and if an input gets a repeated vertex like $33$, this term is zero. The higher cup product $\smile_i$ is just the alternating word $1212\cdots$ with $i+2$ digits.

Words with more inputs will appear in the obstruction functions below. For example, the word $123134$ has four inputs, two 2-cochains $a,b$ and two 1-cochains $c,d$, labeled by the letters $1,2,3,4$, respectively. On $\langle01234\rangle$, the cut $0\,|\,012\,|\,2\,|\,23\,|\,3\,|\,34$ gives $a$ the vertices $023$, $b$ the vertices $012$, $c$ the vertices $23$ and $d$ the vertices $34$, while the only other possible cut $01\,|\,123\,|\,3\,|\,3\,|\,3\,|\,34$ gives $c$ the repeated vertex $33$ and vanishes. So we have
\begingroup
\thinmuskip=1mu
\begin{align}
 \smile_{123134}(a,b,c,d)(01234)&=a(023)\,b(012)\,c(23)\,d(34).
 \label{eq:intro-word-123134}
\end{align}
\endgroup
Note that equal cochains in different slots are still regarded as different inputs, e.g., $\smile_{123134}(\omega_2,\omega_2,n_1,n_1)$ in Eq.~\eqref{eq:intro-O4-gamma-corrected} means $a=b=\omega_2$ and $c=d=n_1$. The cup product and the higher cup products are given in Appendices~\ref{app:ca-aw-twisted} and \ref{app:ca-higher-cups} (with their integer-valued versions in Appendix~\ref{app:ca-signed-cups}), and the precise definition of the word products is given in Appendix~\ref{app:ca-may-steenrod}.

The formulas reviewed below are taken from the references given in each case. Some previous papers write them in different forms, and after matching the conventions, we have checked that they agree with ours up to coboundaries, see Appendix~\ref{app:previous-papers}.

\subsubsection{\texorpdfstring{$1+1$D}{1+1D} FSPT classification}

In the supercohomology framework, the classification of $1+1$D interacting FSPT (more precisely, \textit{fermionic invertible symmetric states}) protected by internal discrete symmetry $G_f = (G_b, \omega_2, s_1)$ is characterized by a triplet $(n_0,n_1,\nu_2)$~\cite{ren2023stacking} (see also Refs.~\cite{bultinck2016fermionic,turzillo2017fermionic}):
\begin{enumerate}
\item $n_0 \in C^0(G_b, \mathbb Z_2)$ is the Majorana chain index of the $1+1$D bulk~\cite{kitaev2000unpaired, fidkowski2010topological};
\item $n_1 \in C^1(G_b, \mathbb Z_2)$ represents the $0+1$D complex fermion decoration;
\item $\nu_2 \in C^2(G_b, U(1)_T)$ represents the $1+1$D bosonic SPT phase.
\end{enumerate}
We use the term \textit{fermionic invertible symmetric states} to include the case $n_0=1$, in which the bulk remains in the nontrivial Majorana chain phase even when we retain only fermion parity. For $n_0=0$, the pair $(n_1,\nu_2)$ describes an FSPT state. The triplet $(n_0,n_1,\nu_2)$ must satisfy the following conditions:
\begin{align}
 \mathrm{d}n_0&=0 \pmod{2},
 \label{eq:intro-1d-majorana}\\
 \mathrm{d}n_1&=\omega_2\smile n_0 \pmod{2},
 \label{eq:intro-1d-complex}\\
 \mathrm{d}_{s_1}\nu_2&=\frac12\big[\omega_2\smile n_1+\mathrm{d}n_1\smile_1\mathrm{d}n_1+\mathrm{d}n_1\smile n_1+s_1\smile \mathrm{d}n_1\big].
 \label{eq:intro-1d-bosonic}
\end{align}

\subsubsection{\texorpdfstring{$2+1$D}{2+1D} FSPT classification}
\label{sec:intro-2d-classification}

In the supercohomology framework, the classification of $2+1$D interacting FSPT (more precisely, \textit{fermionic invertible symmetric states}) protected by internal discrete symmetry $G_f = (G_b, \omega_2, s_1)$ is characterized by a quadruplet $(n_0,n_1,n_2,\nu_3)$~\cite{Wang2020,ning2025classification} (see also Refs.~\cite{cheng2015classification,barkeshli2021classification}):
\begin{enumerate}
\item $n_0 \in C^0(G_b, \mathbb Z_T)$ represents the $2+1$D $p+ip$ superconductor decoration~\cite{read1999paired,kitaev2005anyons};
\item $n_1 \in C^1(G_b, \mathbb Z_2)$ represents the $1+1$D Majorana chain decoration;
\item $n_2 \in C^2(G_b, \mathbb Z_2)$ represents the $0+1$D complex fermion decoration;
\item $\nu_3 \in C^3(G_b, U(1)_T)$ represents the $2+1$D bosonic SPT phase.
\end{enumerate}
As in $1+1$D, a state with $n_0\neq0$ is a fermionic invertible symmetric state, while for $n_0=0$ the triplet $(n_1,n_2,\nu_3)$ describes an FSPT state. The quadruplet $(n_0,n_1,n_2,\nu_3)$ must satisfy the following conditions:
\begin{align}
 \mathrm{d}_{s_1}n_0&=0,
 \label{eq:intro-2d-pip}\\
 \mathrm{d}n_1&=\omega_2\smile n_0 \pmod{2},
 \label{eq:intro-2d-majorana}\\
 \mathrm{d}n_2&=\mathcal{O}_3=\mathcal O_3^\gamma+\mathcal O_3^\psi \pmod{2},
 \label{eq:intro-2d-complex}\\
 \mathrm{d}_{s_1}\nu_3&=\mathcal{O}_4=\mathcal{O}^{c}_4+\mathcal{O}^{c\gamma}_4+\mathcal{O}^{\gamma}_4+\mathcal{O}^{\psi}_4.
 \label{eq:intro-2d-phase}
\end{align}
For odd $n_0$, $\omega_2$ is a coboundary by Eq.~\eqref{eq:intro-2d-majorana}, and we choose $\omega_2=0$.
The obstruction function $\mathcal O_3$ can be divided into 2 parts:
\begin{enumerate}
\item $\mathcal O_3^\gamma$ comes from the Majorana chains~\cite{Wang2020},
\begin{equation}
\mathcal O_3^\gamma=\omega_2\smile n_1+s_1\smile n_1\smile n_1.
 \label{eq:intro-2d-O3-gamma}
\end{equation}
\item $\mathcal O_3^\psi$ comes from the $p+ip$ layers~\cite{Wang2020,barkeshli2021classification},
\begin{equation}
\mathcal O_3^\psi=\lfloor n_0/2\rfloor\,\omega_2\smile_1\omega_2,
 \label{eq:intro-2d-O3-psi}
\end{equation}
where $\lfloor x\rfloor$ is the floor function.
\end{enumerate}

The obstruction function $\mathcal O_4$ can be divided into 4 parts:
\begin{enumerate}
\item $\mathcal{O}^{c}_4$ comes from the anti-commutation relation between complex fermions and the symmetry transformation of complex fermions as
\begin{equation}
\mathcal{O}^{c}_4
 =\frac12\big[\omega_2n_2+n_2\smile n_2
   +\mathrm{d}n_2\smile_1n_2\big].
 \label{eq:O4-c-fixed}
\end{equation}
\item $\mathcal{O}^{c\gamma}_4$ comes from the anti-commutation relation between complex fermions and Majorana fermions as
\begin{equation}
\mathcal{O}^{c\gamma}_4
 =\frac12\big[\mathrm{d}n_2\smile_2\mathcal O_3^\gamma\big].
 \label{eq:O4-cgamma-fixed}
\end{equation}
\item $\mathcal{O}^{\gamma}_4$ is the pure Majorana phase (the symmetry transformations of Majorana fermions are also contained here), which takes the form
\begin{widetext}
\begin{equation}
\begin{aligned}
\mathcal{O}^\gamma_4(n_1)={}&\frac12\big[
 \smile_{123134}(\omega_2,\omega_2,n_1,n_1)
 +(\omega_2n_1)\smile_2(s_1[\beta n_1]_2)
 +(\omega_2\smile_1s_1)[\beta n_1]_2+s_1(s_1+n_1)[\beta n_1]_2\big]\\
&+\frac14\big[{\omega_2} \beta n_1+{s_1}\,{n_1}\,\beta n_1\big].
\end{aligned}
 \label{eq:intro-O4-gamma-corrected}
\end{equation}
\end{widetext}
\item $\mathcal{O}^{\psi}_4$ comes from the $p+ip$ layers~\cite{kitaev2005anyons,barkeshli2021classification} as
\begin{equation}
\mathcal{O}^{\psi}_4=\frac{n_0}{16}\,\mathfrak P(\omega_2),
 \label{eq:O4-psi}
\end{equation}
where $\mathfrak P(\omega_2)$ is the Pontryagin square of $\omega_2$ taking the integer values $0,1$,
\begin{equation}
\mathfrak P(\omega_2)=\omega_2\omega_2+\omega_2\smile_1\mathrm{d}\omega_2.
 \label{eq:intro-pontryagin}
\end{equation}
\end{enumerate}
Here we write $xy\equiv x\smile y$ for short, $[x]_2\in\{0,1\}$ is $x$ modulo two, $\beta n_1=\mathrm{d}n_1/2=n_1^2$ is computed with the integer differential, and the word product $\smile_{123134}$ is evaluated by Eq.~\eqref{eq:intro-word-123134}. Note that the four parts are not closed separately, while their sum is, i.e., $\mathrm d_{s_1} \mathcal{O}_4 = 0$.

\subsubsection{\texorpdfstring{$3+1$D}{3+1D} FSPT classification}

In the supercohomology framework, the classification of $3+1$D interacting FSPT protected by internal discrete symmetry $G_f = (G_b, \omega_2, s_1)$ is characterized by a quadruplet $(n_1,n_2,n_3,\nu_4)$~\cite{Wang2018,Wang2020,ning2025classification}:
\begin{enumerate}
\item $n_1 \in C^1(G_b, \mathbb Z_T)$ represents the $2+1$D $p+ip$ superconductor decoration;
\item $n_2 \in C^2(G_b, \mathbb Z_2)$ represents the $1+1$D Majorana chain decoration;
\item $n_3 \in C^3(G_b, \mathbb Z_2)$ represents the $0+1$D complex fermion decoration;
\item $\nu_4 \in C^4(G_b, U(1)_T)$ represents the $3+1$D bosonic SPT phase.
\end{enumerate}
The quadruplet $(n_1,n_2,n_3,\nu_4)$ must satisfy the following conditions:
\begin{align}
 \mathrm{d}_{s_1}n_1&=0,
 \label{eq:intro-3d-integer}\\
 \mathrm{d}n_2&=\mathcal{O}_3=\widetilde{\omega}_2[n_1]_2 \pmod{2},
 \label{eq:intro-3d-first}\\
 \mathrm{d}n_3&=\mathcal{O}_4=\mathcal{O}_4^\gamma+\mathcal{O}_4^{\gamma\psi}+\mathcal{O}_4^\psi \pmod{2},
 \label{eq:intro-3d-parity}\\
 \mathrm{d}_{s_1}\nu_4&=\mathcal O_5=\mathcal O_5^c\!+\!\mathcal O_5^{c\gamma}\!+\!\mathcal O_5^{c\psi}
 \!+\!\mathcal O_5^\gamma\!+\!\mathcal O_5^{\gamma\psi}\!+\!\mathcal O_5^\psi.
 \label{eq:intro-3d-bosonic}
\end{align}
Here 
\begin{equation}
\widetilde{\omega}_2=\omega_2+s_1\smile s_1\pmod{2}
\label{eq:pip_physical_frame}
\end{equation}
is the sign carried by the boundary modes of the $p+ip$ layers, which will be explained in Sec.~\ref{sec:symmetry-transformations}.
The obstruction function $\mathcal O_4$ can be divided into 3 parts:
\begin{enumerate}
\item $\mathcal O_4^\gamma$ comes from the Majorana chains,
\begin{equation}
\mathcal{O}_4^\gamma=n_2^2+s_1(n_2\smile_1n_2)+\omega_2n_2.
 \label{eq:intro-pip-gamma-1}
\end{equation}
\item $\mathcal O_4^{\gamma\psi}$ comes from the exchange between the Majorana chains and the boundary modes of the $p+ip$ layers,
\begin{equation}
\mathcal{O}_4^{\gamma\psi}=\mathrm{d}n_2\smile_1n_2+s_1(n_2\smile_2\mathrm{d}n_2).
 \label{eq:intro-pip-mixed-1}
\end{equation}
Note that $\mathrm{d}n_2=\widetilde{\omega}_2[n_1]_2$ need not vanish.
\item $\mathcal O_4^\psi$ comes from the $p+ip$ layers themselves,
\begin{widetext}
\begin{equation}
\begin{gathered}
{\mathcal{O}^\psi_4}=\zeta_{2,1}({\widetilde{\omega}_2},{[n_{1}]_2})+({\widetilde{\omega}_2}\smile_1{\widetilde{\omega}_2}+{s_1}{\widetilde{\omega}_2}){\bigl[\lfloor n_{1}/2\rfloor\bigr]_2}
+\big[({\widetilde{\omega}_2}\smile_1{\widetilde{\omega}_2})\smile_1{s_1}+{s_1}({s_1}\smile_1{\widetilde{\omega}_2})\big]{[n_{1}]_2},\\
\zeta_{2,1}({\widetilde{\omega}_2},{[n_{1}]_2})(01234)={\widetilde{\omega}_2}(012){\widetilde{\omega}_2}(023){[n_{1}]_2}(23){[n_{1}]_2}(34).
\end{gathered}
 \label{eq:intro-pip-pure-1}
\end{equation}
\end{widetext}
where the floor function is taken before reducing modulo two, also for negative integers.
\end{enumerate}
For $n_1=0$, the last two parts vanish and we come back to the fermion parity condition of the Majorana chains alone.

For the bosonic layer, the obstruction function $\mathcal O_5$ in Eq.~\eqref{eq:intro-3d-bosonic} can be divided into 6 parts.
For $n_1=0$, the last three parts $\mathcal O_5^{c\psi}$, $\mathcal O_5^{\gamma\psi}$ and $\mathcal O_5^\psi$ vanish, and the first three parts are derived in Ref.~\cite{ning2025classification}:
\begin{enumerate}
\item $\mathcal{O}^{c}_5[n_3]$ comes from the anti-commutation relation between complex fermions and the symmetry transformation of complex fermions as
\begin{equation}
\mathcal{O}^{c}_5[n_3] = \frac12\big[\omega_2n_3 + n_3 \smile_1 n_3 + \mathrm{d}n_3 \smile_2 n_3\big] .
\end{equation}
\item $\mathcal{O}^{c\gamma}_5[\mathrm{d}n_3]$ comes from the anti-commutation relation between complex fermions and Majorana fermions as
\begin{equation}
\mathcal{O}^{c\gamma}_5[\mathrm{d}n_3] = \frac12\big[\mathrm{d}n_3 \smile_3 \mathrm{d}n_3\big] .
\end{equation}
\item $\mathcal{O}^{\gamma}_5[n_2]$ is the pure Majorana phase involved in the superfusion hexagon equation (the symmetry transformations of Majorana fermions are also contained here), which takes the form
\begin{widetext}
\begin{equation}
\begin{aligned}
\mathcal{O}_5^\gamma
={}&\frac12\Big[
 \zeta_{2,2}(\omega_2,n_2)+\mathcal X_5(n_2)
 +(n_2^2)\smile_3(\omega_2n_2)
 +(n_2^2)\smile_3(s_1[\beta^-n_2]_2)
 +(\omega_2n_2)\smile_3(s_1[\beta^-n_2]_2)\\
&\qquad+\zeta_{1,3}(s_1,[\beta^-n_2]_2)
 +(\omega_2\smile_1s_1)[\beta^-n_2]_2
 +s_1n_2^2\Big]
 +\frac14\Big[
 \omega_2\beta^-n_2
 +(\beta^-n_2)\smile_1(\beta^-n_2)
 +s_1^2(\beta^-n_2+[\beta^-n_2]_2)\Big].
\end{aligned}
 \label{eq:intro-3d-gamma-shared}
\end{equation}
\begin{equation}
\mathcal X_5(x)=\bigl(\smile_{1213243}
 +\smile_{1213431}+\smile_{1232141}
 +\smile_{1234321}\bigr)(x,x,x,x).
 \label{eq:intro-3d-Adem-shared}
\end{equation}
\begin{equation}
\zeta_{2,2}(x,y)=\smile_{1231343}(x,x,y,y),\qquad
\zeta_{1,3}(x,y)=\smile_{1231434}(x,x,y,y).
 \label{eq:intro-3d-Cartan-shared}
\end{equation}
\end{widetext}
Here $\zeta_{2,2}$ and $\zeta_{1,3}$ are the Cartan cochains and $\mathcal X_5$ is the Adem cochain, which will be explained in Sec.~\ref{app:ca-primitives}.
For a $\mathbb Z_2$-valued cochain $x$ that need not be closed, we use the integer carry
\begin{equation}
 \beta^-x=\frac{\mathrm{d}x-[\mathrm{d}x]_2}{2},
 \label{eq:intro_open_carry}
\end{equation}
where $\mathrm{d}x$ is evaluated over the integers.
For $n_1=0$ we have $\mathrm{d}n_2=0$, so $\beta^- n_2=\beta n_2=\mathrm{d}n_2/2$.
\end{enumerate}
For nonzero $n_1$, $\mathcal O_5^c$ and $\mathcal O_5^\gamma$ keep the above forms, where now $\beta^-n_2\neq\beta n_2$, while $\mathcal O_5^{c\gamma}=\tfrac12(\mathcal O_4^\gamma+\mathcal O_4^{\gamma\psi})\smile_3(\mathcal O_4^\gamma+\mathcal O_4^{\gamma\psi})$, namely $\mathrm{d}n_3$ is replaced by its Majorana part. The last three parts $\mathcal O_5^{c\psi}$, $\mathcal O_5^{\gamma\psi}$ and $\mathcal O_5^\psi$ involve the $p+ip$ layers. Similar to the $p+ip$ parts of the $4+1$D bosonic obstruction function in Sec.~\ref{subsec:pip-phase-4d}, they contain long tables rather than nice formulas, so we give them in our GitHub repository~\cite{RenFSPTAHSS}.

\subsection{Summary of results}
\label{sec:intro-summary}

\subsubsection{\texorpdfstring{$4+1$D}{4+1D} FSPT classification}

The classification of $4+1$D interacting FSPT protected by internal discrete symmetry $G_f = (G_b, \omega_2, s_1)$ is characterized by a quadruplet $(n_2,n_3,n_4,\nu_5)$:
\begin{enumerate}
\item $n_2 \in C^2(G_b, \mathbb Z_T)$ represents the $2+1$D $p+ip$ superconductor decoration;
\item $n_3 \in C^3(G_b, \mathbb Z_2)$ represents the $1+1$D Majorana chain decoration;
\item $n_4 \in C^4(G_b, \mathbb Z_2)$ represents the $0+1$D complex fermion decoration;
\item $\nu_5 \in C^5(G_b, U(1)_T)$ represents the $4+1$D bosonic SPT phase.
\end{enumerate}
For clarity, in this summary we only show the formulas for unitary symmetries ($s_1=0$, so that $\widetilde\omega_2=\omega_2$), while the general $\omega_2$ is kept.
The formulas with anti-unitary symmetries are derived in the main text.
The quadruplet $(n_2,n_3,n_4,\nu_5)$ must satisfy the following conditions:
\begin{align}
 \mathrm{d}n_2&=0,
 \label{eq:intro-4d-integer}\\
 \mathrm{d}n_3&=\mathcal O_4=[n_2]_2^2+\omega_2[n_2]_2 \pmod{2},
 \label{eq:intro-4d-first}\\
 \mathrm{d}n_4&=\mathcal O_5=\mathcal O_5^\gamma+\mathcal O_5^{\gamma\psi}+\mathcal O_5^\psi \pmod{2},
 \label{eq:intro-4d-parity}\\
 \mathrm{d}\nu_5&=\mathcal O_6=\mathcal O_6^c+\mathcal O_6^{c\gamma}+\mathcal O_6^{c\psi}
 +\mathcal O_6^\gamma+\mathcal O_6^{\gamma\psi}+\mathcal O_6^\psi.
 \label{eq:intro-4d-phase}
\end{align}
The first equation says that the chiral Majorana modes on the boundaries of the $p+ip$ layers can be gapped.
The second one says that no Majorana zero mode is left unpaired, and the third one is the fermion parity conservation.
The last one comes from the superfusion heptagon equation.

The obstruction function $\mathcal O_5$ can be divided into 3 parts:
\begin{enumerate}
\item $\mathcal O_5^\gamma$ is the fermion parity change of the Majorana chains,
\begin{equation}
 \mathcal O_5^\gamma=n_3\smile_1n_3+\omega_2n_3.
 \label{eq:intro-pip-gamma-2}
\end{equation}
\item $\mathcal O_5^{\gamma\psi}$ comes from the exchange between the ends of the Majorana chains and the effective Majorana zero modes of the $p+ip$ layers,
\begin{equation}
 \mathcal O_5^{\gamma\psi}=\mathrm{d}n_3\smile_2n_3.
 \label{eq:intro-pip-mixed-2}
\end{equation}
\item $\mathcal O_5^\psi$ is the fermion parity change of the effective Majorana zero modes themselves,
\begin{widetext}
\begin{equation}
 \mathcal O_5^\psi=\zeta_{2,2}([n_2]_2,[n_2]_2)
 +\zeta_{2,2}(\omega_2,[n_2]_2)
 +[n_2]_2^2\smile_3(\omega_2[n_2]_2)
 +\bigl[\lfloor n_2/2\rfloor\bigr]_2([n_2]_2\smile_1[n_2]_2)
 +(\omega_2\smile_1\omega_2)\bigl[\lfloor n_2/2\rfloor\bigr]_2.
 \label{eq:intro-pip-pure-2}
\end{equation}
\begin{equation}
 \zeta_{2,2}(x,y)(012345)=\smile_{1231343}(x,x,y,y)(012345)=x(023)\,x(012)\,y(235)\,y(345).
 \label{eq:intro-zeta22-value}
\end{equation}
\end{widetext}
\end{enumerate}
Here $\zeta_{2,2}$ is the Cartan cochain, whose value comes from the single surviving cut $0\,|\,012\,|\,2\,|\,23\,|\,3\,|\,345\,|\,5$ of the word $1231343$ (see the cutting rule in Sec.~\ref{sec:intro_notation}).
These two obstruction functions $\mathcal O_4$ and $\mathcal O_5$ are obtained by counting the effective Majorana zero modes and the fermion parity change in Sec.~\ref{sec:pip}.

The obstruction function $\mathcal O_6$ can be divided into 6 parts.
The first two parts come from the anti-commutation relations of the complex fermions, among themselves and with the Majorana fermions:
\begin{equation}
 \mathcal O_6^c=\frac12\bigl[
 \omega_2n_4+n_4\smile_2n_4
 +\mathrm{d}n_4\smile_3n_4\bigr],
 \label{eq:intro-4d-O6-c}
\end{equation}
\begin{equation}
 \mathcal O_6^{c\gamma}=\frac12\bigl[\mathcal O_5^\gamma+\mathcal O_5^{\gamma\psi}\bigr]
 \smile_4\bigl[\mathcal O_5^\gamma+\mathcal O_5^{\gamma\psi}\bigr].
 \label{eq:intro-4d-O6-cgamma}
\end{equation}
The third part is the pure Majorana phase,
\begin{widetext}
\begin{equation}
 \mathcal O_6^\gamma
 =\frac12\Bigl[\zeta_{2,3}(\omega_2,n_3)+\mathcal X_6(n_3)
 +(n_3\smile_1n_3)\smile_4(\omega_2n_3)\Bigr]
 -\frac14\Bigl[\omega_2\beta^-n_3+(\beta^-n_3)\smile_2(\beta^-n_3)\Bigr].
 \label{eq:intro-4d-O6-gamma}
\end{equation}
\begin{equation}
 \zeta_{2,3}(x,y)=\smile_{12313434}(x,x,y,y),
 \label{eq:intro-zeta23}
\end{equation}
\begin{equation}
\begin{aligned}
\mathcal X_6(x)
={}&\big(\smile_{1213243142}
 +\smile_{1213431412}
 +\smile_{1232431421}
 +\smile_{1234314212}\big)(x,x,x,x)\\
&+(\mathrm{Sq}^1x)\smile_2(\mathrm{Sq}^1x),
\qquad x\in C^3(G_b,\mathbb Z_2).
\end{aligned}
 \label{eq:app-ca-x3}
\end{equation}
\end{widetext}
Here $\zeta_{2,3}$ is the Cartan cochain and $\mathcal X_6$ is the Adem cochain, which will be explained in Sec.~\ref{app:ca-primitives}, and the carry $\beta^-n_3$ is defined in Eq.~\eqref{eq:intro_open_carry}. In $\mathcal X_6$, $\mathrm{Sq}^1x=x\smile_2x+x\smile_3\mathrm{d}x$ is the Steenrod square of $x$, which is just $x\smile_2x$ when $x$ is closed. Note that this formula does not require $\mathrm{d}n_3=0$.

The last three parts $\mathcal O_6^{c\psi}$, $\mathcal O_6^{\gamma\psi}$ and $\mathcal O_6^\psi$ involve the $p+ip$ layers, and their unitary restrictions are given in Eqs.~\eqref{eq:4d_O6_cpsi}, \eqref{eq:4d_O6_gammapsi} and \eqref{eq:pip-phase-pure6}, respectively.
Different from $\mathcal O_4$ and $\mathcal O_5$, these $p+ip$ parts of $\mathcal O_6$ are obtained by mathematical principles rather than a physical lattice calculation.

\subsubsection{Summary of examples}

\begin{table}[t]
\caption{Classification of $4+1$D FSPT phases for some simple unitary symmetry groups $G_f$, listed by the four layers, where $0$ means that this layer is trivial.
In the first two rows, $N$ is the order of the bosonic symmetry group $G_b=\mathbb Z_N$, and $\gcd(2,N)$ is the greatest common divisor of $2$ and $N$; for odd $N$, $\mathbb Z_{2N}^f=\mathbb Z_2^f\times\mathbb Z_N$ is already included in the first row.
The fermion parity is the unique central element of order two in $G_f$, except for the direct products $\mathbb Z_2^f\times G_b$, where it generates $\mathbb Z_2^f$, and $\mathbb Z_4\rtimes\mathbb Z_4$ (with $a^4=b^4=1$ and $bab^{-1}=a^{-1}$), where it is $a^2b^2$.
$D_4$ is the dihedral group of order eight, $Q_8,Q_{16},Q_{32}$ are the quaternion groups, and $S_n$ is the permutation group.
}
\label{tab:main-examples}
\begingroup
\small
\setlength{\tabcolsep}{2.6pt}
\renewcommand{\arraystretch}{1.3}
\begin{ruledtabular}
\begin{tabular}{lcccc}
$G_f$ & $p+ip$ & \shortstack{Majorana\\chain} & \shortstack{Complex\\fermion} & \shortstack{Bosonic\\SPT}\\
\hline
$\mathbb Z_2^f\times\mathbb Z_N$ & $\mathbb Z_{N/\gcd(2,N)}$ & $0$ & $0$ & $\mathbb Z_{N/\gcd(2,N)}$\\
$\mathbb Z_{2N}^f$, $N$ even & $\mathbb Z_N$ & $\mathbb Z_2$ & $\mathbb Z_2$ & $\mathbb Z_N$\\
$D_4$ & $0$ & $0$ & $0$ & $\mathbb Z_2^2$\\
$Q_8$ & $0$ & $\mathbb Z_2$ & $0$ & $\mathbb Z_2^3$\\
$\mathbb Z_2^f\times S_3$ & $0$ & $0$ & $0$ & $0$\\
$Q_{16}$ & $0$ & $\mathbb Z_2^2$ & $0$ & $\mathbb Z_2^4$\\
$Q_{32}$ & $0$ & $\mathbb Z_2^2$ & $0$ & $\mathbb Z_2^4$\\
$\mathbb Z_2^f\times Q_8$ & $0$ & $\mathbb Z_2$ & $\mathbb Z_2$ & $0$\\
$\mathbb Z_4\rtimes\mathbb Z_4$ & $\mathbb Z_2$ & $\mathbb Z_2$ & $\mathbb Z_2$ & $\mathbb Z_2$\\
$\mathbb Z_2^f\times S_4$ & $0$ & $0$ & $0$ & $0$\\
\end{tabular}
\end{ruledtabular}
\endgroup
\end{table}

Using the above formulas, we calculate the classifications for FSPT phases with several simple unitary symmetry groups, which are summarized in Table~\ref{tab:main-examples}.
The first two rows are two families with cyclic bosonic symmetry groups.
In Sec.~\ref{sec:examples}, we work out the simplest example $G_f=\mathbb Z_4^f$ in detail and derive the first two rows of the table.
The data for more symmetry groups are available in Ref.~\cite{RenFSPTAHSS}.
\section{Setup}
\label{sec:setup}

\subsection{Domain wall decorations}
We follow the systematic construction of internal FSPT proposed by Refs.~\cite{Wang2018,Wang2020} and developed in Refs.~\cite{ren2023stacking,ning2025classification,Ren3DFSPT2026}, which is called \textit{fluctuating domain wall decorations}.
This idea originates from the construction of bosonic SPT (BSPT) phases~\cite{Chen2014}.
Roughly speaking, we first explicitly break the $G_{b}$ symmetry and decorate fermionic invertible topological orders on various codimensional domain walls of the $G_{b}$ symmetry breaking regions.
Then we allow the symmetry breaking patterns to fluctuate (i.e., quantum superpose all the possible symmetry breaking patterns and domain wall decorations) to restore the total symmetry.
Mathematically, the consistency conditions of our internal FSPT construction can be organized into an AHSS~\cite{wang2021domain,Gaiotto2019,shiozaki2018generalized}.

Our FSPT model is a lattice model, which is defined on the \textit{triangulation} of a spatial manifold.
We also require the triangulation to admit a \textit{branching structure}.
One convenient way to get a branching structure is to label every vertex of the triangulation (or lattice site) with a distinct natural number $n \in \mathbb N$.
Then, we assign every link $\langle ij \rangle$ ($i<j$) with a direction from $i$ to $j$.
This choice of link orientation guarantees that there is no oriented loop in any triangle, so a branching structure is obtained.

To construct the $4+1$D FSPT states, there are four layers of degrees of freedom:
\begin{enumerate}
\item $|G_{b} |$ levels of bosonic (spin) states $\ket{g_{i}} \ ( g_{i} \in G_{b})$ on each vertex $i$ of the spatial lattice.
\item $|G_{b} |$ species of complex fermions $c_{ijklm}^{\sigma } \ ( \sigma \in G_{b})$ at the center of each 4-simplex $\langle ijklm\rangle $.
\item $|G_{b} |$ species of complex fermions (split into Majorana fermions) $a_{ijkl}^{\sigma } =\left( \gamma _{ijkl,A}^{\sigma } +\mathrm{i}\gamma _{ijkl,B}^{\sigma }\right) /2$ $( \sigma \in G_{b})$ on the two sides of each 3-simplex $\langle ijkl\rangle $.
\item $|G_{b} |$ species of $p+ip$ chiral superconductors on the plane dual to each 2-simplex $\langle ijk\rangle $, which may have several copies indicated by $n_{2}(ijk) \in \mathbb Z_{T}$.
The boundary chiral Majorana modes~\cite{read1999paired} (along the lines dual to the 3-simplices) are $\Psi _{ijk,L,\alpha}^{\sigma }$ or $\Psi _{ijk,R,\alpha}^{\sigma }$ $(\sigma \in G_{b})$ depending on the chirality, which will be specified in Sec.~\ref{sec:pip_sheet}, with $\alpha = 1,2,...,|n_{2}(ijk)|$ labeling the number of the chiral Majorana modes.
\end{enumerate}

The classification of the $4+1$D interacting superconductors protected by the internal discrete group $G_f$ containing the above degrees of freedom is described by a quadruplet $( n_{2}, n_{3}, n_{4}, \nu_{5} )$:
\begin{enumerate}
\item $\nu_{5} \in C^{5} (G_{b}, U(1)_T)$ is a 5-cochain representing the BSPT $U(1)$ phase factor associated to each 5-simplex $\langle ijklmn\rangle $ in spacetime, i.e., each $F$ move.
\item $n_{4} \in C^{4} (G_{b}, \mathbb Z_{2})$ is a 4-cochain that represents the complex fermion decoration at the center of each 4-simplex $\langle ijklm\rangle $ in space.
If $n_{4}(ijklm) = 1$, the corresponding complex fermion is decorated; otherwise if $n_{4}(ijklm) = 0$, no complex fermion is decorated.
\item $n_{3} \in C^{3} (G_{b}, \mathbb Z_{2})$ is a 3-cochain that represents the Majorana chain decoration at the center of each 3-simplex $\langle ijkl\rangle $ in space.
If $n_3(ijkl) = 1$, the corresponding Majorana chain decoration is in the \textit{nontrivial pairing state} (compared to the vacuum state); else if $n_3(ijkl) = 0$, the corresponding Majorana chain decoration is in the \textit{vacuum pairing} satisfying $-\mathrm{i}\gamma _{ijkl,A}^{\sigma } \gamma _{ijkl,B}^{\sigma } = 1$ $(\forall \sigma \in G_{b})$.
The nontrivial pairing state means that the Majorana fermions $\gamma _{ijkl,A}^{g_{i} }$ and $\gamma _{ijkl,B}^{g_{i} }$ are not paired with each other (but other Majorana operators with $\sigma \neq g_{i}$ are still in the vacuum pairing); instead, they are paired with the Majorana fermions in neighboring 3-simplices $\langle i'j'k'l'\rangle $ and $\langle i''j''k''l''\rangle $ satisfying $n_3(i'j'k'l') = n_3(i''j''k''l'') = 1$ respectively.
\item $n_{2} \in C^{2} (G_{b}, \mathbb Z_{T})$ is a 2-cochain representing the $p+ip$ superconductor decoration on the plane dual to each 2-simplex $\langle ijk\rangle $ in space.
If $n_2(ijk) > 0$ ($< 0$), $|n_2(ijk)|$ layers of $p+ip$ ($p-ip$) superconductor are decorated, whose boundary chiral Majorana modes are $\Psi _{ijk,L,\alpha}^{g_{i} }$ or $\Psi _{ijk,R,\alpha}^{g_{i} }$ $(\alpha = 1,2,...,|n_2(ijk)|)$ depending on the chirality; otherwise if $n_2(ijk) = 0$, there is no $p \pm ip$ decoration.
\end{enumerate}
Note that a cochain can be written in two forms.
The \textit{homogeneous} form takes the group elements on the vertices of a simplex as its arguments, such as $n_3(g_0,g_1,g_2,g_3)$ on the 3-simplex $\langle0123\rangle$, while the \textit{inhomogeneous} form takes the group elements on the edges, such as $n_3(g_0^{-1}g_1,g_1^{-1}g_2,g_2^{-1}g_3)$.
They are related by setting the first vertex to the identity,
\begin{equation}
 \begin{aligned}
 x(g_0,g_1,\ldots,g_q)&=x(e,g_0^{-1}g_1,\ldots,g_0^{-1}g_q)\\
 &\equiv x(g_0^{-1}g_1,g_1^{-1}g_2,\ldots,g_{q-1}^{-1}g_q),
 \end{aligned}
 \label{eq:homogeneous-inhomogeneous}
\end{equation}
where the first equality holds for $\mathbb Z_2$-valued cochains, while for the $\mathbb Z_T$ and $U(1)_T$ coefficients an anti-unitary $g_0$ gives an extra sign or complex conjugation (see Appendix~\ref{ap:group cohomology}).
By abuse of notation, we will not explicitly distinguish the two forms, and the reader can tell them apart from the context, e.g., the homogeneous $q$-cochain has $q+1$ arguments while the inhomogeneous one has $q$.
We will also simply name a simplex by its vertices and write
\begin{equation}
 x(01\ldots q)\equiv x(g_0^{-1}g_1,g_1^{-1}g_2,\ldots,g_{q-1}^{-1}g_q),
 \label{eq:intro-local-cochain-coordinates}
\end{equation}
for example, $\omega_2(013)=\omega_2(g_0^{-1}g_1,g_1^{-1}g_3)$.

\begin{figure*}
    \centering
    \includegraphics[width=1.0\textwidth]{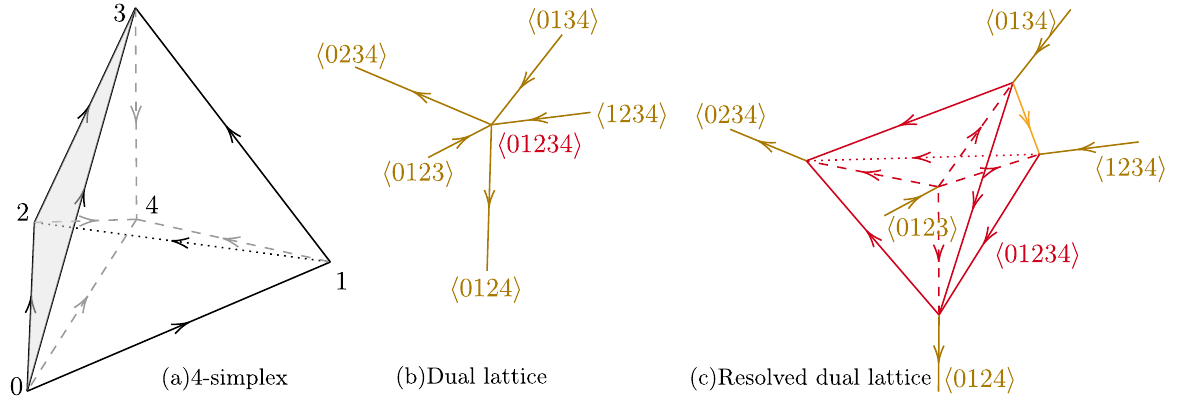}
    \caption{Since we can not directly visualize a 4-simplex, we use its projections to represent it:
(a) A single 4-simplex (black) with a branching structure.
(b) The dual lattice (yellow) of (a), where a vertex is dual to a 4-simplex, while a line is dual to a 3-simplex.
(c) The standard resolved dual lattice of (a), which is obtained from replacing the vertex in (b) by a small dual 4-simplex (red).
For simplicity, below we will usually only draw the dual lattice, while the resolved dual lattice should be easily inferred from the dual lattice given the above convention.}
    \label{fig:decorations}
\end{figure*}

\subsection{Symmetry transformations}
\label{sec:symmetry-transformations}

Since we are constructing FSPT states, these degrees of freedom should transform suitably under the symmetry action $U( g)$ defined as follows for any $g, \sigma \in G_{b}$:
\begin{enumerate}
\item On the bosonic state,
\begin{equation}
U( g)\ket{g_{i}} =\ket{gg_{i}} .
\end{equation}
\item On the complex fermions,
\begin{equation}
U( g) c_{ijklm}^{\sigma } U^{\dagger }( g) =( -1)^{\omega _{2}( g,\sigma )} c_{ijklm}^{g\sigma } .
\end{equation}
\item On the Majorana fermions induced from the complex fermion $a_{ijkl}^{\sigma } = \frac{1}{2}(\gamma _{ijkl,A}^{\sigma } + \mathrm{i} \gamma _{ijkl,B}^{\sigma })$,
\begin{align}
U( g) a_{ijkl}^{\sigma } U^{\dagger }( g) &=( -1)^{\omega _{2}( g,\sigma )} a_{ijkl}^{g\sigma } ,\\
U( g) \gamma _{ijkl,A}^{\sigma } U^{\dagger }( g) &=( -1)^{\omega _{2}( g,\sigma )} \gamma _{ijkl,A}^{g\sigma } ,\label{eq:sym trans Majorana A}\\
U( g) \gamma _{ijkl,B}^{\sigma } U^{\dagger }( g) &=( -1)^{\omega _{2}( g,\sigma ) +s_{1}( g)} \gamma _{ijkl,B}^{g\sigma } .\label{eq:sym trans Majorana B}
\end{align}
\item On the boundary chiral Majorana modes of $p\pm ip$ superconductors,
\begin{align}
U(g)\Psi_{ijk,L,\alpha}^{\sigma}U^\dagger(g)
&=(-1)^{\widetilde{\omega}_2(g,\sigma)}\Psi_{ijk,g(L),\alpha}^{g\sigma},
\label{eq:sym trans p+ip R}\\
U(g)\Psi_{ijk,R,\alpha}^{\sigma}U^\dagger(g)
&=(-1)^{\widetilde{\omega}_2(g,\sigma)+s_1(g)}\Psi_{ijk,g(R),\alpha}^{g\sigma}.
\label{eq:sym trans p+ip L}
\end{align}
Here if $g$ is unitary, the chirality is unchanged after the symmetry action, $g(L) = L$ and $g(R) = R$; else if $g$ is anti-unitary, the chirality is switched, $g(L) = R$ and $g(R) = L$.
Basically, an anti-unitary $g$ changes $\Psi_L$ to $\Psi_R$ and $\Psi_R$ to $-\Psi_L$, which squares to $-1$.
In order that the total sign of two successive symmetry actions is still the physical one $(-1)^{\omega_2}$, the boundary modes carry the modified sign $\widetilde{\omega}_2$ in Eq.~\eqref{eq:pip_physical_frame}.
Namely, the extra sign $s_1\smile s_1$ in $\widetilde{\omega}_2$ is canceled by the square of the chirality exchange.
\end{enumerate}
If $g$ is anti-unitary, $U(g)$ also complex conjugates the numbers, $U(g)\mathrm{i}U^\dagger(g)=-\mathrm{i}$.
The principle of symmetry transformations is that the bosonic degrees of freedom always form linear representations of $G_{b}$ (and $G_{f}$).
On the other hand, fermionic degrees of freedom always form projective representations of $G_{b}$ with coefficient $(-1)^{\omega_{2}}$ in order to get linear representations of $G_{f}$.

In the following, we will first ignore the $p+ip$ decoration and consider the triplet $(n_3,n_4,\nu_5)$ in Sec.~\ref{sec:classification}.
Then we add the $p+ip$ decoration in Sec.~\ref{sec:pip}.

\subsection{Majorana chain decoration}

Since the essence of this work lies in the calculations of Majorana operators, we review and introduce some basic facts and tools frequently used about Majorana chain decoration in the following content~\cite{tarantino2016discrete,Wang2018,Wang2020}.

\subsubsection{Pairing and projection of Majorana operators} \label{sec2.5.1}

By saying that two Majorana operators $\gamma_{1}$ and $\gamma_{2}$ are paired, we mean a state $\ket{\psi_{1 \rightarrow 2}}$ satisfying
\begin{equation}
-\mathrm{i}\gamma_{1} \gamma_{2} \ket{\psi_{1 \rightarrow 2}} = \ket{\psi_{1 \rightarrow 2}}.
\end{equation}
Note that the \textit{Majorana pairing} (also sometimes called \textit{Majorana dimer}) defined above has a direction from $\gamma_{1}$ to $\gamma_{2}$.
When acting on this state $\ket{\psi_{1 \rightarrow 2}}$, the algebraic relation $-\mathrm{i}\gamma_{1} \gamma_{2} = 1$ holds.
From now on, we will always denote the Majorana pairing by this algebraic relation, while the underlying state is always implicit.

Noticing that the Majorana operators must satisfy the symmetry transformation rules \eqref{eq:sym trans Majorana A} and \eqref{eq:sym trans Majorana B}, we are motivated to define the \textit{standard Majorana pairing} by setting the first group element to be the identity $e \in G_{b}$
\begin{equation}
-\mathrm{i}\gamma _{ijkl,C}^{e } \gamma _{i'j'k'l',D}^{g^{-1} h } = 1 ,
\end{equation}
where $C,D \in \{A, B\}$.
Then the corresponding \textit{non-standard Majorana pairing} is obtained by the symmetry action of $g$\footnote{Throughout this paper, we will define many \textit{standard} and \textit{non-standard} terms to simplify the calculation. The standard one is always defined by setting the first group element to be the identity $e \in G_b$. Then the non-standard one is obtained by the corresponding symmetry action with potentially some extra $-1$ factors.}
\begin{align}
-\mathrm{i}\gamma _{ijkl,C}^{g } \gamma _{i'j'k'l',D}^{h }
&= U(g) \left[-\mathrm{i}\gamma _{ijkl,C}^{e } \gamma _{i'j'k'l',D}^{g^{-1} h }\right] U^{\dagger}(g) \nonumber \\
&= (-1)^{\omega_{2}(g, g^{-1} h) + s_{1}(g) (1 + \delta_{CB} + \delta_{DB})} , \label{eq:non-standard pairing}
\end{align}
where $\delta_{CB} = 1$ iff $C = B$, otherwise $\delta_{CB} = 0$.
It is important to note the $(-1)^{\omega_{2} + s_{1} (1 + \delta_{CB} + \delta_{DB})}$ factor on the right hand side of the above equation may flip the direction of the Majorana pairing: if this factor equals to $-1$, then the Majorana pairing direction is flipped $-\mathrm{i}\gamma _{i'j'k'l',D}^{h } \gamma _{ijkl,C}^{g } = 1$.

In all the pictures throughout this paper, we will represent a Majorana pairing by a directed solid line with an arrow indicating this pairing direction.
If the pairing direction may potentially change (compared to the standard pairing) for a non-standard Majorana pairing, we may use different colors for the solid line and the arrow attaching to it, or we may mark the factor $\omega_{2} + s_{1} (1 + \delta_{CB} + \delta_{DB})$ around the directed solid line.
Sometimes we may also not distinguish between the standard and non-standard pairings in the picture and draw all of them as the standard direction, while the readers should be able to recognize the actual non-standard pairing direction by themselves.

In order to get some particular Majorana dimer configurations desired, we need also define the \textit{standard Majorana projector} and the \textit{non-standard Majorana projector}
\begin{widetext}
\begin{align}
P_{ijklC,i'j'k'l'D}^{e,g^{-1}h}
&=\frac12\left[1-\mathrm{i}\gamma_{ijkl,C}^{e}\gamma_{i'j'k'l',D}^{g^{-1}h}\right],
\label{eq:Majorana projector std}\\
P_{ijklC,i'j'k'l'D}^{g,h}
&=U(g)P_{ijklC,i'j'k'l'D}^{e,g^{-1}h}U^\dagger(g)
=\frac12\left[1-(-1)^{\omega_2(g,g^{-1}h)+s_1(g)(1+\delta_{CB}+\delta_{DB})}
 \mathrm{i}\gamma_{ijkl,C}^g\gamma_{i'j'k'l',D}^h\right].
\label{eq:Majorana projector}
\end{align}
\end{widetext}
Denoting the state $\ket{\psi}$ with Majorana pairing corresponding to the Majorana projector $P_{ijklC,i'j'k'l'D}^{g,h} \ket{\psi} = \ket{\psi}$, then any state $\ket{\psi'}$ with non-zero overlap with the former ($\langle \psi | \psi' \rangle \neq 0$) can be projected to the state $\ket{\psi}$ by acting on this Majorana projector up to a normalization factor $P_{ijklC,i'j'k'l'D}^{g,h} \ket{\psi'} \varpropto \ket{\psi}$.
However, if the two states are orthogonal ($\langle \psi | \psi' \rangle = 0$), then the state $\ket{\psi'}$ can not be projected to $\ket{\psi}$ by the Majorana projector, $P_{ijklC,i'j'k'l'D}^{g,h} \ket{\psi'} = 0$.
This fact is extremely crucial, and we will come back to this point in the subsequent sections.

\subsubsection{Transition loop and Kasteleyn orientation} \label{sec2.5.2}\label{sec:majorana_dimer_examples}

After defining the Majorana pairing and Majorana projector for one state, we are ready to deal with the transformation between two arbitrary different Majorana dimer states.
We will show one canonical construction of the transformation from one arbitrary Majorana dimer state to another arbitrary Majorana dimer state.
Such a construction will enter in the re-triangulation process of the underlying spatial manifold where the fixed-point wavefunction of FSPT is supported.
First of all, we demonstrate the idea with a simple example.
Then we will summarize the generic steps of such canonical constructions for general situations.

First, let us work with one simple system with four Majorana fermions, denoted as $\gamma_i$ where $i=0,1,2,3$.
The total fermion parity of the four-Majorana system is simply given by
\begin{equation}
P_f=(-\mathrm{i})^2\gamma_0\gamma_1\gamma_2\gamma_3,
\label{eq:fermion_parity}
\end{equation}
which satisfies $P_f^2=1$ so that its eigenvalues can be $+1$ or $-1$, that are usually called even parity and odd parity.
So, the total Hilbert space can be divided into two parts: the even parity sector $\mathcal{H}_{\text{even}}$ and odd parity sector $\mathcal{H}_{\text{odd}}$, namely formally $\mathcal{H}=\mathcal{H}_{\text{even}}\oplus \mathcal{H}_{\text{odd}}$.
One well-known simple but important property is that states with different fermion parities are necessarily orthogonal.
We note that states with the same fermion parity may or may not be orthogonal.
In what follows, we are especially interested in the relations between different Majorana dimer states with the same or different parities.

\begin{figure}
    \centering    \includegraphics[width=\linewidth]{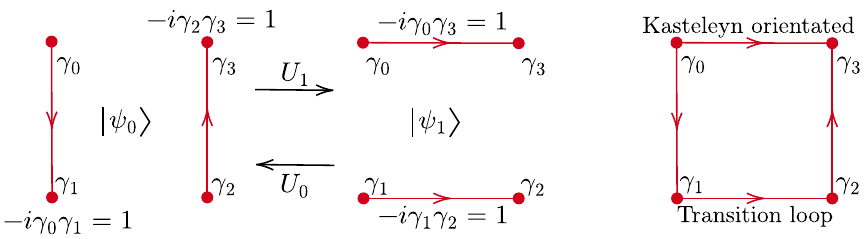}
    \caption{Transition between Majorana dimer states with the same parity.}
    \label{fig:Kasteleyn transition loop}
\end{figure}

\textbf{Majorana dimer states with the same parity}
As shown in Fig.~\ref{fig:Kasteleyn transition loop}, now we consider the transformation of two Majorana dimer states with the same fermion parity, that is, $\ket{\psi_0}$ and $\ket{\psi_1}$ satisfying $P_{0,1} P_{2,3} \ket{\psi_0} = \ket{\psi_0}$ and $P_{0,3} P_{1,2} \ket{\psi_1} = \ket{\psi_1}$ respectively.
Here $P_{i,j} = \frac{1}{2}\left[ 1- \mathrm{i}\gamma _{i} \gamma _{j}\right]$ is just the Majorana projector that projects onto the state with eigenvalue $-\mathrm{i}\gamma_i\gamma_j=1$.
Therefore, $\ket{\psi_0}$ is a state with Majorana pairings $\gamma_0 \rightarrow \gamma_1$ and $\gamma_2 \rightarrow \gamma_3$, while $\ket{\psi_1}$ is a state with Majorana pairings $\gamma_0 \rightarrow \gamma_3$ and $\gamma_1 \rightarrow \gamma_2$.
One can easily compute the eigenvalue of $P_f$ in Eq.~\eqref{eq:fermion_parity} of both these two states to be even: $\ket{\psi_{0,1}} \in \mathcal{H}_{\text{even}}$.
Therefore, these two states can be transformed to each other by fermion-parity conserved (local) operators.
Two of them are the successive actions of Majorana projectors with certain normalization, namely
\begin{align}
U_0=\sqrt{2} P_{0,1} P_{2,3},\quad U_0 \ket{\psi_1} \sim \ket{\psi_0} ,\\
U_1=\sqrt{2} P_{0,3} P_{1,2}, \quad U_1 \ket{\psi_0} \sim \ket{\psi_1} ,
\end{align}
where the $\sqrt{2}$ is a normalization factor\footnote{In general, this factor is $\prod_{\mathrm{loop} \ i} 2^{(L_i - 1)/2}$, where $2L_i$ is the length of the $i$-th loop in the transition graph of Majorana pairing dimer configurations.}, and $\sim$ means equivalent up to a $U(1)$ phase factor.
It is the presence of normalization that makes $U_0$ and $U_1$ not projectors, namely $U_i^2=\sqrt{2} U_i\neq U_i$ for $i=0,1$.
The intuitive understanding on why the two operators $U_0$ and $U_1$ work is that $\ket{\psi_0}$ ($\ket{\psi_1}$) can be expanded into a superposition of the Majorana dimer basis supported on dimers 03 and 12 (01 and 23).
More precisely, we can expand the state $\ket{\psi_1}$ by $\ket{\psi_0}$ up to a phase
\begin{equation}
\ket{\psi_1} \sim \frac{1}{\sqrt{2}}\big(\ket{\psi_0}+c_0^\dagger c_1^\dagger \ket{\psi_0}\big),
\end{equation}
where $c_0={(\gamma_0+\mathrm{i}\gamma_1)}/{2}$ and $c_1={(\gamma_2+\mathrm{i}\gamma_3)}/{2}$.
Note that we have $c_0\ket{\psi_0}=c_1\ket{\psi_0}=0$.
The projection $P_{0,1}P_{2,3}$ would select out the $\ket{\psi_0}$ component.
Similarly we can also consider two states with odd parity, for which the transformations are constructed in a similar way.

\begin{figure}
    \centering    \includegraphics[width=\linewidth]{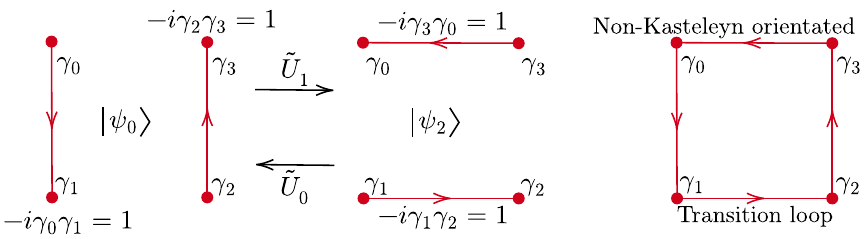}
    \caption{Transition between Majorana dimer states with different parity.}
    \label{fig:non-Kasteleyn transition loop}
\end{figure}

\textbf{Majorana dimer states with different parities}
On the other hand, if the fermion parities of the two states do not match, the overlap is then zero, which means that there is no way to transform one state to the other using just Majorana projectors which have even parity.
To demonstrate this in Fig.~\ref{fig:non-Kasteleyn transition loop}, consider another state $\ket{\psi_2}$ satisfying $P_{3,0} P_{1,2} \ket{\psi_2} = \ket{\psi_2}$, whose Majorana pairings are $\gamma_3 \rightarrow \gamma_0$ and $\gamma_1 \rightarrow \gamma_2$.
The difference between $\ket{\psi_1}$ and $\ket{\psi_2}$ is that the pairing direction between $\gamma_0$ and $\gamma_3$ is flipped, so the fermion parity changes according to $P_f$ in Eq.~\eqref{eq:fermion_parity}.
Thus, the condition $\langle \psi_0 | \psi_2 \rangle = 0$ leads to $P_{3,0} P_{1,2} \ket{\psi_0} = 0$ and $P_{0,1} P_{2,3} \ket{\psi_2} = 0$.

One way out is to use the odd-parity operators.
We notice that the state $\gamma_i \ket{\psi_2}$ ($i=0,1,2,3$, $i$ can be chosen to be any one of them) has the same fermion parity as $\ket{\psi_1}$ and $\ket{\psi_0}$, and hence we transform the state $\gamma_i \ket{\psi_2}$ to $\ket{\psi_0}$ by even-parity operators, following the way analogous to that from $\ket{\psi_1}$ to $\ket{\psi_0}$.
Therefore, if the fermion parities of the two states $\ket{\psi_2}$ and $\ket{\psi_0}$ are different, we should first insert a dangling Majorana fermion $\gamma_i$ (any one on the transition loop can do the job) to match the fermion parity, then act on the Majorana projectors
\begin{align}
\tilde U_0=\sqrt{2} P_{0,1} P_{2,3} \gamma_i,\quad \tilde U_0 \ket{\psi_2} \sim \ket{\psi_0} ,\\
\tilde U_1=\sqrt{2} P_{3,0} P_{1,2} \gamma_i,\quad \tilde U_1 \ket{\psi_0} \sim \ket{\psi_2} .
\end{align}
We note in fact $\gamma_0\ket{\psi_2}$ and $\gamma_3\ket{\psi_2}$ are the same state as $\ket{\psi_1}$ up to a phase.
In this way, $\tilde U_0=U_0\gamma_{0(3)}$ and $\tilde U_1=\gamma_{0(3)} U_1$.

Above, we have introduced a simple example to demonstrate the transformation between Majorana dimer states.
Before we discuss the most general case, we may introduce two more concepts which may be very useful, that are the transition loop and Kasteleyn orientation.

\textbf{Transition loop}
Now we introduce a useful way to count whether the fermion parity of the transition between two Majorana dimer states changes or not.
Pictorially, we consider joining two dimer states together (the directions of dimers are important), and the overlapping of these two dimer states will form some closed loops, which are called \textit{transition loops}.
The total number of sites involved in a transition loop is always even.
The smallest nontrivial number is four, as seen in Figs.~\ref{fig:Kasteleyn transition loop} and \ref{fig:non-Kasteleyn transition loop}.
Note that if the same two Majorana fermions are paired in both states but with opposite directions, they also form a transition loop with length two.
For overlapping of arbitrary two dimer states, the total number of transition loops can be more than one.
For example, the transition loop between the states $\ket{\psi_0}$ and $\ket{\psi_1}$ is a 4-length loop $\gamma_0 \rightarrow \gamma_1 \rightarrow \gamma_2 \rightarrow \gamma_3 \leftarrow \gamma_0$ shown in Fig.~\ref{fig:Kasteleyn transition loop}.
Similarly, the transition loop between the states $\ket{\psi_0}$ and $\ket{\psi_2}$ is a 4-length loop $\gamma_0 \rightarrow \gamma_1 \rightarrow \gamma_2 \rightarrow \gamma_3 \rightarrow \gamma_0$ shown in Fig.~\ref{fig:non-Kasteleyn transition loop}.

\textbf{Kasteleyn orientation}
Another useful concept is the \textit{Kasteleyn orientation} of an even-length loop~\cite{Kasteleyn1963}: given a 1-dimensional lattice with $2N$ (even number) sites with periodic boundary condition, join each neighboring site by a directed bond, then these directed bonds form a $2N$-length loop.
We start from any site $i$ in this loop, go around the loop once and come back to this site $i$, and count the number $M$ of bonds whose directions are opposite to the forward direction.
This $2N$-length loop is \textit{Kasteleyn oriented} if this number $M$ of opposite bonds is odd.
Otherwise if the number $M$ of opposite bonds is even, this loop is called \textit{non-Kasteleyn oriented}.

The power of the two concepts---transition loop and Kasteleyn orientation---lies in the following statement: two Majorana dimer states have the same fermion parity iff their transition loop is Kasteleyn oriented.
In other words, we can count the fermion parity change of the Majorana dimer transition by the Kasteleyn orientation of the transition loop: if the transition loop is Kasteleyn oriented, then the fermion parity remains; else if the transition loop is non-Kasteleyn oriented, then the fermion parity changes.
The reason is simple: to compare the two parities on a loop, we write the dimer constraints of the two states in the same order of the Majorana operators, which costs a minus sign from the cyclic permutation of the $2N$ Majorana operators and one more minus sign for each opposite bond.
If there are several transition loops, the total fermion parity change is the number of non-Kasteleyn oriented loops modulo two.

Returning to the previous examples, the transition loop between the states $\ket{\psi_0}$ and $\ket{\psi_1}$ is $\gamma_0 \rightarrow \gamma_1 \rightarrow \gamma_2 \rightarrow \gamma_3 \leftarrow \gamma_0$, which is Kasteleyn oriented ($M = 1$) so that the fermion parity does not change.
On the other hand, the transition loop between the states $\ket{\psi_0}$ and $\ket{\psi_2}$ is $\gamma_0 \rightarrow \gamma_1 \rightarrow \gamma_2 \rightarrow \gamma_3 \rightarrow \gamma_0$, which is non-Kasteleyn oriented ($M = 0$) so that the fermion parity changes.

With the above preparation, now we discuss the generic steps for the transformation between (arbitrary) two Majorana dimer states:
\begin{enumerate}
\item Find the transition loops of the two target Majorana dimer states.
\item For each transition loop, check whether it is Kasteleyn oriented or not. If it is non-Kasteleyn oriented, pick one and only one Majorana fermion belonging to this loop, which we term \textit{inserted} or \textit{dangling} Majorana fermion.
Note that we are free to choose any Majorana fermion on this transition loop, and this choice is just a convention.
We will fix this convention in our derivations, while different conventions should lead to physically equivalent results.
\item Construct the operators that do the transformation by first adding (possibly existing) inserted Majorana fermions followed by the proper normalized Majorana projectors onto the final dimer states.
\end{enumerate}
We note that the two Majorana dimer states are supported on the lattice with specific oriented bonds.
The normalized projectors are, in essence, projectors accompanied by proper normalization ensuring that the final state retains unit amplitude.

Through these steps, particularly, we can initially start from one state and after a sequence of transformations return to the initial state.
Such a sequence of transformations may result in a nontrivial Berry phase, which we term the \textit{Majorana phase}.
This Berry phase is crucial for deriving the final obstruction formula for FSPT and is generally a $U(1)$ phase.
In the following, we demonstrate how to calculate the Majorana phase using a minimal example.

\subsubsection{Majorana phase: the simplest nontrivial example} \label{sec2.5.3}

The most challenging and outstanding calculation of this work is the computation of the so-called \textit{Majorana phase}.
Here we present the simplest nontrivial example of the Majorana phase, which contains almost all the crucial ingredients involved in our model construction.

\begin{figure}
    \centering    \includegraphics[width=0.93\linewidth]{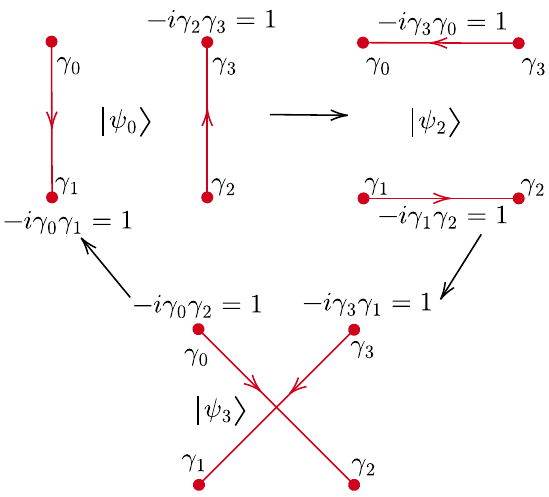}
    \caption{The simplest example with $\mathbb{Z}_8$ Majorana phase.}
    \label{fig:Majorana phase demo}
\end{figure}

Let us define the state $\ket{\psi_3}$ satisfying $P_{0,2} P_{3,1} \ket{\psi_3} = \ket{\psi_3}$, whose Majorana pairings are $\gamma_0 \rightarrow \gamma_2$ and $\gamma_3 \rightarrow \gamma_1$.
Then, consider the transition processes $\ket{\psi_0} \Rightarrow \ket{\psi_2} \Rightarrow \ket{\psi_3} \Rightarrow \ket{\psi_0}$ in Fig.~\ref{fig:Majorana phase demo}.
This means we start from the state $\ket{\psi_0}$, project it to some other Majorana dimer states, and finally return to the initial state $\ket{\psi_0}$.

The Majorana phase $\mathrm{e}^{2\pi \mathrm{i} \theta_{\gamma}}$ in the above transition processes can be extracted by the following expectation value
\begin{equation}
\begin{aligned}
\mathrm{e}^{2\pi \mathrm{i} \theta_{\gamma}} ={}& \bra{\psi_0} \left[ \sqrt{2} P_{0,1} P_{2,3} \right] \left[ \sqrt{2} P_{0,2} P_{3,1} \gamma_2 \right]\\
&\times\left[ \sqrt{2} P_{3,0} P_{1,2} \gamma_1 \right] \ket{\psi_0} ,
\end{aligned}
\label{eq:Majorana phase eg.1}
\end{equation}
where the first two Majorana projectors project $\ket{\psi_0}$ to the state $\ket{\psi_2}$, the middle two Majorana projectors project to the state $\ket{\psi_3}$, the last two Majorana projectors project back to the state $\ket{\psi_0}$, and the two dangling Majorana modes are inserted for fermion parity matching.

To compute such an expectation value, we use several properties:
\begin{enumerate}
\item The anti-commutation relation of Majorana operators
\begin{equation}
\{ \gamma_i, \gamma_j \} = \gamma_i \gamma_j + \gamma_j \gamma_i = 2\delta_{ij} .
\end{equation}
\item The algebraic relations of the Majorana pairing when acting on the state $\ket{\psi_0}$
\begin{equation}
-\mathrm{i}\gamma_0 \gamma_1 = 1 ,\qquad
-\mathrm{i}\gamma_2 \gamma_3 = 1.
\end{equation}
\item All the following expectation values are zero
\begin{equation}
\begin{aligned}
\bra{\psi_0} \gamma_i \ket{\psi_0}
&= \bra{\psi_0} \gamma_0 \gamma_2 \ket{\psi_0} = \bra{\psi_0} \gamma_0 \gamma_3 \ket{\psi_0}\\
&= \bra{\psi_0} \gamma_1 \gamma_2 \ket{\psi_0} = \bra{\psi_0} \gamma_1 \gamma_3 \ket{\psi_0} = 0 .
\end{aligned}
\end{equation}
If there is an odd number of Majorana operators evaluated in the expectation value, the mismatch of fermion parity will lead to zero expectation value.
While if there is a pair of Majorana operators $\gamma_i, \gamma_j$ ($i\neq j$) evaluated in the expectation value and this pair is not a Majorana pairing of this state, this expectation value will also turn out to be zero.
\item The expectation value is always a $U(1)$ phase, so we do not have to keep track of the normalization factors of $\sqrt{2}$ during the calculation.
In the subsequent content, we will usually ignore the normalization factors (we will use $\varpropto$ to denote the equivalence up to a real normalization factor).
\end{enumerate}

The most straightforward strategy to compute the expectation value above is to expand all the Majorana projectors directly, and evaluate every term in the polynomial-like summation of the expansion one by one using the above properties.
There are 6 Majorana projectors in the expectation value \eqref{eq:Majorana phase eg.1}.
Since every Majorana projector has two terms $1$ and $-\mathrm{i}\gamma_i\gamma_j$, we will get $2^6 = 64$ terms in total after expanding all Majorana projectors.
Among these 64 terms, there are 16 terms evaluating to $1$, 16 terms evaluating to $\mathrm{i}$, and all the others evaluate to $0$, which results in
\begin{widetext}
\begin{equation}
\mathrm{e}^{2\pi \mathrm{i}\theta _{\gamma }} \varpropto \bra{\psi _{0}}( 1-\mathrm{i}\gamma _{0} \gamma _{1})( 1-\mathrm{i}\gamma _{2} \gamma _{3})( 1-\mathrm{i}\gamma _{0} \gamma _{2})( 1-\mathrm{i}\gamma _{3} \gamma _{1}) \gamma _{2}( 1-\mathrm{i}\gamma _{3} \gamma _{0})( 1-\mathrm{i}\gamma _{1} \gamma _{2}) \gamma _{1}\ket{\psi _{0}}
\varpropto 16(1+\mathrm{i}).
\label{eq:Majorana phase eg.2}
\end{equation}
\end{widetext}
Since the Majorana phase is a $U(1)$ phase factor, we just ignore all the normalization factors during the calculation.
Normalizing to $U(1)$, the final result is $\mathrm{e}^{2\pi \mathrm{i}\theta _{\gamma }} = (1+\mathrm{i})/\sqrt{2}$ and $\theta _{\gamma } = 1/8$.

It is important to note that each individual term in the polynomial-like summation of the Majorana projector expansion (we will usually use the name \textit{Majorana projector expansion} from now on) can only take value in $\{ 1, \mathrm{i}, -1, -\mathrm{i} \}$, which corresponds to $\theta _{\gamma } = 0, \frac{1}{4} , \frac{2}{4}, \frac{3}{4}$ respectively.
We call these values the \textit{$\mathbb Z_4$ Majorana phase}, and these values are very natural to expect.
However, the above expectation value is a \textit{$\mathbb Z_8$ Majorana phase}, by which we mean $\theta _{\gamma }$ takes a value in $\{ \frac{1}{8} , \frac{3}{8}, \frac{5}{8}, \frac{7}{8} \}$.
The appearance of the $\mathbb Z_8$ Majorana phase is highly nontrivial and unexpected, because this requires the result of the Majorana projector expansion to be exactly of the special form $N(\pm 1 \pm \mathrm{i})$ (which is not obvious at all).
This example in Eq.~\eqref{eq:Majorana phase eg.2} is the simplest example that can give rise to the $\mathbb Z_8$ Majorana phase.

\subsubsection{Spin structure and resolved dual lattice}
\label{sec:spinstru}

When considering fermionic systems on some manifolds, we have to specify the spin structure.
Roughly speaking, a \textit{spin structure} on an oriented $n$-manifold $M$ is a specification for how fermions pick up $-1$ phases as they move around $M$.
Locally, we know that fermions pick up a minus sign when rotated through $2\pi$, or when two fermions are exchanged within a small neighborhood of $M$.
However, it is not clear what sign we should assign when a fermion moves along a non-contractible loop in $M$.
A spin structure on $M$ is a consistent set of answers to all possible questions of this form, which is somehow like a global version of fermion rotation~\cite{gaiotto2015spin,witten2015fermion}.
Note that for a given fermionic system on a given manifold, the spin structure may not be unique, i.e., there may be several different compatible spin structures.

It is well known that an oriented $n$-manifold $M$ admits spin structures iff its second Stiefel-Whitney cohomology class $[w^{2}] \in H^{2}(M, \mathbb Z_2)$ vanishes.
While for our lattice construction models upon triangulation of $M$, the $(n-2)$-th Stiefel-Whitney homology class $[w_{n-2}]$ is used, which is the Poincar\'e dual of $[w^{2}]$.
Here we only present the crucial conclusion: in 4 spatial dimensions, the existence of discrete spin structure (the vanishing of $[w_{2}]$) is related to the existence of local Kasteleyn orientations of the resolved dual lattice.

Now let us introduce the concepts of the dual lattice and resolved dual lattice.
The \textit{dual lattice} is naturally induced from its corresponding lattice, as shown in Fig.~\ref{fig:decorations}(b).
For our purpose, let us currently forget the link directions of the dual lattice and resolved dual lattice, which are not induced directly from the link directions of the corresponding lattice branching structure.
Adding a new site to the center of every 4-simplex in order to form a new resolved lattice with 5 new 4-simplices replacing the original 4-simplex, the \textit{resolved dual lattice} is defined as the dual lattice of this resolved lattice, as shown in Fig.~\ref{fig:decorations}(c).

We still want to assign a direction for every link in the resolved dual lattice, because the Majorana chains are decorated on this resolved dual lattice, which possess pairing directions.
For this purpose, the link directions of the resolved dual lattice are actually determined by the discrete spin structure.
The link directions of the resolved dual lattice satisfy the \textit{local Kasteleyn orientation} property: the smallest loops in the resolved dual lattice are always Kasteleyn oriented.
Due to the complication of this point, we just introduce some of the basic facts above.
The interested readers are strongly recommended to refer to the seminal paper~\cite{Wang2018} for more details.

\begin{figure*}
    \centering
    \includegraphics[width=1.0\textwidth]{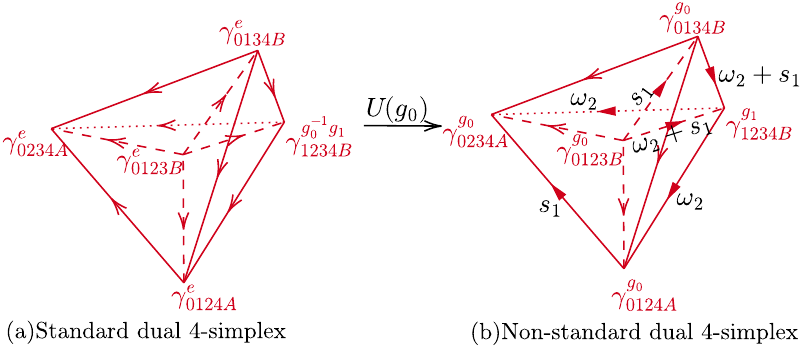}
    \caption{The resolved dual lattice of Majorana chain decorations:
(a) Standard resolved dual lattice.
The inner part of the resolved dual lattice is a small dual 4-simplex as well. We may sometimes only draw this small dual 4-simplex while omitting all the other parts for simplicity.
(b) Non-standard resolved dual lattice, obtained by acting the symmetry transformation $U(g_0)$ on the standard resolved dual lattice.
The bold arrows indicate that the directions may change depending on $s_1(g_0)$ and $\omega_2(g_0, g_0^{-1} g_1)$ after symmetry transformation.
The Majorana fermions are decorated on each vertex of the resolved dual lattice.
If two neighboring Majorana fermions form a dimer, the direction of the pairing should follow the arrow on the link of the resolved dual lattice.}
    \label{fig:resolved dual lattice}
\end{figure*}

In summary, we are ready to state the Majorana chain decoration rules without ambiguity at the end of this subsection.
The Majorana chains are decorated on the resolved dual lattice, and the link direction of the resolved dual lattice always indicates the standard Majorana pairing direction when decorated.
For the non-standard Majorana pairing decorated, the symmetry transformations may flip the pairing direction of the standard one depending on $\omega_2$ and $s_1$.
The standard and non-standard resolved dual lattices are drawn in Fig.~\ref{fig:resolved dual lattice} (a) and (b), respectively.

\begin{figure*}
    \begin{minipage}[c]{0.62\textwidth}\centering
    \includegraphics[width=\linewidth]{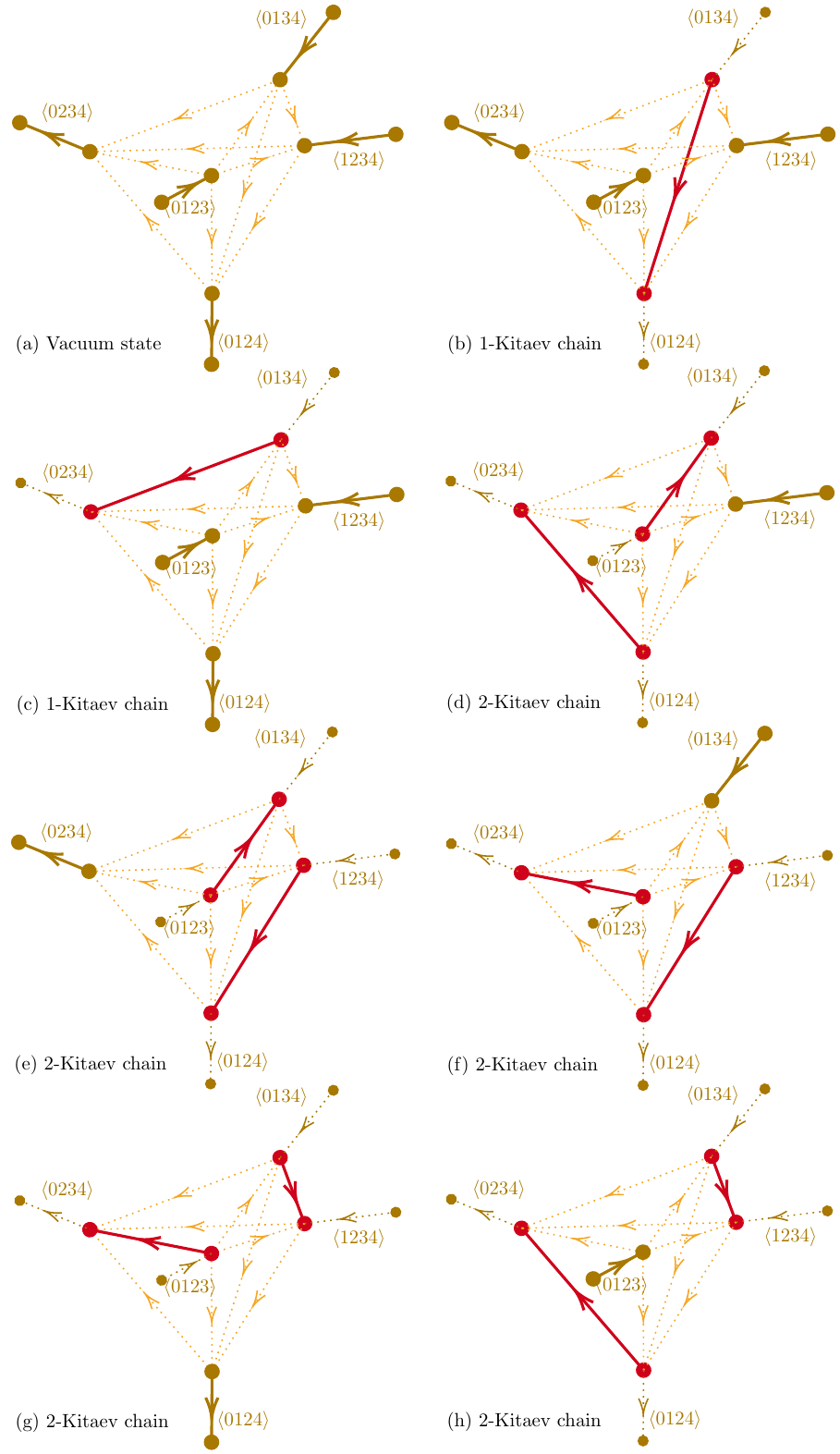}
    \end{minipage}\hfill
    \begin{minipage}[c]{0.35\textwidth}
    \caption{Some possibilities of Majorana chain decoration within a single 4-simplex.
The bold solid line with arrow indicates there is a Majorana pairing (yellow for trivial pairing, while red for nontrivial pairing), while the dotted line with arrow indicates no Majorana pairing (just drawn as reference).
(a) Vacuum state, also called reference state, in which all $n_3 = 0$.
(b) $n_3(0124) = n_3(0134) = 1$, while all other $n_3 = 0$.
(c) Similar to (b), only one nontrivial Majorana pairing within the 4-simplex.
There are in total $C^{2}_{5}=10$ cases with only one nontrivial pairing, and we will not list all of them because they are paired obviously.
(d) Only $n_3(1234) = 0$, while all other $n_3 = 1$, two nontrivial Majorana pairings within the 4-simplex.
We take the convention that $\gamma_{0124A}$ is paired with $\gamma_{0234A}$ while $\gamma_{0123B}$ is paired with $\gamma_{0134B}$.
(e--h) Similar to (d), all the other cases with two nontrivial Majorana pairings within the 4-simplex.
Note that the pairing conventions are important.}
    \label{fig:Majorana chain decoration}
    \end{minipage}
\end{figure*}

Some possibilities of the Majorana decoration within a single 4-simplex are depicted in Fig.~\ref{fig:Majorana chain decoration}.
Since a Majorana chain can not end inside a 4-simplex, there are zero, two, or four Majorana fermions in nontrivial pairings within a 4-simplex.
To fix the pairing convention, we order the five possible positions within $\langle01234\rangle$ as
\begin{equation}
 (\langle0123\rangle,B;\ \langle0134\rangle,B;\ \langle1234\rangle,B;\ \langle0124\rangle,A;\ \langle0234\rangle,A).
 \label{eq:app-majorana-face-order}
\end{equation}
If there are two of them, we pair the earlier one to the later one in this order.
If there are four of them, we regard the list as a cycle, start right after the empty position and pair the consecutive ones, while the direction of each pair is still from the earlier one to the later one in the order \eqref{eq:app-majorana-face-order}.
For example, if $\langle1234\rangle$ is empty, the pairs are $\langle0124\rangle,A\to\langle0234\rangle,A$ and $\langle0123\rangle,B\to\langle0134\rangle,B$, as shown in Fig.~\ref{fig:Majorana chain decoration}(d), and the other four cases (e)--(h) are obtained in the same way.
Note that these are the directions in the \textit{standard} 4-simplex, whose vertices $0,1,\ldots,4$ carry the group elements $e,g_0^{-1}g_1,\ldots,g_0^{-1}g_4$, namely the group elements $g_0,g_1,\ldots,g_4$ of a generic 4-simplex acted on by $g_0^{-1}$.
Conversely, a generic (non-standard) 4-simplex is obtained from the standard one by the symmetry action of $g_0$, so its actual directions follow Eq.~\eqref{eq:non-standard pairing}.

\section{Construction and Classification Data from Majorana Chain Decoration}
\label{sec:classification}

This section constructs the lattice model for the classification of $4+1$D FSPT protected by internal discrete symmetries in the interacting systems following Refs.~\cite{Wang2018,Wang2020,ning2025classification}.
As mentioned before, $4+1$D internal FSPT is classified by a quadruplet $( n_{2}, n_{3}, n_{4}, \nu_{5} )$, where $n_2$ represents the $p+ip$ superconductor decoration, $n_3$ describes the Majorana chain decoration, $n_4$ represents the complex fermion decoration, and $\nu_5$ is the $4+1$D BSPT phase.
In this section we leave out the $p+ip$ superconductor decoration $n_2$, which will be added in Sec.~\ref{sec:pip}, so the $4+1$D internal FSPT is classified by just a triplet $(n_{3}, n_{4}, \nu_{5})$.
We will now derive the consistency conditions for this triplet one by one in the following subsections.

\subsection{Closed Majorana chains}

Recall that there are Majorana zero modes residing on the two end points of a single open Majorana chain.
Since the FSPT states we are constructing should be gapped, the decorated Majorana chain must be closed to avoid the appearance of gapless Majorana zero modes.
Locally, if we look at the Majorana chain decorations within a 4-simplex $\langle 01234 \rangle$ (see Fig.~\ref{fig:Majorana chain decoration}), this closed Majorana chain condition translates into
\begin{equation}
 \begin{aligned}
 \mathrm{d}n_3(01234)={}&n_3(0123)+n_3(0124)+n_3(0134)\\
 &+n_3(0234)+n_3(1234)=0\pmod{2}.
 \end{aligned}
 \label{eq:closed-majorana-4d}
\end{equation}
This is the first condition obtained in this paper that the classification data must satisfy.
There are several conventions (used throughout this paper) to note:
\begin{enumerate}
\item We use the shorthand notation of Eq.~\eqref{eq:intro-local-cochain-coordinates}, such as $n_{3} (0123) \equiv n_{3} (g_0^{-1} g_1, g_1^{-1} g_2, g_2^{-1} g_3)$ (other cases by analogy), and we do not distinguish the homogeneous and inhomogeneous cochains as explained below Eq.~\eqref{eq:homogeneous-inhomogeneous}.
\item Because $n_3$ (and $n_4$) is a $\mathbb Z_2$ valued function, the minus signs in the coboundary operator $\mathrm{d}$ are all written equivalently as plus signs in our formula for simplicity.
\end{enumerate}

\subsection{\texorpdfstring{$F$}{F} move}
\label{sec:majorana_F_move}

It is well known in topology that two manifolds are topologically equivalent iff their triangulations can be transformed to each other by finite steps of \textit{Pachner moves}.
To compare the states on different triangulations of the 4D spatial manifold, we consider the 4D Pachner move, which is essentially the local re-triangulation of the 4D manifold and is realized physically as the \textit{$F$ move}.
Here the three 4-simplices $\langle01234\rangle$, $\langle01245\rangle$ and $\langle02345\rangle$ are replaced by $\langle12345\rangle$, $\langle01345\rangle$ and $\langle01235\rangle$.
The \textit{standard $F$ move}, whose vertices $0,1,\ldots,5$ carry $e,g_0^{-1}g_1,\ldots,g_0^{-1}g_5$, is defined as
\begin{widetext}
\begin{gather}
\Psi\left(\includegraphics[valign=c,scale=0.65]{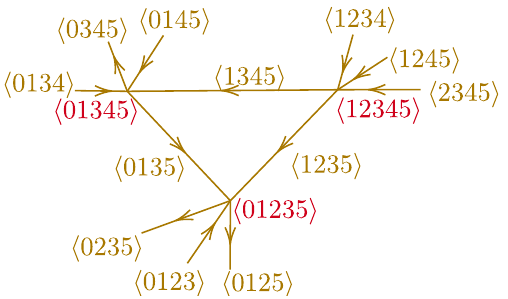}\right)
=F(012345)\Psi\left(\includegraphics[valign=c,scale=0.65]{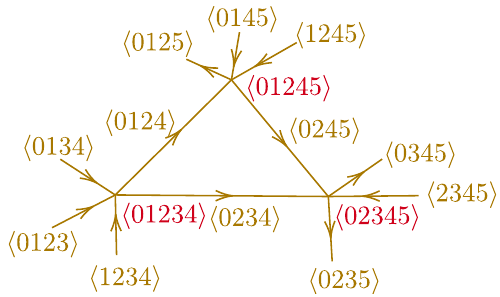}\right),
\label{eq:F move std}\displaybreak[1]\\
\begin{aligned}
F(012345):={}&\nu_5(012345)
\left(c_{12345}^{g_0^{-1}g_1\dagger}\right)^{n_4(12345)}
\left(c_{01345}^{e\dagger}\right)^{n_4(01345)}
\left(c_{01235}^{e\dagger}\right)^{n_4(01235)}\\
&\times\left(c_{02345}^{e}\right)^{n_4(02345)}
\left(c_{01245}^{e}\right)^{n_4(01245)}
\left(c_{01234}^{e}\right)^{n_4(01234)}X_{012345}^{\mathrm{std}}[n_3].
\end{aligned}
\label{eq:F move std.1}
\end{gather}
\end{widetext}
Several remarks about the notations:
\begin{enumerate}
\item To avoid clustering in the above figures, we only draw the dual lattice shown in Fig.~\ref{fig:decorations}(b) instead of the original lattice (a) and resolved dual lattice (c).
\item We use the shorthand notations $F(012345)\equiv F(e,g_0^{-1} g_1, g_0^{-1} g_2, g_0^{-1} g_3, g_0^{-1} g_4, g_0^{-1} g_5)$ and $\nu_5(012345) \equiv \nu_5(g_0^{-1} g_1, g_1^{-1} g_2, g_2^{-1} g_3, g_3^{-1} g_4, g_4^{-1} g_5)$.
The non-standard counterparts will be introduced later.
\item The operator $X_{012345}^{\mathrm{std}}[n_{3}]$ in Eq.~\eqref{eq:F move std.1} transforms the Majorana dimer configuration from the right-hand side to the left-hand side of Eq.~\eqref{eq:F move std}.
\item The operators $c$ and $c^\dagger$ are the annihilation and creation operators of complex fermion decoration, whose presences are controlled by the values of $n_4$.
For example, if $n_4(12345)=1$, the operator $c_{12345}^{g_{0}^{-1} g_{1}\dagger}$ is present in Eq.~\eqref{eq:F move std.1}; else if $n_4(12345)=0$, then it is absent here.
The operators always act from right to left, and their order fixes the fermion signs.
\end{enumerate}

Although the operator $X_{012345}^{\mathrm{std}}[n_3]$ is the essence of the $F$ move, its explicit expression is somewhat complicated.
Roughly speaking, the operator $X_{012345}^{\mathrm{std}}$ has two considerations: the first is to match the fermion parity of both sides of Eq.~\eqref{eq:F move std.1}, and the second is to transform to the Majorana dimer state on the left-hand side.
Precisely, the explicit expression of $X_{012345}^{\mathrm{std}}$ is
\begin{equation}
 X_{012345}^{\mathrm{std}}=P_{012345}^{\mathrm{std}}\Gamma_{012345}^{\mathrm{std}}.
 \label{eq:F move std.3}
\end{equation}
Here $\Gamma_{012345}^{\mathrm{std}}$ represents the inserted dangling Majorana fermions to match the fermion parity, whose explicit formula will be introduced later.
The explicit expression for $P_{012345}^{\mathrm{std}}$ is
\begin{equation}
 P_{012345}^{\mathrm{std}}
 =\left(\prod_j2^{(L_j-1)/2}\right)
 \prod_{\text{final pairs}}P_{ijklC,i'j'k'l'D}^{g,h}.
 \label{eq:F move std.4}
\end{equation}
which is the product of all Majorana projectors defined in Eq.~\eqref{eq:Majorana projector} for all Majorana pairings in the left-hand side of Eq.~\eqref{eq:F move std}.
There is an extra normalization factor, where $2L_j$ is the length of the $j$-th transition loop.

The operator $\Gamma^{\mathrm{std}}_{012345}$ denotes the possible dangling Majorana fermions inserted for fermion parity matching, which should be inserted at the place where the fermion parity changes.
Since the $F$ move contains only one step of the projection, the dangling Majorana modes are inserted at the rightmost of the above equation, i.e., they act first.
To find them, we put the initial and final Majorana dimer states together (with the actual pairing directions including the signs of Eq.~\eqref{eq:non-standard pairing}) and check the transition loops.
The explicit expression for $\Gamma^{\mathrm{std}}_{012345}$ is complicated, so here we state the principle of choosing dangling Majorana fermions:
\begin{enumerate}
\item There should be one and only one dangling Majorana fermion inserted for each transition loop that changes fermion parity, which can be chosen to be anyone on this transition loop.
Below we make a particular choice to pursue minimal inserted Majorana fermion types.
\item If a fermion parity changing transition loop contains the Majorana fermion $\gamma^{g^{-1}_0 g_2}_{2345B}$, then it is contained in $\Gamma^{\mathrm{std}}_{012345}$.
\item If a fermion parity changing transition loop contains the Majorana fermion $\gamma^{g^{-1}_0 g_1}_{1234B}$, while it does not contain $\gamma^{g^{-1}_0 g_2}_{2345B}$, then $\gamma^{g^{-1}_0 g_1}_{1234B}$ is contained in $\Gamma^{\mathrm{std}}_{012345}$.
\item If a fermion parity changing transition loop contains the Majorana fermion $\gamma^{e}_{0123B}$, while it contains neither $\gamma^{g^{-1}_0 g_2}_{2345B}$ nor $\gamma^{g^{-1}_0 g_1}_{1234B}$, then $\gamma^{e}_{0123B}$ is contained in $\Gamma^{\mathrm{std}}_{012345}$.
\item If a fermion parity changing transition loop contains none of the above three Majorana fermions, then it always contains $\gamma^{g^{-1}_0 g_1}_{1235A}$, which is contained in $\Gamma^{\mathrm{std}}_{012345}$.
\item If there are multiple fermion parity changing transition loops, then the order of the dangling Majorana fermions is
\begin{equation}
 \Gamma_{012345}^{\mathrm{std}}
 =\left(\gamma_{1235A}^{g_0^{-1}g_1}\right)^d
 \left(\gamma_{0123B}^{e}\right)^c
 \left(\gamma_{1234B}^{g_0^{-1}g_1}\right)^b
 \left(\gamma_{2345B}^{g_0^{-1}g_2}\right)^a.
 \label{eq:majorana-insertion-order-4d}
\end{equation}
Here each of $a,b,c,d$ equals one if the corresponding Majorana fermion is chosen, otherwise zero.
\item If there is no fermion parity changing transition loop, then $\Gamma^{\mathrm{std}}_{012345} = 1$.
\end{enumerate}
The above principles cover all the possibilities of Majorana chain decoration, and thus determine the explicit form of the operator $\Gamma^{\mathrm{std}}_{012345}$ uniquely.

Finally, we note that the \textit{non-standard $F$ move} is obtained by acting the symmetry transformation $U(g_0)$ on the standard one
\begin{equation}
 {}^{g_0}F(012345)=U(g_0)F(012345)U^\dagger(g_0).
 \label{eq:F move symmetry}
\end{equation}
Explicitly, we have
\begin{widetext}
\begin{equation}
\begin{aligned}
{}^{g_0}F(012345)
&=\nu_5(012345)^{1-2s_1(g_0)}
\left((-1)^{\omega_2(g_0,g_0^{-1}g_1)}c_{12345}^{g_1\dagger}\right)^{n_4(12345)}
\left(c_{01345}^{g_0\dagger}\right)^{n_4(01345)}
\left(c_{01235}^{g_0\dagger}\right)^{n_4(01235)}\\
&\quad\times\left(c_{02345}^{g_0}\right)^{n_4(02345)}
\left(c_{01245}^{g_0}\right)^{n_4(01245)}
\left(c_{01234}^{g_0}\right)^{n_4(01234)}X_{012345}[n_3],
\end{aligned}
\label{eq:F move nonstandard}
\end{equation}
\end{widetext}
where
\begin{equation}
X_{012345}[n_3]
:=U(g_0)X_{012345}^{\mathrm{std}}[n_3]U^\dagger(g_0).
\end{equation}
Note that only the complex fermion on $\langle12345\rangle$ has a nontrivial species $g_0^{-1}g_1$ in the standard $F$ move, so it is the only one getting a sign $(-1)^{\omega_2(g_0,g_0^{-1}g_1)}$.
The $U(1)$ phase $\nu_5$ will be complex conjugated if $g_0$ is anti-unitary, and so are all the Majorana projectors and dangling Majorana fermions in $X_{012345}$.

\subsection{Fermion parity conservation}

During the $F$ move, the fermion parity of the Majorana chain decoration may change.
This is counted by the Kasteleyn orientation of the transition loops.
By exhausting all possibilities of Majorana chain decoration involved in the $F$ move, the total fermion parity change of Majorana chain decoration can be summarized as
\begin{equation}
 \Delta P_f^\gamma
 =n_3\smile_1n_3+\omega_2\smile n_3+s_1\smile(n_3\smile_2n_3)\pmod{2}.
 \label{eq:fermion parity change F move}
\end{equation}
We can understand the three terms as follows. The first term $n_3\smile_1n_3$ exists even when $\omega_2=s_1=0$, which comes from reconnecting the Majorana dimers according to our pairing convention. On the $F$ move it reads
\begin{equation}
 \begin{aligned}
 &(n_3\smile_1n_3)(012345)=n_3(0345)n_3(0123)\\
 &\qquad+n_3(0145)n_3(1234)+n_3(0125)n_3(2345).
 \end{aligned}
 \label{eq:app-majorana-intrinsic-face-count}
\end{equation}
The second term $\omega_2\smile n_3$ comes from the non-standard 4-simplex $\langle12345\rangle$: the Majorana fermion on $\langle2345\rangle$ has the species $g_1^{-1}g_2$ in the standard 4-simplex, and the symmetry transformation from $g_1$ to $g_0$ gives a sign $(-1)^{\omega_2(012)}$, which matters only if $n_3(2345)=1$. The last term comes from the same 4-simplex when $g_0^{-1}g_1$ is anti-unitary, where the complex conjugation of $\mathrm{i}$ and the extra signs of the $B$ type Majorana fermions flip some pairing directions, and they give $s_1(01)(n_3\smile_2n_3)(12345)$.

Since the fermion parity of the whole system should conserve, the fermion parity change of the Majorana chain decoration should then be compensated by the fermion parity change of the complex fermion decoration
\begin{equation}
 \begin{aligned}
 &\mathrm{d}n_4(012345)=n_4(01234)+n_4(01235)+n_4(01245)\\
 &\qquad+n_4(01345)+n_4(02345)+n_4(12345)\pmod{2}.
 \end{aligned}
 \label{eq:majorana-point-parity-faces}
\end{equation}
This results in the second cocycle condition for classification
\begin{equation}
 \mathrm{d} n_4=\mathcal O_5^\gamma[n_3]=\Delta P_f^\gamma\pmod{2}.
 \label{eq:parity conservation}
\end{equation}

\subsection{Inverse \texorpdfstring{$F$}{F} move}
\label{sec:majorana_inverse_F_move}

After stating the definition of the $F$ move clearly, we also need to define the $\Bar{F}$ move representing the inverse process of the $F$ move.
Compared to Eq.~\eqref{eq:F move std} where the $F$ move transforms the right-hand side state to the left-hand side state, the $\Bar{F}$ move does the opposite: it transforms the left-hand state to the right-hand state.
The explicit expression for the \textit{standard $\Bar{F}$ move} is then
\begin{widetext}
\begin{equation}
\begin{aligned}
\Bar F(012345):={}&\nu_5^{-1}(012345)\Bar X_{012345}^{\mathrm{std}}[n_3](c_{01234}^{e\dagger})^{n_4(01234)}
(c_{01245}^{e\dagger})^{n_4(01245)}
(c_{02345}^{e\dagger})^{n_4(02345)}\\
&\times(c_{01235}^{e})^{n_4(01235)}
(c_{01345}^{e})^{n_4(01345)}
(c_{12345}^{g_0^{-1}g_1})^{n_4(12345)}.
\end{aligned}
\label{eq:Fbar std}
\end{equation}
\end{widetext}
where the complex fermion operators are the adjoint of those in Eq.~\eqref{eq:F move std.1}, and the operator $\Bar{X}_{012345}^{\mathrm{std}}[n_{3}]$ denotes the inverse process of $X_{012345}^{\mathrm{std}}[n_{3}]$ in Eq.~\eqref{eq:F move std.3}.
Similarly, the explicit form of $\Bar{X}_{012345}^{\mathrm{std}}[n_{3}]$ is
\begin{equation}
\Bar X_{012345}^{\mathrm{std}}
:=\Bar P_{012345}^{\mathrm{std}}\Bar\Gamma_{012345}^{\mathrm{std}}.
\label{eq:Fbar std.1}
\end{equation}
The operator $\Bar{P}_{012345}^{\mathrm{std}}$ takes a similar form as $P_{012345}^{\mathrm{std}}$ in Eq.~\eqref{eq:F move std.4}, and the only difference is that $P_{012345}^{\mathrm{std}}$ transforms the right-hand state of Eq.~\eqref{eq:F move std} to the left-hand state, while $\Bar{P}_{012345}^{\mathrm{std}}$ transforms the left-hand state to the right-hand state.
The operator $\Bar{\Gamma}_{012345}^{\mathrm{std}}$ of dangling Majorana fermions is just the Hermitian conjugate of $\Gamma_{012345}^{\mathrm{std}}$ as
\begin{equation}
\begin{aligned}
\Bar\Gamma_{012345}^{\mathrm{std}}
&:=\left(\Gamma_{012345}^{\mathrm{std}}\right)^\dagger\\
&=\left(\gamma_{2345B}^{g_0^{-1}g_2}\right)^a
\left(\gamma_{1234B}^{g_0^{-1}g_1}\right)^b
\left(\gamma_{0123B}^e\right)^c
\left(\gamma_{1235A}^{g_0^{-1}g_1}\right)^d.
\end{aligned}
\label{eq:Fbar std.2}
\end{equation}
with the same $a,b,c,d$ as the forward move.

It is important to note that the $\Bar{F}$ move is not the inverse operator of the $F$ move, i.e., $\Bar{F} F \neq \mathbb I$ and $F \Bar{F} \neq \mathbb I$ in general.
Instead, the $\Bar{F}$ move represents the inverse process of the $F$ move, i.e., $\Bar{F} F = \mathbb I$ and $F \Bar{F} = \mathbb I$ only hold when acting on specific states.
Finally, the non-standard $\Bar{F}$ move is obtained by the symmetry transformation.

\begin{figure*}
 \begin{minipage}[c]{0.66\textwidth}\centering
 \includegraphics[width=\linewidth]{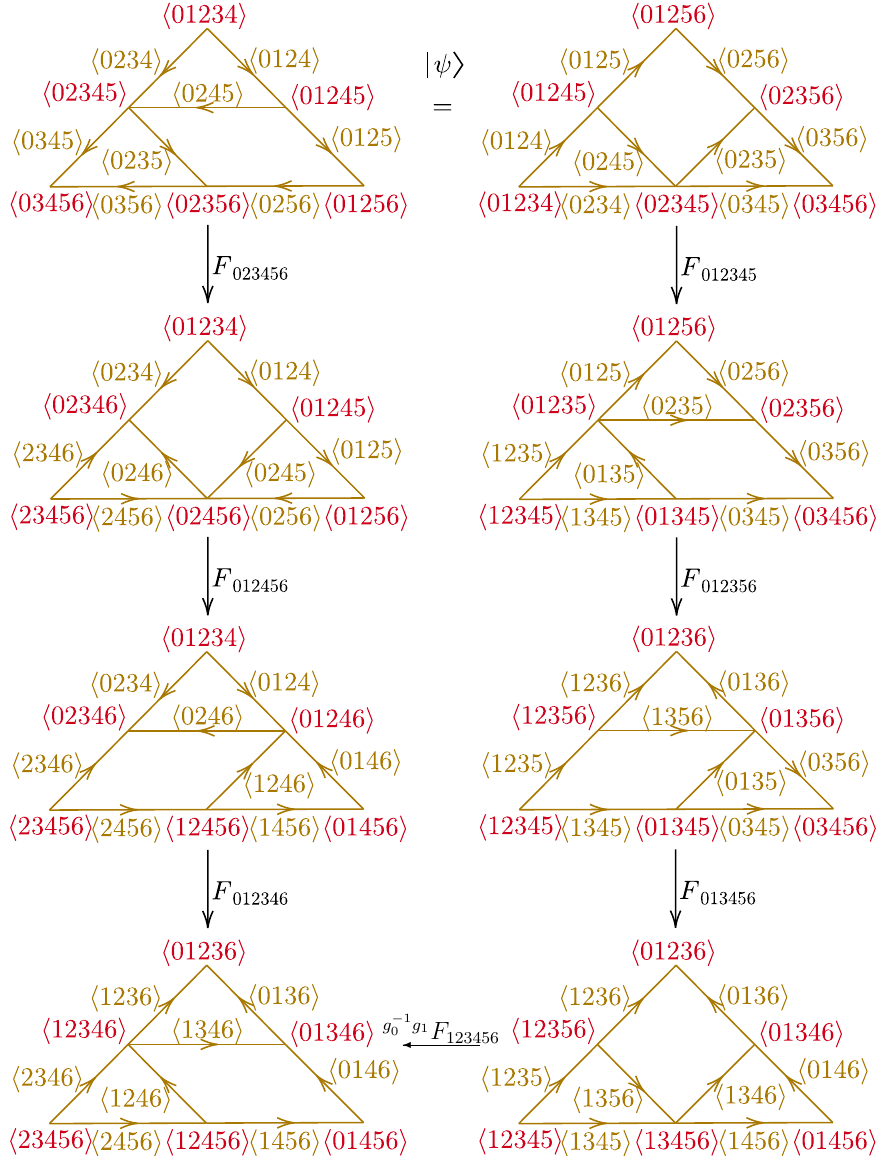}
 \end{minipage}\hfill
 \begin{minipage}[c]{0.31\textwidth}
 \caption{The superfusion heptagon compares two sequences of local moves from the top state $\ket\psi$ to the bottom-left state.
 Only the dual lattice is shown, with its outer legs omitted.
 A dual vertex represents a 4-simplex, and a link represents the tetrahedral face shared by two 4-simplices.}
 \label{fig:heptagon eq}
 \end{minipage}
\end{figure*}

\subsection{Superfusion heptagon}
\label{sec:majorana_heptagon}

Now we are ready to deal with the consistency condition called \textit{twisted cocycle equation} for the bosonic phase.
The $F$ move should satisfy the \textit{superfusion heptagon equation}, which is
\begin{widetext}
\begin{equation}
 {}^{g_0^{-1}g_1}F(123456)F(013456)F(012356)F(012345)
 =F(012346)F(012456)F(023456).
 \label{eq:heptagon eq}
\end{equation}
Note the first $F$ move ${}^{g^{-1}_0 g_1} F(123456) := U(g^{-1}_0 g_1) F( e,g^{-1}_1g_2,g^{-1}_1g_3,g^{-1}_1g_4,g^{-1}_1g_5,g^{-1}_1g_6) U^{\dagger}(g^{-1}_0 g_1)$ is non-standard.
Graphically, the superfusion heptagon equation drawn in Fig.~\ref{fig:heptagon eq} states the following: starting from a wave function in the top state labeled by $\ket{\psi}$, there are two approaches to transform this state to the bottom left state, which should result in the same wave function.
Solving this superfusion heptagon equation results in the twisted cocycle equation for the bosonic phase
\begin{equation}
 \mathrm{d}\nu_5=\mathcal O_6[n_4,n_3] = \mathcal O_6^c[n_4]\mathcal O_6^{c\gamma}[\mathrm{d}n_4]\mathcal O_6^\gamma[n_3].
 \label{eq:O6 obstrution}
\end{equation}
where the coboundary operator is defined as
\begin{equation}
\mathrm d\nu_5(0123456)
:=\frac{\nu_5^{1-2s_1(01)}(123456)\nu_5(013456)\nu_5(012356)\nu_5(012345)}
{\nu_5(012346)\nu_5(012456)\nu_5(023456)}.
\label{eq:majorana-heptagon-coboundary}
\end{equation}
\end{widetext}
The obstruction function $\mathcal{O}_6[n_4,n_3]$ can be divided into 3 parts:
\begin{enumerate}
\item $\mathcal{O}^{c}_6[n_4]$ comes from the anti-commutation relation between complex fermions and the symmetry transformation of complex fermions as
\begin{equation}
 \mathcal O_6^c[n_4]
 =(-1)^{\omega_2\smile n_4+n_4\smile_2n_4+\mathrm{d}n_4\smile_3n_4}.
 \label{eq:physical-complex-phase-4d}
\end{equation}
\item $\mathcal{O}^{c\gamma}_6[\mathrm{d}n_4]$ comes from the anti-commutation relation between complex fermions and Majorana fermions as
\begin{equation}
 \mathcal O_6^{c\gamma}[\mathrm{d}n_4]=(-1)^{\mathrm{d}n_4\smile_4\mathrm{d}n_4}.
 \label{eq:physical-mixed-phase-4d}
\end{equation}
\item $\mathcal{O}^{\gamma}_6[n_3]$ is the pure Majorana phase involved in the superfusion heptagon equation (the symmetry transformations of Majorana fermions are also contained here), whose computation is the most challenging part in this construction.
We will focus on this phase in the next subsection.
\end{enumerate}

\subsection{Majorana phase}
\label{sec:majorana_phase}

The Majorana phase is extracted by the following equation
\begin{widetext}
\begin{equation}
 \mathcal O_6^\gamma[n_3]
 =\bra\psi\Bar X_{012345}^{\mathrm{std}}\Bar X_{012356}^{\mathrm{std}}
 \Bar X_{013456}^{\mathrm{std}}\Bar X_{123456}X_{012346}^{\mathrm{std}}
 X_{012456}^{\mathrm{std}}X_{023456}^{\mathrm{std}}\ket\psi.
 \label{eq:Majorana phase}
\end{equation}
where $\ket{\psi}$ is the top state in Fig.~\ref{fig:heptagon eq}, and only $X_{123456}$ is non-standard.
Substituting $X=P\Gamma$ and $\Bar X=\Bar P\Bar\Gamma$, we have
\begin{equation}
\begin{aligned}
\mathcal O_6^\gamma[n_3]
={}&\bra\psi
\Bar P_{012345}^{\mathrm{std}}\Bar\Gamma_{012345}^{\mathrm{std}}
\Bar P_{012356}^{\mathrm{std}}\Bar\Gamma_{012356}^{\mathrm{std}}
\Bar P_{013456}^{\mathrm{std}}\Bar\Gamma_{013456}^{\mathrm{std}}
\Bar P_{123456}\Bar\Gamma_{123456}\\
&\quad\times P_{012346}^{\mathrm{std}}\Gamma_{012346}^{\mathrm{std}}
P_{012456}^{\mathrm{std}}\Gamma_{012456}^{\mathrm{std}}
P_{023456}^{\mathrm{std}}\Gamma_{023456}^{\mathrm{std}}
\ket\psi.
\end{aligned}
\label{eq:Majorana phase projectors}
\end{equation}
\end{widetext}
According to Fig.~\ref{fig:heptagon eq}, we use the Majorana transformation operators $X$ to transform the state $\ket{\psi}$ to other states step by step, and finally return to the state $\ket{\psi}$.
There may be some Berry phase accumulated during this process, which is extracted by the above equation.

As we demonstrated in Sec.~\ref{sec2.5.3}, the calculation of the Majorana phase is extremely hard: for every set of fixed $n_3$, there are so many terms to evaluate.
For each configuration of $n_3$, the pairing rules fix the Majorana dimer states of all the steps, and the transition loops tell us which dangling Majorana fermions are inserted.
Then we expand all the Majorana projectors and evaluate every term, as we did in Eq.~\eqref{eq:Majorana phase eg.2}.
Note that we must sum up all the terms before extracting the phase, because a single term only gives a $\mathbb Z_4$ phase.
After checking all the configurations, the result can be summarized as (in the additive notation of Sec.~\ref{sec:intro_notation})
\begin{widetext}
\begin{equation}
\begin{aligned}
\mathcal O^\gamma_6[n_3] ={}& \tfrac{1}{2} \Bigl[ \zeta_{2,3}(\omega_2,n_3) + \mathcal X_6(n_3)
+ ( n_3 \smile_1 n_3 ) \smile_4 ( \omega_2 \smile n_3 )
\\
&\qquad
+ ( n_3 \smile_1 n_3 ) \smile_4 ( s_1 \smile \mathrm{Sq}^1n_3 )
+ ( \omega_2 \smile n_3 ) \smile_4 ( s_1 \smile \mathrm{Sq}^1n_3 )
+ \zeta_{1,4}(s_1,\mathrm{Sq}^1n_3)
\\
&\qquad
+ ( \omega_2 \smile_1 s_1 ) \smile \mathrm{Sq}^1n_3
+ s_1 \smile ( n_3 \smile_1 n_3 )
+ s_1^2 \smile \beta^+ n_3 \Bigr] \\
&\qquad
- \tfrac{1}{4} \Bigl[ \omega_2 \smile \beta n_3 + ( \beta n_3 ) \smile_2 ( \beta n_3 ) \Bigr]
+ \mathrm{d}_{s_1}B_5^\gamma[n_3]\pmod{1} .
\end{aligned}
\label{eq:physical-majorana-phase-4d}
\end{equation}
\end{widetext}
The coboundary $\mathrm{d}_{s_1}B_5^\gamma$ can be absorbed into $\nu_5$, so we will omit it from now on and still use the symbol $\mathcal O_6^\gamma$. For unitary symmetries, Eq.~\eqref{eq:physical-majorana-phase-4d} reduces to Eq.~\eqref{eq:intro-4d-O6-gamma} in the summary, where most of the notations are already introduced. Namely, the higher cup products and the word products are evaluated by the cutting rule in Sec.~\ref{sec:intro_notation}, $\zeta_{2,3}$ and $\mathcal X_6$ are given in Eqs.~\eqref{eq:intro-zeta23} and~\eqref{eq:app-ca-x3}, and $\beta n_3=\mathrm{d}n_3/2$ is computed with the integer differential, which equals $\beta^-n_3$ in Eq.~\eqref{eq:intro_open_carry} because $n_3$ is closed here. Its parity is $[\beta n_3]_2=\mathrm{Sq}^1n_3=n_3\smile_2n_3$. The anti-unitary symmetries bring two new notations. One is another Cartan cochain
\begin{equation}
 \zeta_{1,4}(x,y)=\smile_{12314343}(x,x,y,y),
 \label{eq:app-ca-zeta1-words}
\end{equation}
evaluated by the same cutting rule, and the other is the second carry
\begin{equation}
\beta^+n_3=(\beta n_3+[\beta n_3]_2)/2, 
\end{equation}
which is also an integer.
How Eq.~\eqref{eq:physical-majorana-phase-4d} is obtained as a cochain formula is explained in Sec.~\ref{sec:cartan-adem-formulas}, and the comparison with the lattice phase is discussed in Sec.~\ref{app:majorana_projector_phase}.
We first calculate the physical Berry phase numerically upon our lattice construction, then compare it with the mathematical formula here and find that they are equivalent up to a coboundary $\mathrm{d}_{s_1}B_5^\gamma$.

\section{Construction and Classification Data from \texorpdfstring{$p+ip$}{p+ip} Superconductor Decoration}
\label{sec:pip}

In Sec.~\ref{sec:classification}, we constructed the lattice model for FSPT without the $p+ip$ superconductor decoration $n_2$, and obtained the equations for the triplet $(n_3, n_4, \nu_5)$ in Eqs.~\eqref{eq:closed-majorana-4d}, \eqref{eq:fermion parity change F move} and \eqref{eq:O6 obstrution}, which we collect here,
\begin{equation}
\begin{aligned}
\mathrm{d}n_3&=0\pmod{2},\\
\mathrm{d}n_4&=\mathcal O_5[n_3]=\mathcal O_5^{\gamma}[n_3]\pmod{2},\\
\mathrm{d}_{s_1}\nu_5&=\mathcal O_6[n_3,n_4]\\
&=\mathcal O_6^{c}[n_4]+\mathcal O_6^{c\gamma}[\mathrm{d}n_4]+\mathcal O_6^{\gamma}[n_3].
\end{aligned}
\label{eq:pip-intro-majorana-equations}
\end{equation}
We use $c$ to denote the complex fermion contribution and $\gamma$ to denote the Majorana chain contribution, and below we will further use $\psi$ to denote the $p+ip$ decoration.
In this section, we add the $p+ip$ superconductor decoration $n_2$.
Then we have four layers of data $(n_2, n_3, n_4, \nu_5)$, which should satisfy the following equations.
They are Eqs.~\eqref{eq:intro-4d-integer}--\eqref{eq:intro-4d-phase} in Sec.~\ref{sec:intro-summary} for general symmetries, while there we only showed the unitary case $s_1=0$ for clarity,
\begin{equation}
\begin{aligned}
\mathrm{d}_{s_1}n_2&=0,\\
\mathrm{d}n_3&=\mathcal O_4[n_2]=\mathcal O_4^{\psi}[n_2]\pmod{2},\\
\mathrm{d}n_4&=\mathcal O_5[n_2,n_3]\\
&=\mathcal O_5^{\gamma}[n_3]+\mathcal O_5^{\gamma\psi}[\mathrm{d}n_3]+\mathcal O_5^{\psi}[n_2]\pmod{2},\\
\mathrm{d}_{s_1}\nu_5&=\mathcal O_6[n_2,n_3,n_4]\\
&=\mathcal O_6^{c}[n_4]+\mathcal O_6^{c\gamma}+\mathcal O_6^{c\psi}\\
&\quad+\mathcal O_6^{\gamma}[n_3]+\mathcal O_6^{\gamma\psi}+\mathcal O_6^{\psi}[n_2].
\end{aligned}
\label{eq:pip-intro-general-equations}
\end{equation}
From these equations, we say that the $p+ip$ layer $n_2$ is the \textit{leading layer}, because it is just the lowest-degree nontrivial cocycle.
If nontrivial $n_2$ exists, the Majorana chain layer $n_3$ is no longer a cocycle, but a \textit{torsor} satisfying the coboundary equation, so $n_3$ is twisted by the leading layer $n_2$ through the obstruction function $\mathcal O_4[n_2]$, where $[n_2]$ means this function depends on $n_2$.
Also note that every obstruction function depends on $\omega_2$ and $s_1$, but we do not write the explicit dependencies like $\mathcal O_4[n_2; \omega_2, s_1]$ for simplicity.
Roughly speaking, from the AHSS perspective, the obstruction function $\mathcal O_4^{\psi}[n_2]$ is exactly the $\mathrm{d}_2$ cohomology operation.
However, $\mathrm{d}_2$ is not enough for the $p+ip$ decoration, and we shall also have $\mathrm{d}_3 \sim \mathcal O_5^{\psi}[n_2]$ and $\mathrm{d}_4 \sim \mathcal O_6^{\psi}[n_2]$.
These differential operators are the most important parts, while the other parts like $\mathcal O_5^{\gamma \psi}$ and $\mathcal O_6^{c\psi},\mathcal O_6^{\gamma\psi}$ are the mutual commutation relations between $c$, $\gamma$ and $\psi$, which can be obtained more easily.
In this section, we will physically construct $\mathcal O_4$ and $\mathcal O_5$ by explicit lattice calculations, and leave the pure mathematical construction of $\mathcal O_6$ to Sec.~\ref{app:obstruction-construction}.

It is well known that the $p+ip$ superconductor is a 2D chiral topological superconductor, whose boundary carries a chiral Majorana mode~\cite{read1999paired}.
Since there is no renormalization group fixed-point wave function for chiral states on a discrete lattice, we can not decorate it in the same way as the Majorana chains.
However, following Refs.~\cite{Wang2020,ning2025classification}, we can put a free-fermion $p+ip$ superconductor on the decoration plane with an infinitely large bulk gap.
Then the only degrees of freedom left at low energy are its boundary chiral Majorana modes.

The basic idea is as follows.
The $p+ip$ layers live on the planes dual to the triangles, and their boundary chiral Majorana modes run along the lines dual to the 3-simplices, where the Majorana chains $n_3$ also live.
Since we are constructing a gapped state, we gap the boundary modes on every dual line by mass terms.
On the dual line of a standard 3-simplex, we use the standard mass terms in Sec.~\ref{sec:pip_standard}, whose masses are all positive, so there is no effective Majorana chain along it.
On the dual line of a non-standard 3-simplex, the mass terms are obtained from the standard ones by the symmetry action, which may change the signs of some masses, so there can be effective Majorana chains along it (see Sec.~\ref{sec:pip_projective}).
Note that the effective Majorana chains are made of the boundary modes of the $p+ip$ layers, so they do not change the decorated Majorana chains $n_3$.
However, at the dual vertex of a 4-simplex, the mass terms of its five dual lines meet, and they need not agree with each other.
Wherever they disagree by an odd permutation of the layers, or by the sign of a mass, there is an effective Majorana zero mode bound at the dual vertex (see Sec.~\ref{sec:pip_sheet}).
In particular, the end of an effective Majorana chain along a dual line is such a mode, where the sign of a mass changes.
Since we are constructing a gapped state, these effective Majorana zero modes must be paired with each other or with the Majorana fermions $\gamma$ of the decorated Majorana chains.
In other words, the effective Majorana chains are connected to the decorated Majorana chains at the dual vertices, such that they form loops instead of open strings.
Requiring that no Majorana mode is left unpaired at a dual vertex gives the first obstruction $\mathrm{d}n_3=\mathcal O_4$, and requiring that the $F$ move conserves the fermion parity gives the second obstruction $\mathrm{d}n_4=\mathcal O_5$.

\subsection{Boundary modes and mass terms}
\label{sec:pip_sheet}\label{sec:pip_wall}\label{sec:pip_hamiltonian}

In this subsection, we introduce the basic tools to gap out the boundary chiral Majorana modes, and in the following subsections we apply them to our lattice.
Below we use $\Psi$ for the boundary chiral Majorana modes, $\psi$ for the localized \textit{effective Majorana zero modes} introduced below, and $\gamma$ for the Majorana fermions of the decorated Majorana chains.

\subsubsection{Mass terms and effective Majorana zero modes}

\begin{figure*}[!t]
\centering
\includegraphics[width=\textwidth]{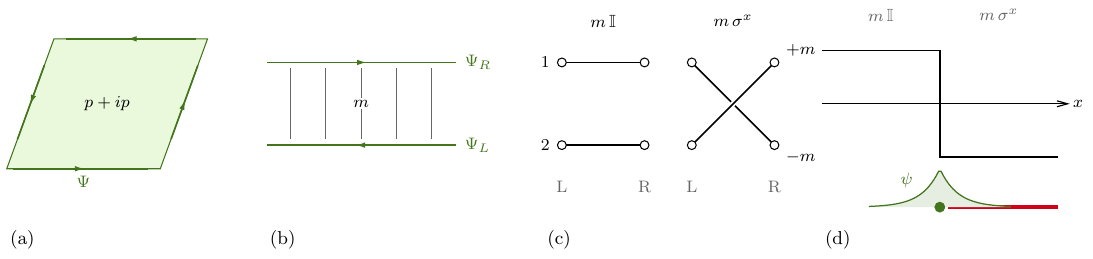}
\caption{Gapping the boundary modes of $p+ip$ layers.
(a) A $p+ip$ layer carries a chiral Majorana mode $\Psi$ on its boundary.
(b) A mass term $m$ couples an L mode and an R mode on a line where layers end.
(c) Two choices of mass terms for two layers: each layer coupled to itself, with mass matrix $m\,\mathbb I$, or the two layers exchanged, with mass matrix $m\,\sigma^x$.
(d) Mass terms $m\,\mathbb I$ for $x<0$ and $m\,\sigma^x$ for $x>0$.
The antisymmetric combination changes its mass from $+m$ to $-m$.
Relative to the left half, the right half carries an effective Majorana chain (red); its end at $x=0$ is an effective Majorana zero mode $\psi$ (green).
The same picture for one L mode and one R mode, with a mass that changes sign at $x=0$, describes the effective Majorana zero mode of Eq.~\eqref{eq:pip_bound_mode}.}
\label{fig:pip_sheet}\label{fig:pip_wall}\label{fig:pip-intrinsic:exchange}
\end{figure*}

On a line where several planes meet, some boundary modes propagate in one direction and some in the other.
Let $x$ be the coordinate along the line.
We call a mode an \textit{L mode} if it moves toward decreasing $x$, and an \textit{R mode} if it moves toward increasing $x$.\footnote{In Refs.~\cite{Wang2020,ning2025classification}, the L and R modes are called the outgoing and incoming modes, respectively.}
An L mode $\Psi_L(x)$ and an R mode $\Psi_R(x)$ can be gapped by a mass term, as shown in Fig.~\ref{fig:pip_sheet}(b):
\begin{equation}
\begin{split}
H={}&\frac{\mathrm{i}v}{2}\int \mathrm{d}x\,
 \bigl[\Psi_L(x)\partial_x\Psi_L(x)
      -\Psi_R(x)\partial_x\Psi_R(x)\bigr]\\
 &+\mathrm{i}\int \mathrm{d}x\,m(x)\Psi_L(x)\Psi_R(x).
\end{split}
\label{eq:pip_seam_hamiltonian}
\end{equation}
Here $v$ is the velocity of the boundary modes, $m(x)$ is a real mass, and we have the anti-commutation relation $\{\Psi_a(x),\Psi_b(y)\}=\delta_{ab}\delta(x-y)$.
A constant mass of either sign opens a gap $|m|$, while the two signs give two gapped states that differ by a Majorana chain along the line~\cite{kitaev2000unpaired}.
In order to count these Majorana chains consistently, we always put the L mode in the front of the mass term.
Then a positive mass means no Majorana chain, while a negative mass means one Majorana chain.

When the mass changes its sign, there is a Majorana zero mode bound at the domain wall.
For example, for a domain wall from positive to negative mass
\begin{equation}
 m(x)=\begin{cases}+m_0,&x<0,\\-m_0,&x>0,\end{cases}
 \qquad m_0>0,
\label{eq:pip_wallmass}
\end{equation}
the Majorana zero mode is
\begin{equation}
 \psi=\int \mathrm{d}x\,f(x)\bigl[\Psi_L(x)-\Psi_R(x)\bigr],
 \label{eq:pip_bound_mode}
\end{equation}
with $f(x)\propto \mathrm{e}^{-m_0|x|/v}$, which is the normalizable solution of $v\,\mathrm{d}f/\mathrm{d}x=m(x)f(x)$.
It satisfies $\psi^\dagger=\psi$ and $\psi^2=1$, just like a Majorana fermion $\gamma$ of the decorated Majorana chains.
Similarly, for a domain wall from negative to positive mass, the Majorana zero mode is
\begin{equation}
 \psi=\int \mathrm{d}x\,f(x)\bigl[\Psi_L(x)+\Psi_R(x)\bigr].
 \label{eq:pip_reversewall}
\end{equation}
Therefore, a finite interval of negative mass is just a Majorana chain with one Majorana zero mode at each end.
We call it an \textit{effective Majorana chain}, and its end an \textit{effective Majorana zero mode}, to distinguish them from the decorated Majorana chains $n_3$.

\subsubsection{Changing the mass terms}
\label{sec:pip_changing}

When several layers meet on the same line, the mass terms couple each L mode to an R mode, which is similar to the Majorana pairings in Sec.~\ref{sec2.5.1}.
It is important to note that different choices of mass terms can give different gapped states, even if all the masses are positive.
Let us consider the simplest example with two layers, whose boundary modes on the line are two L modes $\Psi_{L,1},\Psi_{L,2}$ and two R modes $\Psi_{R,1},\Psi_{R,2}$.
We can either couple each layer to itself, or couple the L mode of one layer to the R mode of the other layer, which we call exchanging the two layers, as shown in Fig.~\ref{fig:pip-intrinsic:exchange}(c):
\begin{equation}
 \begin{aligned}
 &\mathrm{i}m\bigl(\Psi_{L,1}\Psi_{R,1}
          +\Psi_{L,2}\Psi_{R,2}\bigr),\\
 &\mathrm{i}m\bigl(\Psi_{L,1}\Psi_{R,2}
          +\Psi_{L,2}\Psi_{R,1}\bigr).
 \end{aligned}
 \label{eq:pip-intrinsic:two-seams}
\end{equation}
In other words, the two choices have the mass matrices $m\,\mathbb I$ and $m\,\sigma^x$, respectively.
At first glance, all the masses are positive in both choices, so it is not obvious whether they give the same gapped state.
To compare them, we use the symmetric and antisymmetric combinations
\begin{equation}
 \Psi_{L,\pm}
   =\frac{\Psi_{L,1}\pm\Psi_{L,2}}{\sqrt{2}},\qquad
 \Psi_{R,\pm}
   =\frac{\Psi_{R,1}\pm\Psi_{R,2}}{\sqrt{2}},
 \label{eq:pip-intrinsic:change-basis}
\end{equation}
which are still Majorana modes.
In terms of them, both mass matrices become diagonal, and the two mass terms become
\begin{equation}
 \begin{aligned}
 &\mathrm{i}m\bigl(\Psi_{L,+}\Psi_{R,+}
          +\Psi_{L,-}\Psi_{R,-}\bigr),\\
 &\mathrm{i}m\bigl(\Psi_{L,+}\Psi_{R,+}
          -\Psi_{L,-}\Psi_{R,-}\bigr).
 \end{aligned}
 \label{eq:pip-intrinsic:mass-reversal}
\end{equation}
So the symmetric combination $\Psi_{L/R,+}$ always has the positive mass $+m$, while the antisymmetric combination $\Psi_{L/R,-}$ has the mass $+m$ in the first choice but $-m$ in the second one.
Since a negative mass means one Majorana chain, the two choices differ by one Majorana chain, which is carried by the antisymmetric combination.
More generally, two choices of mass terms differ by a Majorana chain iff the determinants of their mass matrices have opposite signs, e.g., $\det(m\,\mathbb I)=m^2>0$ while $\det(m\,\sigma^x)=-m^2<0$.

Now, as shown in Fig.~\ref{fig:pip-intrinsic:exchange}(d), we use the first choice for $x<0$ and the second one for $x>0$.
The symmetric combination keeps its positive mass everywhere, while the mass of the antisymmetric combination changes from $+m$ to $-m$ at $x=0$, which is a domain wall of the mass.
Therefore, there is an effective Majorana zero mode bound at $x=0$ as in Eq.~\eqref{eq:pip_bound_mode}.
Equivalently, compared to the left half, the right half carries one effective Majorana chain, whose end is this effective Majorana zero mode.

The same argument works for any number of layers.
A general choice of mass terms can be reached by a sequence of exchanges of two layers, where each exchange adds one Majorana chain, and two Majorana chains on the same line cancel each other.
Therefore, two choices of mass terms for the same layers differ by an effective Majorana chain iff they differ by an odd permutation (whose matrix has a negative determinant).
In other words, where two choices of mass terms meet, an odd number of effective Majorana zero modes is bound if the permutation is odd, and an even number otherwise.
In particular, we will meet the following situation in Sec.~\ref{sec:pip_vertex_modes}: the layers are ordered as two groups $(a_1,\ldots,a_n,b_1,\ldots,b_{n'})$, and we want to exchange the two groups to get $(b_1,\ldots,b_{n'},a_1,\ldots,a_n)$.
This can be done by moving each $b_j$ across all the $a_i$ one by one, where each step exchanges two neighboring layers.
So it takes $nn'$ exchanges in total, which leaves $nn'\bmod2$ effective Majorana chains.
For example, for $n=1$ and $n'=2$, we have $(a_1,b_1,b_2)\to(b_1,a_1,b_2)\to(b_1,b_2,a_1)$, which takes two exchanges and leaves no effective Majorana chain.

\subsubsection{Symmetry of the effective Majorana zero modes}
\label{sec:pip_mode_symmetry}\label{sec:pip_endpointlaw}\label{sec:pip_omegaprime}

Since an effective Majorana zero mode is a combination of the boundary modes as Eqs.~\eqref{eq:pip_bound_mode} and~\eqref{eq:pip_reversewall}, its symmetry transformation follows from those of the boundary modes, Eqs.~\eqref{eq:sym trans p+ip R} and~\eqref{eq:sym trans p+ip L}.
Below we denote by $\psi^\sigma$ an effective Majorana zero mode whose boundary modes have the species $\sigma$.

Let us first consider a unitary symmetry $g$.
According to Eqs.~\eqref{eq:sym trans p+ip R} and~\eqref{eq:sym trans p+ip L}, $U(g)$ keeps the L and R modes, changes their species from $\sigma$ to $g\sigma$, and gives the same sign $(-1)^{\widetilde{\omega}_2(g,\sigma)}$ to both of them.
So it does not change the mass $m(x)$, and only changes the species of the effective Majorana zero mode:
\begin{equation}
 U(g)\psi^\sigma U^\dagger(g)
 =(-1)^{\widetilde{\omega}_2(g,\sigma)}\psi^{g\sigma}.
 \label{eq:pip_residual_unitary}
\end{equation}

Now we consider an anti-unitary symmetry $g$.
Forgetting the species and the signs $(-1)^{\widetilde{\omega}_2}$ for the moment, Eqs.~\eqref{eq:sym trans p+ip R} and~\eqref{eq:sym trans p+ip L} become
\begin{equation}
 U(g)\Psi_LU^\dagger(g)=\Psi_R,\qquad
 U(g)\Psi_RU^\dagger(g)=-\Psi_L.
\end{equation}
Namely, $U(g)$ reverses the moving directions of the boundary modes, which is just what a time reversal does.
Then the mass term becomes
\begin{equation}
 \begin{aligned}
 U(g)\bigl[\mathrm{i}m(x)\Psi_L\Psi_R\bigr]U^\dagger(g)
 &=-\mathrm{i}m(x)\Psi_R(-\Psi_L)\\
 &=-\mathrm{i}m(x)\Psi_L\Psi_R,
 \end{aligned}
 \label{eq:pip_mass_antiunitary}
\end{equation}
where the first minus sign comes from complex conjugating $\mathrm{i}$, and in the last step we put the L mode in the front again.
So an anti-unitary symmetry changes the mass $m(x)$ to $-m(x)$.
In particular, a domain wall from positive to negative mass, which we denote by $[+\!\to\!-]$, becomes a domain wall from negative to positive mass, which we denote by $[-\!\to\!+]$, and vice versa.
We can also see this directly from the effective Majorana zero modes~\eqref{eq:pip_bound_mode} and~\eqref{eq:pip_reversewall}:
$\Psi_L-\Psi_R$ of $[+\!\to\!-]$ is mapped to $\Psi_R+\Psi_L$, which is the one of $[-\!\to\!+]$, while $\Psi_L+\Psi_R$ of $[-\!\to\!+]$ is mapped to $\Psi_R-\Psi_L=-(\Psi_L-\Psi_R)$, which is the one of $[+\!\to\!-]$ with an extra minus sign.
Adding back the species and the signs, we have
\begin{equation}
\begin{aligned}
 U(g)\psi^\sigma[+\!\to\!-]U^\dagger(g)
 &=(-1)^{\widetilde{\omega}_2(g,\sigma)}\psi^{g\sigma}[-\!\to\!+],\\
 U(g)\psi^\sigma[-\!\to\!+]U^\dagger(g)
 &=(-1)^{\widetilde{\omega}_2(g,\sigma)+1}\psi^{g\sigma}[+\!\to\!-].
\end{aligned}
 \label{eq:pip_residual_antiunitary_A}
\end{equation}
Note that applying the anti-unitary symmetry twice gives an extra minus sign, which is exactly the reason why the boundary modes carry $\widetilde\omega_2=\omega_2+s_1\smile s_1$ rather than $\omega_2$.

Although Eqs.~\eqref{eq:pip_residual_unitary} and~\eqref{eq:pip_residual_antiunitary_A} contain $\widetilde\omega_2$, an effective Majorana zero mode transforms exactly like a Majorana fermion of the decorated Majorana chains in Eqs.~\eqref{eq:sym trans Majorana A} and~\eqref{eq:sym trans Majorana B}, whose signs only contain $\omega_2$.
Namely, if $\sigma$ is unitary, $\psi^\sigma[+\!\to\!-]$ transforms like $\gamma^\sigma_{ijkl,A}$ and $\psi^\sigma[-\!\to\!+]$ transforms like $\gamma^\sigma_{ijkl,B}$, while if $\sigma$ is anti-unitary, it is the other way around.
For example, an anti-unitary $g$ maps $\psi^e[+\!\to\!-]$ to $\psi^g[-\!\to\!+]$ without any sign, just as it maps $\gamma^e_{ijkl,A}$ to $\gamma^g_{ijkl,A}$.
Applying $g$ once more, $\psi^g[-\!\to\!+]$ gets the sign $(-1)^{\widetilde\omega_2(g,g)+1}$, which equals $(-1)^{\omega_2(g,g)}$ because $\widetilde\omega_2(g,g)=\omega_2(g,g)+1$, so it is again the same as the sign of $\gamma^g_{ijkl,A}$.
This works in general, because an anti-unitary symmetry reverses the direction of the domain wall and, at the same time, turns a unitary species into an anti-unitary one and vice versa, while a unitary symmetry changes neither of them.
So we can always regard an effective Majorana zero mode as a Majorana fermion of type $A$ or $B$ with the same species $\sigma$.

Finally, a Majorana pairing containing effective Majorana zero modes transforms in the same way as in Sec.~\ref{sec2.5.1}.
Namely, for a pairing $-\mathrm{i}\psi_1\psi_2=1$, we multiply the two signs that $\psi_1$ and $\psi_2$ get from the symmetry action, together with the sign $(-1)^{s_1(g)}$ from complex conjugating $\mathrm{i}$, and reverse the pairing direction if the product is $-1$.
For example, let $\psi_1$ and $\psi_2$ be both at domain walls from negative to positive mass.
Under an anti-unitary symmetry, each of them gets a minus sign from Eq.~\eqref{eq:pip_residual_antiunitary_A}, and the two minus signs cancel.
However, complex conjugating $\mathrm{i}$ gives another minus sign, so the pairing direction is reversed.

\subsection{Standard mass terms}
\label{subsec:pip-intrinsic}\label{sec:pip_standard}

Following Ref.~\cite{Wang2020}, to gap out the boundary chiral Majorana modes on our lattice, we need to add mass terms on the line dual to every 3-simplex.
Similar to the standard Majorana pairing in Sec.~\ref{sec2.5.1}, we first fix the mass terms on the standard 3-simplex $\langle0123\rangle$, whose vertices carry $e$, $g_0^{-1}g_1$, $g_0^{-1}g_2$ and $g_0^{-1}g_3$, and the mass terms on all the other 3-simplices are obtained by the symmetry action.
For simplicity, we only consider nonnegative $n_2$ in the main text, while the negative $n_2$ (layers of $p-ip$) is reduced to the nonnegative case in Appendix~\ref{app:pip_signed}.

Four planes meet on the line dual to $\langle0123\rangle$, namely the planes dual to its four triangles.
The modes of $\langle012\rangle$ and $\langle023\rangle$ are L modes, while the modes of $\langle123\rangle$ and $\langle013\rangle$ are R modes.
This is because they have opposite signs in the boundary orientation $\partial\langle0123\rangle=\langle123\rangle-\langle023\rangle+\langle013\rangle-\langle012\rangle$, so their boundary modes run along the dual line in opposite directions.
Since we are constructing a gapped state, the numbers of L and R modes must be equal, namely the chiral central charge along the dual line must vanish.
This is exactly the integer cocycle condition $\mathrm{d}_{s_1}n_2=0$:
\begin{equation}
\begin{aligned}
(\mathrm{d}_{s_1}n_2)(0123)={}&(-1)^{s_1(01)}n_2(123)-n_2(023)\\
                  &+n_2(013)-n_2(012)=0.
\end{aligned}
\label{eq:pip_integer_closure}
\end{equation}
Note that there is a sign $(-1)^{s_1(01)}$ because $n_2(123)$ counts the layers of $\langle123\rangle$ with the chirality defined by its first vertex $1$, which is opposite to the one defined by the vertex $0$ if $g_0^{-1}g_1$ is anti-unitary.

Now we add the mass terms, which couple each L mode to an R mode.
As we have seen in Sec.~\ref{sec:pip_changing}, different ways of coupling them can give different gapped states, so we must fix one way on every dual line.
We use the following rule.
First, we line up the L modes in a list: the layers of $\langle012\rangle$ come first and then the layers of $\langle023\rangle$, where the layers of the same triangle are in increasing order of $\alpha$.
Similarly, we line up the R modes: the layers of $\langle123\rangle$ come first and then the layers of $\langle013\rangle$.
Namely,
\begin{equation}
\begin{aligned}
&(\Psi_{L,1},\ldots,\Psi_{L,N})\\
&\quad=(\Psi_{012,1},\ldots,\Psi_{012,n_2(012)},\Psi_{023,1},\ldots,\Psi_{023,n_2(023)}),\\
&(\Psi_{R,1},\ldots,\Psi_{R,N})\\
&\quad=(\Psi_{123,1},\ldots,\Psi_{123,n_2(123)},\Psi_{013,1},\ldots,\Psi_{013,n_2(013)}),
\end{aligned}
\label{eq:pip_standard_lists}
\end{equation}
where $N=n_2(012)+n_2(023)$.
Here we omit the label L or R and the species of the modes: the modes of $\langle123\rangle$ have the species $g_0^{-1}g_1$, while all the others have the species $e$.
Then we couple the L mode and the R mode at the same position with a positive mass,
\begin{equation}
 H^{\mathrm{std}}_{0123}=\mathrm{i}m\int \mathrm{d}x\sum_{r=1}^{N}\Psi_{L,r}(x)\Psi_{R,r}(x),\qquad m>0.
 \label{eq:pip_standard_mass}
\end{equation}
We call them the \textit{standard mass terms}, following Ref.~\cite{Wang2020}.
Since all the masses are positive, there is no effective Majorana chain along the dual line, and $n_3(0123)$ is the only Majorana chain on it.

\begin{figure}[tp]
\centering
\includegraphics[width=\columnwidth]{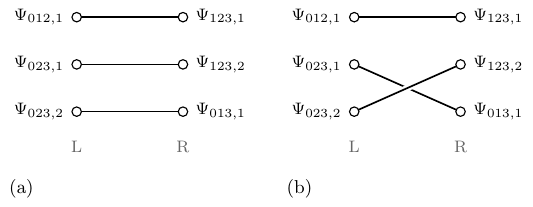}
\caption{Mass terms on the line dual to $\langle0123\rangle$, where $\langle012\rangle$ and $\langle013\rangle$ carry one layer each, and $\langle023\rangle$ and $\langle123\rangle$ carry two layers each.
(a) The standard mass terms~\eqref{eq:pip_standard_example} couple the L mode and the R mode at the same position of the two lists, and the lines never cross.
(b) Another choice, where the partners of $\Psi_{023,1}$ and $\Psi_{023,2}$ are exchanged.
It differs from (a) by one effective Majorana chain.}
\label{fig:pip_standard_mass}
\end{figure}

For example, let $\langle012\rangle$ and $\langle013\rangle$ carry one layer each, and $\langle023\rangle$ and $\langle123\rangle$ carry two layers each.
The two lists are $(\Psi_{012,1},\Psi_{023,1},\Psi_{023,2})$ and $(\Psi_{123,1},\Psi_{123,2},\Psi_{013,1})$, so the standard mass terms are
\begin{equation}
 \mathrm{i}m\bigl(\Psi_{012,1}\Psi_{123,1}+\Psi_{023,1}\Psi_{123,2}+\Psi_{023,2}\Psi_{013,1}\bigr),
 \label{eq:pip_standard_example}
\end{equation}
as shown in Fig.~\ref{fig:pip_standard_mass}(a), where we omit the integral for convenience.
Fig.~\ref{fig:pip_standard_mass}(b) shows another choice for the same modes, where the partners of $\Psi_{023,1}$ and $\Psi_{023,2}$ are exchanged.
It differs from the standard one by an exchange of two layers, so it differs by one effective Majorana chain (see Sec.~\ref{sec:pip_changing}).

The order of the two lists is our convention, and we choose it for the following reason.
A mass term gaps the L mode of one layer against the R mode of another layer, so the two layers are glued into one layer that bends across the line.
So we can follow a layer across the line, from a plane with L modes to a plane with R modes.
In Fig.~\ref{fig:pip_standard_mass}(a), we follow the three layers from left to right: the first one goes from $\langle012\rangle$ to $\langle123\rangle$, the second one from $\langle023\rangle$ to $\langle123\rangle$, and the third one from $\langle023\rangle$ to $\langle013\rangle$, and the lines never cross.
In general, following the layers across the dual line just replaces the two adjacent blocks of $\langle012\rangle$ and $\langle023\rangle$ by the two adjacent blocks of $\langle123\rangle$ and $\langle013\rangle$, while the order of the individual layers does not change.
We will see why this is convenient in Sec.~\ref{sec:pip_vertex_modes}, where several dual lines meet at a point.

On any other 3-simplex $\langle ijkl\rangle$, we just replace $0,1,2,3$ by $i,j,k,l$, so the L modes are listed as $(\langle ijk\rangle,\langle ikl\rangle)$ and the R modes as $(\langle jkl\rangle,\langle ijl\rangle)$.
If $g_i\neq e$, the mass terms are obtained by acting $U(g_i)$ on the standard ones, which may change the signs of some masses, as we will see in Sec.~\ref{sec:pip_projective}.

\subsection{Effective Majorana zero modes}
\label{sec:pip_d2_physical}

\subsubsection{Intrinsic modes from layer exchange}
\label{sec:pip_vertex_modes}\label{sec:pip_sources}

\begin{figure}[tp]
\centering
\includegraphics[width=.6\columnwidth]{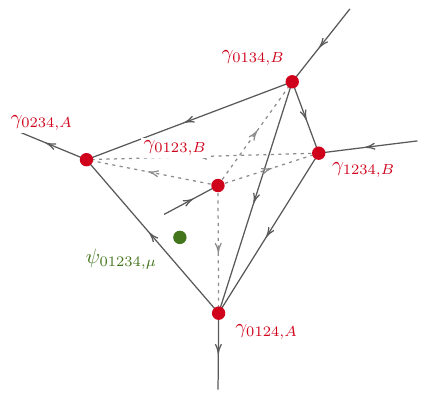}
\caption{An effective Majorana zero mode $\psi_{01234,\mu}$ at the dual vertex of $\langle01234\rangle$, inside the resolved 4-simplex and separate from the Majorana modes $\gamma$ on its five faces.
Thin gray arrows give the orientations of the resolved dual lattice.}
\label{fig:pip_anatomy}
\end{figure}

The five dual lines of the 3-simplices of $\langle01234\rangle$ meet at its dual vertex, as shown in Fig.~\ref{fig:pip_anatomy}.
Their mass terms can disagree there in two ways: by a permutation of the layers, which we discuss in this subsection, or by the sign of a mass, which we discuss in the next subsection.
Each disagreement binds effective Majorana zero modes at the dual vertex.
To compare the layers of different triangles, we count all of them with the chirality defined by the vertex $0$, so the triangle $\langle ijk\rangle$ carries $(-1)^{s_1(0i)}n_2(ijk)$ such layers.
Here we only consider the case where these numbers are nonnegative, and the negative case is reduced to it in Appendix~\ref{app:pip_signed}.

\begin{figure*}[tp]
\centering
\includegraphics{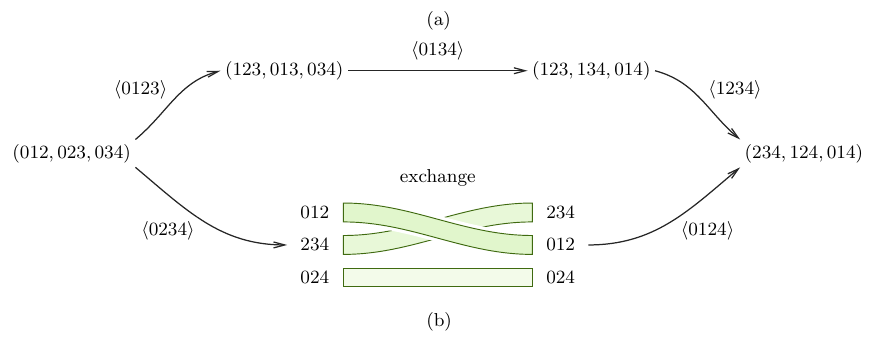}
\caption{The two paths across the dual lines around the dual vertex of $\langle01234\rangle$, read from left to right.
(a) Across $\langle0123\rangle$, $\langle0134\rangle$, and $\langle1234\rangle$ the order of the layers never changes.
(b) Across $\langle0234\rangle$ and $\langle0124\rangle$: after the mass term of $\langle0234\rangle$, the layers of $\langle012\rangle$ and $\langle234\rangle$ must be exchanged before the mass term of $\langle0124\rangle$.
The green ribbons show this exchange; the layers of $\langle024\rangle$ pass through unchanged.}
\label{fig:pip-intrinsic:4-simplex}
\end{figure*}

The first kind of effective Majorana zero modes is present even when $\omega_2=s_1=0$.
As shown in Fig.~\ref{fig:pip-intrinsic:4-simplex}, let us follow the layers of $(\langle012\rangle,\langle023\rangle,\langle034\rangle)$ across the dual lines around the dual vertex, one line at a time, to the layers of $(\langle234\rangle,\langle124\rangle,\langle014\rangle)$.
There are two paths.
Along the first path, Fig.~\ref{fig:pip-intrinsic:4-simplex}(a), across $\langle0123\rangle$, $\langle0134\rangle$ and $\langle1234\rangle$, each line replaces two adjacent triangles by two adjacent triangles, so the order of the layers never changes.
Along the second path, Fig.~\ref{fig:pip-intrinsic:4-simplex}(b), the line $\langle0234\rangle$ gives $(\langle012\rangle,\langle234\rangle,\langle024\rangle)$, and the next line $\langle0124\rangle$ glues $\langle012\rangle$ to $\langle024\rangle$, which are not adjacent.
So the layers of $\langle012\rangle$ and $\langle234\rangle$ must be exchanged first.
Therefore, the two paths are two choices of mass terms for the same boundary modes, which meet at the dual vertex and differ by exchanging the layers of $\langle012\rangle$ with the layers of $\langle234\rangle$.
In other words, the dual vertex is a domain wall between them, just like $x=0$ in Fig.~\ref{fig:pip-intrinsic:exchange}(d).
This exchange consists of one elementary exchange for every layer of $\langle012\rangle$ and every layer of $\langle234\rangle$.
We let these elementary exchanges happen one after another in a small neighborhood of the dual vertex, as shown in Fig.~\ref{fig:pip_histories}(a), and each of them is a two-layer domain wall of Fig.~\ref{fig:pip-intrinsic:exchange}(d) binding one effective Majorana zero mode.
So we get $n_2(012)\,(-1)^{s_1(02)}n_2(234)$ effective Majorana zero modes at the dual vertex, which we call \textit{intrinsic}.
Their parity is just the cup product,
\begin{equation}
 (n_2\smile n_2)(01234)=n_2(012)n_2(234)\pmod{2}.
 \label{eq:pip-intrinsic:cup-product}
\end{equation}
The sign $(-1)^{s_1(02)}$ drops out modulo two, but we keep it in the number of the modes, because this number itself, not only its parity, will be needed when we pair the modes in Sec.~\ref{sec:pip_d3_physical}.

For example, let us take $\omega_2=s_1=0$ and
\begin{equation}
 \begin{gathered}
 n_2(012)=n_2(034)=n_2(123)\\
 =n_2(124)=n_2(134)=n_2(234)=1,
 \end{gathered}
 \label{eq:pip-intrinsic:example-data}
\end{equation}
while the other four triangles have $n_2=0$.
\label{app:pip_gluing_example}
These data satisfy the cocycle condition on all the five 3-simplices, for example, $1=1$ on $\langle0123\rangle$ and $1+1=1+1$ on $\langle1234\rangle$, while keeping only $n_2(012)=n_2(234)=1$ would violate it.
The standard mass terms are (we omit the layer index and the species)
\begin{equation}
 \begin{array}{c@{\quad}l}
 \langle0123\rangle & \mathrm{i}m\Psi_{012}\Psi_{123},\\[2pt]
 \langle0134\rangle & \mathrm{i}m\Psi_{034}\Psi_{134},\\[2pt]
 \langle1234\rangle & \mathrm{i}m(\Psi_{123}\Psi_{234}+\Psi_{134}\Psi_{124}),\\[2pt]
 \langle0234\rangle & \mathrm{i}m\Psi_{034}\Psi_{234},\\[2pt]
 \langle0124\rangle & \mathrm{i}m\Psi_{012}\Psi_{124},
 \end{array}
 \label{eq:pip-intrinsic:example-masses}
\end{equation}
where the first field in every mass term is an L mode.
Now we follow the layers of $(\langle012\rangle,\langle034\rangle)$ to the layers of $(\langle234\rangle,\langle124\rangle)$.
Along the first path in Fig.~\ref{fig:pip-intrinsic:4-simplex}(a), they go as
\begin{equation}
 \langle012\rangle\to\langle123\rangle\to\langle234\rangle,\qquad
 \langle034\rangle\to\langle134\rangle\to\langle124\rangle,
 \label{eq:pip-intrinsic:example-first-routing}
\end{equation}
so the order of the two layers does not change.
Along the second path in Fig.~\ref{fig:pip-intrinsic:4-simplex}(b), they go as
\begin{equation}
 \langle012\rangle\to\langle124\rangle,\qquad\langle034\rangle\to\langle234\rangle,
 \label{eq:pip-intrinsic:example-second-routing}
\end{equation}
so the two layers are exchanged.
These are the two choices of mass terms in Eq.~\eqref{eq:pip-intrinsic:two-seams}.
So although all the masses are positive, the two paths differ by one exchange, which binds one effective Majorana zero mode at the dual vertex, in agreement with $n_2(012)n_2(234)=1$ in Eq.~\eqref{eq:pip-intrinsic:cup-product}.

\subsubsection{Projective modes from the symmetry action}
\label{sec:pip_projective}

The second kind of effective Majorana zero modes comes from the symmetry action on a non-standard 3-simplex, similar to the Majorana chains in Sec.~\ref{sec:classification}.
Let us take the standard 4-simplex $\langle01234\rangle$, whose vertex $i$ carries $g_0^{-1}g_i$.
Its four 3-simplices containing the vertex $0$, namely $\langle0123\rangle$, $\langle0124\rangle$, $\langle0134\rangle$ and $\langle0234\rangle$, are standard and carry the standard mass terms~\eqref{eq:pip_standard_mass} directly.
The fifth one $\langle1234\rangle$ has the group element $g_0^{-1}g_1$ at its first vertex, so it is non-standard.
Its standard form is obtained by acting $(g_0^{-1}g_1)^{-1}$ on it, so that its vertices $1,2,3,4$ carry $e$, $g_1^{-1}g_2$, $g_1^{-1}g_3$ and $g_1^{-1}g_4$, and its actual mass terms are the standard ones acted on by $U(g_0^{-1}g_1)$.

Acting $U(g_0^{-1}g_1)$, a mass term of $\langle1234\rangle$ can get a sign in two ways.
The first one comes from the species.
According to Eqs.~\eqref{eq:sym trans p+ip R} and~\eqref{eq:sym trans p+ip L}, $U(g)$ changes the species of a boundary mode from $\sigma$ to $g\sigma$ with a sign $(-1)^{\widetilde\omega_2(g,\sigma)}$, so a mass term $\mathrm{i}m\Psi^{\sigma}_L\Psi^{\tau}_R$ is multiplied by $(-1)^{\widetilde\omega_2(g,\sigma)+\widetilde\omega_2(g,\tau)}$.
The second one comes from the anti-unitarity.
If $g_0^{-1}g_1$ is anti-unitary, $U(g_0^{-1}g_1)$ also reverses the masses, as in Eq.~\eqref{eq:pip_mass_antiunitary}.
However, in this case the standard form of $\langle1234\rangle$ only contains $p-ip$ layers, because we count the layers with the chirality defined by the vertex $0$, which is opposite to the one defined by the vertex $1$.
For $p-ip$ layers, the roles of the L and R modes are exchanged (see Appendix~\ref{app:pip_signed}), so their standard masses are already negative when we put the L mode in the front, and $U(g_0^{-1}g_1)$ just reverses them back to positive masses.
So the anti-unitarity does not give any extra sign, and a mass term of $\langle1234\rangle$ only gets the sign from the species.

In the standard form of $\langle1234\rangle$, the triangles $\langle123\rangle$, $\langle124\rangle$ and $\langle134\rangle$ have the first vertex $1$ and hence the species $e$, while the triangle $\langle234\rangle$ has the first vertex $2$ and hence the species $g_1^{-1}g_2$.
Acting $U(g_0^{-1}g_1)$, the first three triangles get the species $g_0^{-1}g_1$ with a trivial sign $(-1)^{\widetilde\omega_2(g_0^{-1}g_1,e)}=1$, while the layers of $\langle234\rangle$ get the species $g_0^{-1}g_2$ with a sign $(-1)^{\widetilde\omega_2(g_0^{-1}g_1,g_1^{-1}g_2)}=(-1)^{\widetilde\omega_2(012)}$.
Now let us follow one layer of $\langle234\rangle$ near the dual vertex.
Its plane ends on the dual lines of $\langle0234\rangle$ and $\langle1234\rangle$.
On $\langle0234\rangle$, which is standard, its boundary mode has the species $g_0^{-1}g_2$ and a positive mass.
On $\langle1234\rangle$, the same mode with the same species has its mass multiplied by $(-1)^{\widetilde\omega_2(012)}$.
So if $\widetilde\omega_2(012)=1$, the mass along the boundary of this layer changes its sign at the dual vertex.
This is a mass domain wall, which binds one effective Majorana zero mode as in Eq.~\eqref{eq:pip_reversewall}.
No other layer changes its mass, so we get $\widetilde\omega_2(012)\,(-1)^{s_1(02)}n_2(234)$ effective Majorana zero modes, one in each layer of $\langle234\rangle$, which we call \textit{projective} modes.
Their parity is also a cup product,
\begin{equation}
 (\widetilde\omega_2\smile n_2)(01234)=\widetilde\omega_2(012)n_2(234)\pmod{2}.
 \label{eq:pip-projective:cup-product}
\end{equation}

\subsubsection{The first obstruction}
\label{sec:pip_first_obstruction}

In summary, the dual vertex of $\langle01234\rangle$ carries
\begin{equation}
 \bigl[n_2(012)+\widetilde{\omega}_2(012)\bigr](-1)^{s_1(02)}n_2(234)
 \label{eq:pip_resinventory4}
\end{equation}
effective Majorana zero modes $\psi_{01234,1},\psi_{01234,2},\ldots$, including the intrinsic ones and the projective ones.
On any other 4-simplex $\langle v_0v_1v_2v_3v_4\rangle$, we just replace $0,1,2,3,4$ by $v_0,\ldots,v_4$, so its modes belong to the layers of $\langle v_0v_1v_2\rangle$ and $\langle v_2v_3v_4\rangle$.
Within an $F$ move, all layers are counted with the chirality defined by the first vertex of the move (see Appendix~\ref{app:pip_matching}).

Since we are constructing a gapped state, there should be no unpaired Majorana mode at a dual vertex, so the number of Majorana modes there must be even. At the dual vertex of $\langle01234\rangle$, the decorated Majorana chains contribute $\mathrm{d}n_3$ ends, and the effective Majorana zero modes contribute $n_2\smile n_2+\widetilde\omega_2\smile n_2$ modulo two. This leads to the first obstruction
\begin{equation}
 \mathrm{d}n_3=\mathcal O_4^{\psi}[n_2]=(n_2+\widetilde\omega_2)\smile n_2\pmod{2}.
 \label{eq: p+ip O4}
\end{equation}
The term $n_2\smile n_2$ comes from the layer exchange, while the term $\widetilde\omega_2\smile n_2$ comes from the symmetry action. Without the $p+ip$ decoration, Eq.~\eqref{eq: p+ip O4} reduces to the closed Majorana chain condition $\mathrm{d}n_3=0$.

Note that the individual effective Majorana zero modes depend on our choices, but only the cohomology class of $\mathcal O_4^\psi$ matters. For example, changing the mass terms on one 3-simplex by an odd permutation adds an effective Majorana chain along its dual line, which moves an effective Majorana zero mode from one end of the line to the other, and this has the same effect as changing $n_3$ on that 3-simplex. Similarly, a different sign convention for the species brings an extra coboundary to $\widetilde\omega_2$, and this is again absorbed by $n_3$. So the decoration $n_2$ is obstructed iff the class of $(n_2+\widetilde\omega_2)\smile n_2$ is nonzero.

On the other hand, in Table~\ref{tb:obstruction function correspondence}, we observe a nice correspondence between the obstruction functions from the $p+ip$ layer to the Majorana chain layer in $d$ dimensions and from the Majorana chain layer to the complex fermion layer in $(d-1)$ dimensions. This correspondence can be understood very clearly from the mathematical point of view. The AHSS requires that the first cohomology operation from one layer to the next layer ($p+ip$ to Majorana, Majorana to complex fermion, complex fermion to bosonic state) must be the Steenrod square $\mathrm{Sq}^2$. This explains why the term $\mathrm{Sq}^2(n_2) = n_2 \smile n_2$ should be in Eq.~\eqref{eq: p+ip O4}. Then how about the other terms related to $\omega_2$ and $s_1$? If $\omega_2$ and $s_1$ are trivial, we are working with the classifying space $BG_b$ and the ordinary Steenrod square $\mathrm{Sq}^2$. However, if $\omega_2$ and $s_1$ are turned on, then the classifying space is some twisted space instead of $BG_b$ itself. This twist affects the form of the cohomology operation, and the Steenrod square now takes a twisted form
\begin{equation}
\mathrm{Sq}^2_{\omega_2, s_1} (n) = \mathrm{Sq}^2(n) + s_1 \smile \mathrm{Sq}^1(n) + \omega_2 \smile n ,
\label{eq:twisted-sq2}
\end{equation}
which is exactly what we obtained in our formulas. Note that for the integer cocycle $n_2$, the term $s_1\smile\allowbreak\mathrm{Sq}^1(n_2)=s_1\smile(n_2\smile_1n_2)$ differs from $s_1\smile s_1\smile n_2$ only by a coboundary [see Eq.~\eqref{eq:4d_digit_differential}], so Eq.~\eqref{eq: p+ip O4} with $\widetilde\omega_2=\omega_2+s_1\smile s_1$ indeed takes this twisted form.

\begin{table*}[!t]
\centering
\caption{There is a nice correspondence between obstruction functions from the $p+ip$ layer to the Majorana chain layer in $d$ dimensions and from the Majorana chain layer to the complex fermion layer in $(d-1)$ dimensions.
The origin of this correspondence is that the AHSS requires that the first cohomology operation from one layer to the next layer must be the Steenrod square $\mathrm{Sq}^2$, or its twisted form $\mathrm{Sq}^2_{\omega_2, s_1}$ when $\omega_2, s_1$ are turned on.
The formulas here are written up to coboundaries.}
\label{tb:obstruction function correspondence}
\begingroup
\renewcommand{\arraystretch}{1.3}
\begin{ruledtabular}
\begin{tabular}{lcc}
Obstruction function (mod 2) & $p+ip\to$ Majorana chain & Majorana chain $\to$ complex fermion\\
\hline
$\mathrm{d}n_1=\omega_2\smile n_0$ & $2+1$D & $1+1$D\\
$\mathrm{d}n_2=\omega_2\smile n_1+s_1\smile n_1\smile n_1$ & $3+1$D & $2+1$D\\
$\mathrm{d}n_3=(\omega_2+n_2)\smile n_2+s_1\smile(n_2\smile_1n_2)$ & $4+1$D & $3+1$D\\
\end{tabular}
\end{ruledtabular}
\endgroup
\end{table*}

\subsection{Fermion parity conservation}
\label{sec:pip_d3_physical}

Now we pair all the Majorana modes at each dual vertex, compare the pairing states before and after an $F$ move, and count the fermion parity change.
The $F$ move redistributes the $p+ip$ layers among the 4-simplices, so two effective Majorana zero modes paired in one 4-simplex may end up in different 4-simplices, where they are paired differently.
This re-pairing can change the fermion parity, which is the origin of the second obstruction.

\subsubsection{Pairing rule at a dual vertex}
\label{sec:pip_splitrule}\label{sec:pip_disjoint_inventories}\label{sec:pip_pairall}\label{sec:pip_local}

At the dual vertex of $\langle01234\rangle$, there are two kinds of Majorana modes to be paired.
One is the Majorana fermions $\gamma$ at the ends of the decorated Majorana chains on its five dual lines, and the other is the effective Majorana zero modes $\psi_{01234,1},\psi_{01234,2},\ldots$ of the $p+ip$ layers.
Their total number is even by Eq.~\eqref{eq: p+ip O4}.
Since the fermion parity of the pairing state depends on how we pair them, we must fix the pairing for every configuration.
As before, we fix it on the standard 4-simplex $\langle01234\rangle$, and on a non-standard 4-simplex, the partners stay the same, while the directions follow from the symmetry rules in Sec.~\ref{sec:pip_mode_symmetry}.

For the Majorana fermions $\gamma$, we use the same positions as without the $p+ip$ decoration: the five 3-simplices of $\langle01234\rangle$ are ordered as in Eq.~\eqref{eq:app-majorana-face-order}, and a position is occupied when the decorated Majorana chain on that 3-simplex is present.
For a 4-simplex with other vertices, such as $\langle01245\rangle$ in an $F$ move, we just replace $0,1,2,3,4$ by its vertices in Eq.~\eqref{eq:app-majorana-face-order}.

\begin{figure*}[tp]
\centering
\includegraphics[width=.94\textwidth]{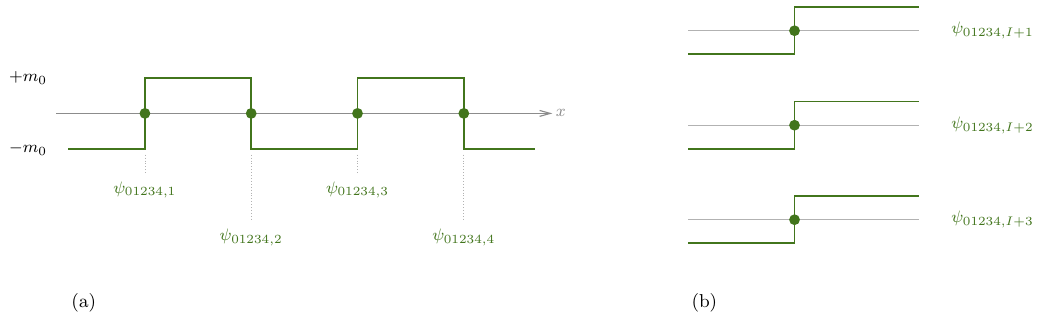}
\caption{Directions of the mass domain walls at a dual vertex.
(a) Successive exchanges of one layer of $\langle012\rangle$ with the layers of $\langle234\rangle$ give alternating domain walls, starting from negative mass.
(b) Projective sign changes give domain walls from negative to positive mass in different layers.
Here $I=n_2(012)\,(-1)^{s_1(02)}n_2(234)$ is the number of intrinsic modes.
The dots mark the effective Majorana zero modes.}
\label{fig:pip_histories}
\end{figure*}

For the effective Majorana zero modes, we need two more conventions.
First, we put them in a list: the intrinsic modes come first, ordered first by the layer of $\langle012\rangle$ and then by the layer of $\langle234\rangle$, and then the projective modes, ordered by the layer of $\langle234\rangle$.
Second, we fix the direction of each mass domain wall, because it decides how the mode transforms under an anti-unitary symmetry [see Eq.~\eqref{eq:pip_residual_antiunitary_A}].
As shown in Fig.~\ref{fig:pip_histories}(a), one layer of $\langle012\rangle$ is exchanged with the layers of $\langle234\rangle$ one after another, and each exchange flips its mass, starting from the negative mass.
So its first domain wall is from negative to positive mass, the second one is from positive to negative mass, and so on, which restarts for every layer of $\langle012\rangle$.
Each projective mode sits at a domain wall from negative to positive mass in its own layer of $\langle234\rangle$, as shown in Fig.~\ref{fig:pip_histories}(b).

\begin{figure*}[tp]
\begin{minipage}[c]{0.64\textwidth}\centering
\includegraphics[width=\linewidth]{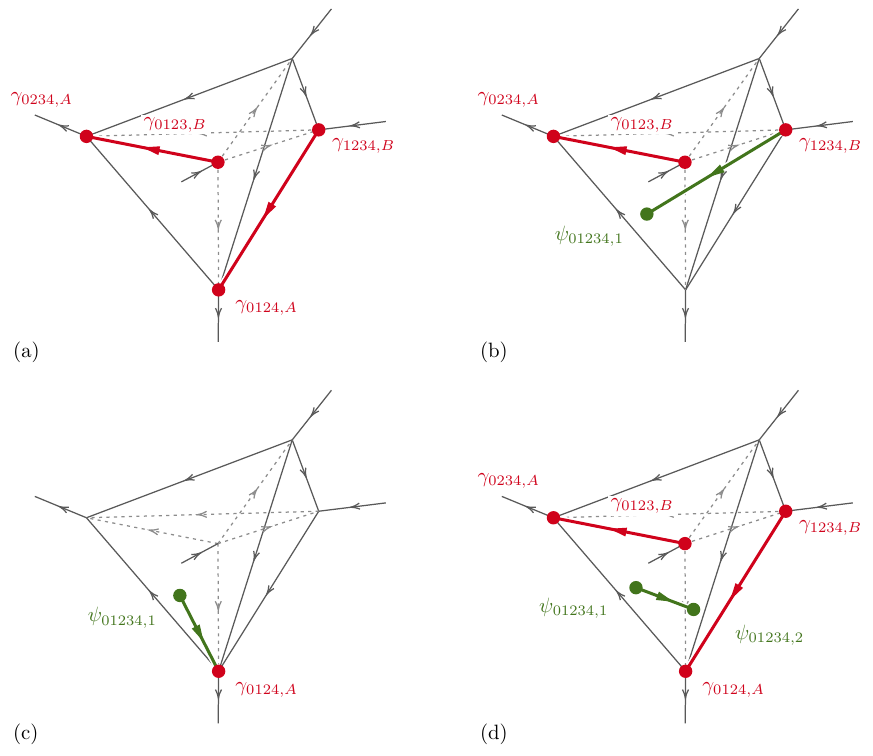}
\end{minipage}\hfill
\begin{minipage}[c]{0.33\textwidth}
\caption{Pairings at the dual vertex of the standard 4-simplex $\langle01234\rangle$; $a\to b$ denotes $-\mathrm{i}ab=1$.
(a) Four occupied positions with $\langle0134\rangle$ empty, as without $p+ip$ decoration.
(b) One effective Majorana zero mode and the occupied positions $\langle0123\rangle,B$, $\langle1234\rangle,B$, and $\langle0234\rangle,A$: the mode pairs with the last occupied $B$ position, $\gamma_{1234,B}\to\psi_{01234,1}$, and $\gamma_{0123,B}\to\gamma_{0234,A}$.
(c) One mode and the single occupied position $\langle0124\rangle,A$: with no occupied $B$ position, the mode points to the first occupied $A$ position.
(d) Two modes and the positions of (a): the modes pair with each other, and the positions pair as in (a).}
\label{fig:pip_corepairing4}
\end{minipage}
\end{figure*}

Then the pairing rule has three steps:
\begin{enumerate}
\item \emph{Pair the effective Majorana zero modes among themselves.}
If their number is even, we pair $\psi_{01234,1}\to\psi_{01234,2}$, $\psi_{01234,3}\to\psi_{01234,4}$, and so on.
If it is odd, we keep $\psi_{01234,1}$ aside and pair $\psi_{01234,2}\to\psi_{01234,3}$, $\psi_{01234,4}\to\psi_{01234,5}$, and so on.
Note that the intrinsic and projective modes form one list, so a pair can contain one intrinsic mode and one projective mode.
\item \emph{Pair the leftover mode with a position.}
This step is needed only when the number of effective Majorana zero modes is odd, and then the number of occupied positions is also odd.
In the order~\eqref{eq:app-majorana-face-order}, the first three positions $\langle0123\rangle,B$, $\langle0134\rangle,B$ and $\langle1234\rangle,B$ are the $B$ positions, and the last two $\langle0124\rangle,A$ and $\langle0234\rangle,A$ are the $A$ positions.
If some $B$ positions are occupied, we take the last occupied one in this order and pair its Majorana fermion $\gamma$ as $\gamma\to\psi_{01234,1}$.
Otherwise, we take the first occupied $A$ position and pair $\psi_{01234,1}\to\gamma$.
The other occupied positions are left to step 3.
For example, if $\langle0123\rangle,B$, $\langle1234\rangle,B$ and $\langle0234\rangle,A$ are occupied, we pair $\gamma_{1234,B}\to\psi_{01234,1}$, and $\langle0123\rangle,B$ and $\langle0234\rangle,A$ are paired in step 3, as shown in Fig.~\ref{fig:pip_corepairing4}(b).
\item \emph{Pair the remaining positions.}
An even number of positions is left, and we pair them exactly as without the $p+ip$ decoration.
For two positions, the pairing points from the earlier one to the later one in the order~\eqref{eq:app-majorana-face-order}.
For four positions, we start right after the empty position and pair the consecutive occupied positions, again pointing from the earlier one to the later one.
\end{enumerate}
Simply speaking, the effective Majorana zero modes are paired among themselves as much as possible, at most one of them is paired with a decorated Majorana chain, and the decorated Majorana chains are paired as before.
Some examples are shown in Fig.~\ref{fig:pip_corepairing4}.

Note that step 3 is the pairing convention of Fig.~\ref{fig:Majorana chain decoration}, which is designed for the spin structure of the resolved dual lattice~\cite{Wang2020}, and it is unchanged.
The other parts, namely the order of the list $\psi_{01234,\mu}$, the directions of the mass domain walls, and steps 1 and 2, are our conventions for the new modes on the standard 4-simplex.
A different convention may change the fermion parity of the pairing state on some 4-simplices, but the cohomology class of our formula is unchanged.

\subsubsection{The \texorpdfstring{$F$}{F} move and the second obstruction}
\label{sec:pip_parity}\label{sec:pip_routing}

The $F$ move is the same re-triangulation as in Sec.~\ref{sec:classification},
\begin{equation}
 (\langle01234\rangle,\langle01245\rangle,\langle02345\rangle)\!\to\!(\langle12345\rangle,\langle01345\rangle,\langle01235\rangle).
 \label{eq:pip_physical_move}
\end{equation}
As in Sec.~\ref{sec:classification}, we compare the Majorana pairing states on the two sides and count the change of the fermion parity.
This is done from the data on $\langle012345\rangle$ in four steps:
\begin{enumerate}
\item list the effective Majorana zero modes of each of the six 4-simplices by Eq.~\eqref{eq:pip_resinventory4};
\item pair the Majorana modes of each 4-simplex by the rule in Sec.~\ref{sec:pip_splitrule};
\item identify the modes on the two sides by following their layers across $\langle0123\rangle$ and $\langle2345\rangle$;
\item put the two pairing states together and count the transition loops that are not Kasteleyn oriented.
\end{enumerate}
Two explicit examples are given at the end of this subsection, and the remaining bookkeeping for arbitrary data, such as the ends of the decorated chains and the symmetry signs, is given in Appendix~\ref{app:pip_matching}.
The first two steps are explained above, so below we explain the last two.

\begin{figure*}[tp]
\centering
\includegraphics{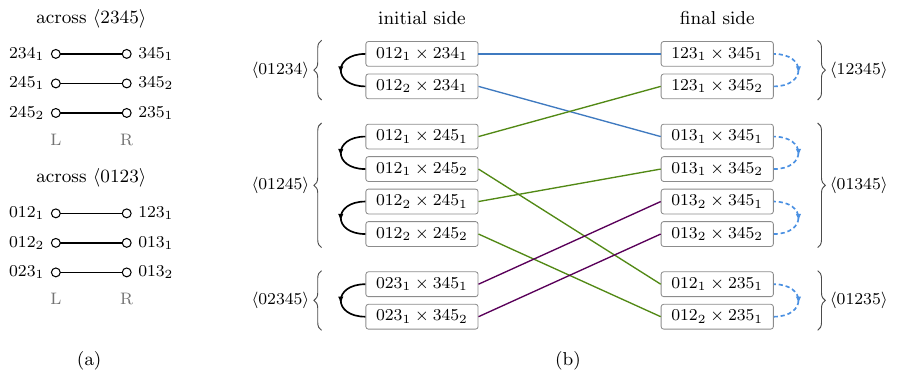}
\caption{Identification of the intrinsic modes in an $F$ move, for two layers on $\langle012\rangle$, $\langle013\rangle$, $\langle245\rangle$ and $\langle345\rangle$, and one layer on $\langle023\rangle$, $\langle123\rangle$, $\langle234\rangle$ and $\langle235\rangle$, where $012_\alpha$ denotes the $\alpha$-th layer of $\langle012\rangle$.
(a) The standard mass terms glue the layers across $\langle2345\rangle$ and $\langle0123\rangle$ position by position.
(b) Each box is an intrinsic mode labeled by its two layers, and the colored lines identify the modes on the two sides.
The black solid and blue dashed arrows are the pairings on the initial and final sides, respectively, given by the rule in Sec.~\ref{sec:pip_splitrule}.
Following them alternately gives the transition loops, here one loop of six modes and one loop of two modes, and neither of them changes the fermion parity.}
\label{fig:pip_mode_identification}
\end{figure*}

In step 3, the Majorana fermions $\gamma$ of the decorated chains are identified in the same way as in Sec.~\ref{sec:classification}, while the effective Majorana zero modes need more care, because they sit at the dual vertices and the dual vertices on the two sides are different.
We identify them by their layers.
An intrinsic mode belongs to two layers, one of the first triangle and one of the second triangle of its 4-simplex, so we label it by these two layers.
For example, denoting the $\alpha$-th layer of $\langle012\rangle$ by $012_\alpha$, an intrinsic mode of $\langle01234\rangle$ is labeled as $012_\alpha\times234_\beta$, and the list $\psi_{01234,1},\psi_{01234,2},\ldots$ in Sec.~\ref{sec:pip_splitrule} is ordered first by $\alpha$ and then by $\beta$.
The dual lines of $\langle2345\rangle$ and $\langle0123\rangle$ are present on both sides of the move with the same standard mass terms, so we can follow the layers across them.
Across $\langle2345\rangle$, the standard mass terms glue the L list $(\langle234\rangle,\langle245\rangle)$ position by position to the R list $(\langle345\rangle,\langle235\rangle)$, and across $\langle0123\rangle$, they glue $(\langle012\rangle,\langle023\rangle)$ to $(\langle123\rangle,\langle013\rangle)$, as shown in Fig.~\ref{fig:pip_mode_identification}(a).
Then we follow the two layers of a mode one after another.
First, its second layer crosses $\langle2345\rangle$.
If it becomes a layer of $\langle235\rangle$, the mode is a mode of $\langle01235\rangle$, on the layers of $\langle012\rangle$ and $\langle235\rangle$.
If it becomes a layer of $\langle345\rangle$, then its first layer crosses $\langle0123\rangle$ and becomes a layer of $\langle123\rangle$ or $\langle013\rangle$, so the mode is a mode of $\langle12345\rangle$ or $\langle01345\rangle$, respectively.
For the modes of $\langle02345\rangle$, the second layer is already a layer of $\langle345\rangle$, so only the first layer needs to cross $\langle0123\rangle$.
An example is shown in Fig.~\ref{fig:pip_mode_identification}(b), from which we can read off which mode becomes which and which modes are paired on each side.
The numbers of the modes on the two sides agree because of the cocycle conditions on $\langle2345\rangle$ and $\langle0123\rangle$.

The projective modes are identified in the same way, where a sign change plays the role of the first layer.
Namely, a projective mode of $\langle01234\rangle$ sits on a layer of $\langle234\rangle$ with the sign change $\widetilde\omega_2(012)$, and similarly for the other 4-simplices.
The only difference is that a sign change is not a layer, so the numbers of the sign changes on the two sides of $\langle0123\rangle$, namely $\widetilde\omega_2(012)+\widetilde\omega_2(023)$ and $\widetilde\omega_2(123)+\widetilde\omega_2(013)$, agree only modulo two.
When they are equal, the sign changes are identified in order, in the same way as the layers.
When one side has two sign changes and the other side has none, the two sign changes on each layer of $\langle345\rangle$ bound an interval of negative mass, namely an effective Majorana chain, so on the side without the sign changes its two end modes are paired with each other.
We call these pairs \textit{reference pairs}.

Step 4 is the same as in Sec.~\ref{sec:classification}.
Putting the two pairing states together, we get the transition loops, and a loop changes the fermion parity iff it is not Kasteleyn oriented (see Sec.~\ref{sec2.5.2}).
Summing over all the loops gives the fermion parity change $\Delta P_f$ of the Majorana modes, which is compensated by the complex fermions.
Namely, as in Sec.~\ref{sec:majorana_F_move}, we insert one dangling Majorana mode for each loop that changes the fermion parity, and the complex fermions change their fermion parity at the same time.

By exhausting all the allowed decorations, the fermion parity change can be summarized as
\begin{equation}
 \Delta P_f=\mathcal O_5[n_2,n_3]\pmod{2}.
 \label{eq:pip_physical_reference}
\end{equation}
Since the fermion parity of the whole system should conserve, the complex fermions must satisfy
\begin{equation}
 \mathrm{d}n_4=\Delta P_f\pmod{2}.
 \label{eq:pip-physical-occupation-coordinate}
\end{equation}
So the second obstruction is
\begin{equation}
 \mathrm{d}n_4=\mathcal O_5,\qquad\mathcal O_5=\mathcal O_5^\gamma+\mathcal O_5^{\gamma\psi}+\mathcal O_5^\psi.
 \label{eq:pip_physical_d3}
\end{equation}
Without the $p+ip$ decoration, we have $\mathrm{d}n_3=0$ and $\mathcal O_5^{\gamma\psi}=\mathcal O_5^\psi=0$, so Eq.~\eqref{eq:pip_physical_d3} reduces to the fermion parity conservation condition in Sec.~\ref{sec:classification}.
The obstruction function $\mathcal O_5$ can be divided into 3 parts:
\begin{enumerate}
\item $\mathcal O_5^\gamma$ is the fermion parity change of the decorated Majorana chains $\gamma$, which is the same as Eq.~\eqref{eq:fermion parity change F move},
\begin{equation}
 \mathcal O_5^\gamma=n_3\smile_1n_3+s_1(n_3\smile_2n_3)+\omega_2n_3,
 \label{eq:pip_physical_O5_gamma}
\end{equation}
\item $\mathcal O_5^{\gamma\psi}$ comes from exchanging the ends of the Majorana chains $\gamma$ with the effective Majorana zero modes $\psi$, which vanishes when $\mathrm{d}n_3=0$,
\begin{equation}
 \mathcal O_5^{\gamma\psi}=\mathrm{d}n_3\smile_2n_3+s_1(n_3\smile_3\mathrm{d}n_3),
 \label{eq:pip_physical_O5_mixed}
\end{equation}
\item $\mathcal O_5^\psi$ is the fermion parity change of the effective Majorana zero modes $\psi$ themselves, which comes from their re-pairing in the move and their symmetry signs,
\begin{widetext}
\begin{equation}
\begin{aligned}
\mathcal O_5^\psi={}&\zeta_{2,2}([n_2]_2,[n_2]_2)+\bigl[\lfloor n_2/2\rfloor\bigr]_2([n_2]_2\smile_1[n_2]_2)+s_1\bigl[\lfloor n_2/2\rfloor\bigr]_2[n_2]_2\\
&+\zeta_{2,2}(\widetilde{\omega}_2,[n_2]_2)+(\widetilde{\omega}_2\smile_1\widetilde{\omega}_2+s_1\widetilde{\omega}_2)\bigl[\lfloor n_2/2\rfloor\bigr]_2+\bigl[(\widetilde{\omega}_2\smile_1\widetilde{\omega}_2)\smile_1s_1+s_1(s_1\smile_1\widetilde{\omega}_2)\bigr][n_2]_2\\
&+[n_2]_2^2\smile_3(\widetilde{\omega}_2[n_2]_2)+s_1\bigl[[n_2]_2^2\smile_4(\widetilde{\omega}_2[n_2]_2)\bigr].
\end{aligned}
 \label{eq:pip_physical_O5_pure}
\end{equation}
\end{widetext}
For unitary symmetries, $\widetilde\omega_2=\omega_2$ and Eq.~\eqref{eq:pip_physical_O5_pure} reduces to Eq.~\eqref{eq:intro-pip-pure-2} in the summary, where the notations are already introduced.
Namely, $\widetilde\omega_2$ is given in Eq.~\eqref{eq:pip_physical_frame}, $[x]_2$ is $x$ modulo two, $\lfloor x\rfloor$ is the floor function taken before reducing modulo two, $xy\equiv x\smile y$, the higher cup products are evaluated by the cutting rule in Sec.~\ref{sec:intro_notation}, and $\zeta_{2,2}$ is the Cartan cochain in Eq.~\eqref{eq:intro-3d-Cartan-shared}.
The first line comes from the intrinsic modes, the second line from the projective modes, and the last line from the pairs of an intrinsic mode and a projective mode.
For example, its first term, Eq.~\eqref{eq:intro-zeta22-value}, involves the layers of $\langle012\rangle$ and $\langle023\rangle$ together with the two parts $\langle235\rangle$ and $\langle345\rangle$ into which the move splits the layers of $\langle234\rangle$.
\end{enumerate}
The physical calculation of Eq.~\eqref{eq:pip_physical_reference} from the pairings is given in Appendix~\ref{app:pip_physical_count}.

Let us check Eq.~\eqref{eq:pip_physical_d3} by two examples, which follow the four steps above.
The first example has only the intrinsic modes, while in the second one the anti-unitary signs and the projective modes appear together.
As in Sec.~\ref{sec2.5.2}, when we go around a transition loop, let $M$ be the number of its arrows that point against our direction. Then the loop changes the fermion parity iff $M$ is even, namely iff it is not Kasteleyn oriented.
Note that two opposite arrows on the same two modes also form a transition loop, of length two.

\textbf{Intrinsic modes}
\label{app:pip_worked_examples}\label{app:pip_intrinsic_example}
Let us take $s_1=\omega_2=0$ and $n_2(ijk)=1$ on every triangle of $\langle012345\rangle$, while $n_3=0$ on the 3-simplices containing $0$ and $n_3=1$ on the other five. Then $\mathrm{d}_{s_1}n_2=0$, and all the six equations $\mathrm{d}n_3=n_2\smile n_2$ hold. There are no projective modes, and each 4-simplex has one intrinsic mode. Following their layers as in step 3, the modes on the initial side become
\begin{align}
 \psi_{01234,1}&=\psi_{12345,1},\\
 \psi_{01245,1}&=\psi_{01235,1},\\
 \psi_{02345,1}&=\psi_{01345,1},
\end{align}
where each equality means the same Majorana mode.
In $\langle12345\rangle$, all the five positions are occupied, so by the pairing rule in Sec.~\ref{sec:pip_splitrule}, the effective Majorana zero mode is paired with $\gamma_{2345,B}$ at the last $B$ position, and the other four positions are paired as $\gamma_{1234,B}\to\gamma_{1245,B}$ and $\gamma_{1235,A}\to\gamma_{1345,A}$.

\begin{figure*}[tp]
\centering
\begin{minipage}[c]{.46\textwidth}\centering
\includegraphics[scale=.94]{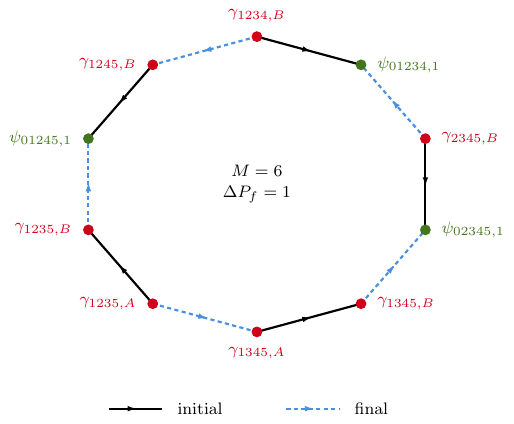}
\end{minipage}\hfill
\begin{minipage}[c]{.5\textwidth}\centering
{\small\renewcommand{\arraystretch}{1.13}
\begin{tabular}{@{}ll@{}}\toprule
Initial pairs & Final pairs\\\midrule
$\gamma_{1235,A}\longrightarrow \gamma_{1235,B}$ & $\gamma_{2345,B}\longrightarrow \psi_{01234,1}$\\
$\gamma_{1345,A}\longrightarrow \gamma_{1345,B}$ & $\gamma_{1235,A}\longrightarrow \gamma_{1345,A}$\\
$\gamma_{1234,B}\longrightarrow \psi_{01234,1}$ & $\gamma_{1234,B}\longrightarrow \gamma_{1245,B}$\\
$\gamma_{1245,B}\longrightarrow \psi_{01245,1}$ & $\gamma_{1345,B}\longrightarrow \psi_{02345,1}$\\
$\gamma_{2345,B}\longrightarrow \psi_{02345,1}$ & $\gamma_{1235,B}\longrightarrow \psi_{01245,1}$\\
\bottomrule\end{tabular}}
\end{minipage}
\caption{The example with only intrinsic modes.
The black solid and blue dashed arrows are the pairings on the initial and final sides, respectively, and we go around the transition loop of ten modes clockwise from $\gamma_{1234,B}$.
The pairs that are the same on the two sides are omitted, and the effective Majorana zero modes are labeled by their names on the initial side.}
\label{fig:pip_workedD}
\end{figure*}

The transition loop is shown in Fig.~\ref{fig:pip_workedD}.
Going around it clockwise from $\gamma_{1234,B}$, six of its ten arrows point against our direction, so $M=6$, and this loop changes the fermion parity, $\Delta P_f=1$. On the other hand, $\bigl[\lfloor n_2/2\rfloor\bigr]_2=[n_2]_2\smile_1[n_2]_2=0$, and Eq.~\eqref{eq:pip_physical_d3} gives $\mathcal O_5=\zeta_{2,2}([n_2]_2,[n_2]_2)=1$, which agrees with the counting.

\textbf{Anti-unitary signs and projective modes}
\label{app:pip_twisted_example}
Let us take $s_1=1$ on the edges $01,12,13,14,15$ and zero on the other edges, and
\begin{equation}
 n_2(ijk)=(-1)^{s_1(0i)}\quad(i\neq0),\qquad n_2(0jk)=1.
\end{equation}
Counted with the chirality of $g_0$, all these values are $+1$, while $n_2$ itself is $-1$ when the first vertex is $1$.
We take $\omega_2=1$ on $\langle013\rangle,\langle123\rangle,\langle134\rangle,\langle135\rangle$, and $n_3=1$ on $\langle0125\rangle,\langle0134\rangle,\langle0135\rangle,\langle0145\rangle,\langle0234\rangle$, while the other values are zero.
These data satisfy the cocycle condition and the first obstruction.

Here $\widetilde\omega_2=\omega_2+s_1\smile s_1$ equals one on $\langle012\rangle$ and $\langle123\rangle$ among the first triangles of the six 4-simplices, and zero on $\langle023\rangle$ and $\langle013\rangle$. So $\langle01234\rangle$, $\langle01245\rangle$, $\langle12345\rangle$ and $\langle01235\rangle$ carry one intrinsic mode and one projective mode, while $\langle02345\rangle$ and $\langle01345\rangle$ carry one intrinsic mode. The intrinsic modes are identified as in the first example, and the projective modes have index $2$ and follow the intrinsic modes,
\begin{align}
 \psi_{01234,2}&=\psi_{12345,2},\\
 \psi_{01245,2}&=\psi_{01235,2}.
\end{align}
On $\langle01234\rangle$, the two effective Majorana zero modes are paired with each other, and the two occupied positions are paired as $\gamma_{0134,B}\to\gamma_{0234,A}$.
On $\langle12345\rangle$, the anti-unitary symmetry reverses the arrow of the pair of the intrinsic and projective modes, so $\psi_{01234,1}$ and $\psi_{01234,2}$ are paired with opposite arrows on the two sides.

\begin{figure*}[tp]
\centering
\begin{minipage}[c]{.46\textwidth}\centering
\includegraphics[scale=.94]{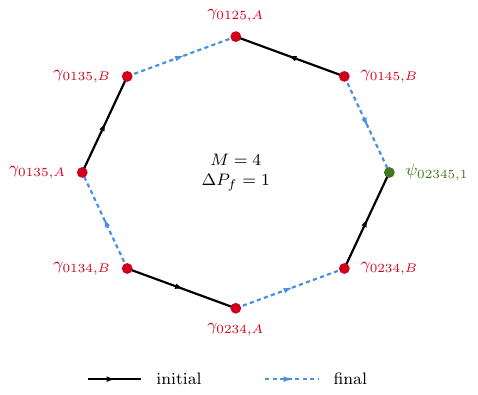}
\end{minipage}\hfill
\begin{minipage}[c]{.5\textwidth}\centering
{\small\renewcommand{\arraystretch}{1.13}
\begin{tabular}{@{}ll@{}}\toprule
Initial pairs & Final pairs\\\midrule
$\gamma_{0135,A}\longrightarrow \gamma_{0135,B}$ & $\gamma_{0234,A}\longrightarrow \gamma_{0234,B}$\\
$\psi_{01234,1}\longrightarrow \psi_{01234,2}$ & $\psi_{01234,2}\longrightarrow \psi_{01234,1}$\\
$\gamma_{0134,B}\longrightarrow \gamma_{0234,A}$ & $\gamma_{0145,B}\longrightarrow \psi_{02345,1}$\\
$\gamma_{0145,B}\longrightarrow \gamma_{0125,A}$ & $\gamma_{0134,B}\longrightarrow \gamma_{0135,A}$\\
$\gamma_{0234,B}\longrightarrow \psi_{02345,1}$ & $\gamma_{0135,B}\longrightarrow \gamma_{0125,A}$\\
\bottomrule\end{tabular}}
\end{minipage}
\caption{The example with anti-unitary signs and projective modes.
The arrows are as in Fig.~\ref{fig:pip_workedD}, and we go around the transition loop of eight modes clockwise from $\gamma_{0125,A}$.
The second row of the table is the transition loop of length two, which is not drawn.
The pairs that are the same on the two sides are omitted, and the effective Majorana zero modes are labeled by their names on the initial side.}
\label{fig:pip_workedE}
\end{figure*}

The transition loop of length eight is shown in Fig.~\ref{fig:pip_workedE}.
Going around it clockwise from $\gamma_{0125,A}$, four of its eight arrows point against our direction, so $M=4$, and this loop changes the fermion parity.
The other loop is the pair $\psi_{01234,1},\psi_{01234,2}$ with opposite arrows. Neither of its two arrows points against our direction, so $M=0$, and this loop also changes the fermion parity.
Therefore, the total result is $\Delta P_f=1+1=0\pmod{2}$, which agrees with $\mathcal O_5=0$ given by Eq.~\eqref{eq:pip_physical_d3}.
Note that we would get a wrong answer if we dropped the loop of length two.

\section{Mathematical Formulas of the Obstruction Functions}
\label{sec:cartan-adem-formulas}
\label{app:obstruction-construction}

In the above sections, the obstruction functions are obtained by explicit lattice calculations: $\mathcal O_4^\psi$ and $\mathcal O_5$ are the fermion parities, and the Majorana phase $\mathcal O_6^\gamma$ is the Berry phase of the Majorana projectors, which are all evaluated configuration by configuration physically.
In this section, we explain how they can be written as cochain formulas, which are nice to use for evaluating any symmetry group.
The two approaches agree on every local configuration (up to a coboundary for the Majorana phase), which we have checked numerically~\cite{RenFSPTAHSS}.
The $p+ip$ part of $\mathcal O_6$ is beyond our physical lattice calculation, and it is obtained from the mathematical cochain construction alone.

The key principle is the self-consistency of the obstruction functions.
If we take an extra coboundary operation on both sides of the twisted cocycle equation, e.g., Eq.~\eqref{eq:O6 obstrution}, we will get $\mathrm{d}\mathcal O_6 \equiv 0$, which means any obstruction function should be a cocycle when the lower equations hold.
This is because the consistency equation of the $F$ moves always implies a one higher dimensional bulk equation involving one more vertex.
Though it seems that this is not a nontrivial constraint, it is rather strong and very helpful during our calculation process.
Namely, at each step we take the coboundary of a candidate obstruction function, substitute the lower equations, and then cancel the remaining terms by higher cup products and some fixed Cartan and Adem cochains.
Then we can get a closed form (cocycle) for the obstruction function.

However, closedness (cocycle condition) can not decide everything, in the sense that we can add any cocycle into the obstruction function to get another one.
So the remaining cocycle degrees of freedom are fixed by comparing with the lattice results and the lower-dimensional formulas, which we call the \textit{physical calibration}.
This is why our physical construction and calculation (though dirty and tedious) is most important and determinant.
The relation is: the above physical construction can give us the final correct answer but cannot organize these results into nice formulas; while the following mathematical construction cannot determine the unique physically correct answer, but can help us to organize our physical results into nice formulas.

In the following, we first introduce the Cartan and Adem cochains, then derive the Majorana phase as the simplest example, and finally add the $p+ip$ decoration.
Here we only explain the main steps, and the complete derivation is given in Appendix~\ref{app:construction-details}.

\subsection{Cartan and Adem cochains}
\label{app:ca-primitives}

Recall the Cartan formula of the Steenrod square, $\mathrm{Sq}^2(x\smile y)=\mathrm{Sq}^2x\smile y+\mathrm{Sq}^1x\smile\mathrm{Sq}^1y+x\smile\mathrm{Sq}^2y$. However, it only holds in cohomology class level, and on the cochain level the two sides differ by a coboundary. Since our obstruction functions are cochains, we need the explicit cochain that cancels this difference. The same is true for the Adem relation $\mathrm{Sq}^2\mathrm{Sq}^2=\mathrm{Sq}^3\mathrm{Sq}^1$. Here the Steenrod square of a $q$-cocycle $u$ is $\mathrm{Sq}^ku=u\smile_{q-k}u$ [see Eq.~\eqref{eq:app-ca-steenrod-square}], and $\smile_i$ is the higher cup product of Sec.~\ref{sec:intro_notation}. Throughout this subsection, the cochains take values in $\mathbb Z_2$ and all operations are modulo two.

\textbf{Cartan cochain}
For cocycles $x_2\in Z^2(G_b,\mathbb Z_2)$ and $y_p\in Z^p(G_b,\mathbb Z_2)$, we call $\zeta_{2,p}$ the \textit{Cartan cochain} if it satisfies
\begin{equation}
 \begin{aligned}
 \mathrm{d}\zeta_{2,p}(x_2,y_p)={}&\operatorname{Sq}^2(x_2\smile y_p)
 +\operatorname{Sq}^2x_2\smile y_p\\
 &+\mathrm{Sq}^1x_2\smile\mathrm{Sq}^1y_p
 +x_2\smile\operatorname{Sq}^2y_p\negmedspace\pmod{2}.
 \end{aligned}
 \label{eq:app-ca-cartan-homotopy}
\end{equation}
For the degrees needed in this paper, we choose
\begin{equation}
 \zeta_{2,1}(x_2,y_1)=\smile_{123134}(x_2,x_2,y_1,y_1),
 \label{eq:app-ca-zeta-words}
\end{equation}
together with $\zeta_{2,2}$ and $\zeta_{2,3}$ in Eqs.~\eqref{eq:intro-3d-Cartan-shared} and \eqref{eq:intro-zeta23}.
Here $\smile_{123134}$ is the word product of Sec.~\ref{sec:intro_notation}, whose value on a simplex is Eq.~\eqref{eq:intro-word-123134}, and as there, the four arguments are first labeled separately and then set equal in pairs.
The precise definition of the words is given in Appendix~\ref{app:ca-may-steenrod}, and Eq.~\eqref{eq:app-ca-cartan-homotopy} can be checked by the differential of the words.

\textbf{Adem cochain}
For a $\mathbb Z_2$-valued cocycle $n_p$ with $p=2,3$, we call $\mathcal X_{p+3}$ the \textit{Adem cochain} if it satisfies
\begin{equation}
 \begin{aligned}
 \mathrm{d}\mathcal X_{p+3}(n_p)={}&(n_p\smile_{p-2}n_p)
 \smile_p(n_p\smile_{p-2}n_p)\\[-1mm]
 &+(\mathrm{Sq}^1n_p)\smile_{p-2}(\mathrm{Sq}^1n_p)
 \pmod{2}.
 \end{aligned}
 \label{eq:app-ca-adem-primitive}
\end{equation}
For $p=2$, we choose $\mathcal X_5$ in Eq.~\eqref{eq:intro-3d-Adem-shared}, and for $p=3$, we choose $\mathcal X_6$ in Eq.~\eqref{eq:app-ca-x3}, which is also defined for a cochain that is not closed, because it enters the $p+ip$ phase later.
Note that the last term of $\mathcal X_6$ in Eq.~\eqref{eq:app-ca-x3} is closed on cocycles, so its coefficient can not be fixed by Eq.~\eqref{eq:app-ca-adem-primitive} alone, and it is fixed by comparing with the lower-dimensional formulas (see Appendix~\ref{app:ca-suspension}).

\textbf{Anti-unitary Cartan cochain}
With anti-unitary symmetries, the obstruction function contains the term $s_1\smile\mathrm{Sq}^1n_p$, and we need one more Cartan cochain. Let $b_{p+1}$ be a $\mathbb Z_2$-valued cocycle (later we will take $b_{p+1}=\mathrm{Sq}^1n_p$). For $p=2,3$, we need
\begin{equation}
 \begin{aligned}
 &\mathrm{d}\zeta_{1,p+1}(s_1,b_{p+1})\\
 &\quad=\operatorname{Sq}^2(s_1\smile b_{p+1})
 +s_1^2\smile\operatorname{Sq}^1b_{p+1}\\
 &\qquad+s_1\smile\operatorname{Sq}^2b_{p+1}\pmod{2},
 \end{aligned}
 \label{eq:app-ca-twisted-cartan-homotopy}
\end{equation}
and we choose $\zeta_{1,3}$ in Eq.~\eqref{eq:intro-3d-Cartan-shared} and $\zeta_{1,4}$ in Eq.~\eqref{eq:app-ca-zeta1-words}.

\subsection{Majorana decoration}
\label{app:general-obstruction-derivation}

As the simplest example, let us derive the Majorana phase $\mathcal O_6^\gamma$ without the $p+ip$ decoration, so that the Majorana decoration $n_3$ is closed.
We first consider unitary symmetries and then the anti-unitary ones.

\subsubsection{Closed Majorana decorations}
\label{subsec:ca-unitary-master}

For $n_2=0$ and $s_1=0$, the lower equations are
\begin{equation}
 \mathrm{d}n_3=0\pmod{2},
 \label{eq:ca-closed-majorana-4d}
\end{equation}
\begin{equation}
 \mathrm{d}n_4=\mathcal O_5^\gamma
     =n_3\smile_1n_3+\omega_2n_3\pmod{2}.
 \label{eq:ca-lower-fourdim}
\end{equation}
Note that for a 3-cocycle, $\mathrm{Sq}^2n_3=n_3\smile_1n_3$ and $\mathrm{Sq}^1n_3=n_3\smile_2n_3$, so this equation (and its anti-unitary version \eqref{eq:ca-twisted-lower-fourdim}) is just the fermion parity conservation condition \eqref{eq:parity conservation} in Sec.~\ref{sec:classification}, which is the well-known Gu--Wen supercohomology.

To find the Majorana phase, we start with the complex fermion part $\tfrac12[\mathrm{Sq}^2n_4+\omega_2n_4]$, where $\mathrm{Sq}^2n_4=n_4\smile_2n_4+n_4\smile_3\mathrm{d}n_4$ contains a correction term since $n_4$ is not closed [see Eq.~\eqref{eq:app-ca-open-square}]. Its coboundary is
\begin{equation}
 \mathrm{d}\left\{\frac12\bigl[\mathrm{Sq}^2n_4+\omega_2n_4\bigr]\right\}
 =\frac12\bigl[\mathrm{Sq}^2(\mathrm{d}n_4)+\omega_2\mathrm{d}n_4\bigr].
 \label{eq:4d-ca-upper-residual}
\end{equation}
The Majorana phase must cancel the right-hand side. Substituting Eq.~\eqref{eq:ca-lower-fourdim}, we get the Steenrod square $\mathrm{Sq}^2(n_3\smile_1n_3+\omega_2n_3)$ of a sum of two terms. The cross terms between them are canceled by the higher cup $(n_3\smile_1n_3)\smile_4(\omega_2n_3)$. Indeed, for any 5-cocycles $u,v$ with $\mathbb Z_2$ coefficients, the Leibniz rule~\eqref{eq:app-ca-cupi-differential} of the higher cup products gives
\begin{equation}
 \begin{aligned}
 \mathrm{d}(u\smile_4v)&=u\smile_3v+v\smile_3u\\
 &=\mathrm{Sq}^2(u+v)+\mathrm{Sq}^2u+\mathrm{Sq}^2v,
 \end{aligned}
 \label{eq:ca-five-cochain-polarization}
\end{equation}
and we just take $u=n_3\smile_1n_3$ and $v=\omega_2n_3$, which are both closed by the lower equations. Then the remaining Steenrod squares $\mathrm{Sq}^2(\omega_2n_3)$ and $\mathrm{Sq}^2(n_3\smile_1n_3)=\mathrm{Sq}^2\mathrm{Sq}^2n_3$ are canceled by the Cartan and Adem cochains:
\begin{equation}
 \begin{aligned}
 \mathrm{d}\zeta_{2,3}(\omega_2,n_3)
 ={}&\mathrm{Sq}^2(\omega_2n_3)+\omega_2^2n_3\\
 &+\mathrm{Sq}^1\omega_2\,\mathrm{Sq}^1n_3
   +\omega_2\mathrm{Sq}^2n_3,
 \end{aligned}
 \label{eq:4d-ca-cartan-cancellation}
\end{equation}
\begin{equation}
 \mathrm{d}\mathcal X_6(n_3)
 =\mathrm{Sq}^2\mathrm{Sq}^2n_3
       +\mathrm{Sq}^1n_3\smile_1\mathrm{Sq}^1n_3.
 \label{eq:4d-ca-cartan-adem-cancellation}
\end{equation}
After these cancellations, the coboundary of the $1/2$ terms becomes
\begin{equation}
 \frac12\left[\mathrm{Sq}^1\omega_2\,\mathrm{Sq}^1n_3
      +\mathrm{Sq}^1n_3\smile_1\mathrm{Sq}^1n_3\right].
 \label{eq:4d-ca-bockstein-residual}
\end{equation}
This residual can not be canceled by a $1/2$ phase, so we need a $1/4$ phase and integer arithmetic.
For the canonical $0,1$ lift of a $\mathbb Z_2$-valued cocycle $x$, the Bockstein $\beta x=\mathrm{d}x/2$ is an integer cochain and $[\beta x]_2=\mathrm{Sq}^1x$, as for $\beta n_3$ in Sec.~\ref{sec:majorana_phase}.
Then the integer identities $\mathrm{d}\omega_2=2\beta\omega_2$ and $\mathrm{d}\beta n_3=0$ give
\begin{equation}
 \begin{aligned}
 \mathrm{d}(\omega_2\smile\beta n_3)
   &=2(\beta\omega_2)\smile(\beta n_3),\\
 \mathrm{d}\bigl((\beta n_3)\smile_2(\beta n_3)\bigr)
   &=2(\beta n_3)\smile_1(\beta n_3).
 \end{aligned}
 \label{eq:ca-quarter-integer-boundaries}
\end{equation}
Dividing by four and then reducing modulo one, we get
\begin{equation}
 \begin{aligned}
 &\mathrm{d}\left\{\frac14\left[\omega_2\beta n_3
              +(\beta n_3)\smile_2(\beta n_3)\right]\right\}\\
 &\quad=\frac12\bigl[\mathrm{Sq}^1\omega_2\,\mathrm{Sq}^1n_3
 +\mathrm{Sq}^1n_3\smile_1\mathrm{Sq}^1n_3\bigr]\pmod{1}.
 \end{aligned}
 \label{eq:4d-ca-quarter-cancellation}
\end{equation}
So each residual appears twice with coefficient $1/2$, and vanishes modulo one.
Note that the opposite sign of the $1/4$ bracket also works, and the sign is fixed by the physical lattice calculation in Sec.~\ref{sec:majorana_phase}.
In summary, the Majorana phase is
\begin{equation}
 \begin{aligned}
 &\mathcal O_6^\gamma[n_3]=
 \frac12\Bigl[\zeta_{2,3}(\omega_2,n_3)+\mathcal X_6(n_3)\\
 &\quad+(n_3\smile_1n_3)\smile_4(\omega_2n_3)\Bigr]\\
 &\quad-\frac14\Bigl[\omega_2\beta n_3
            +(\beta n_3)\smile_2(\beta n_3)\Bigr]\pmod{1},
 \end{aligned}
 \label{eq:ca-unitary-majorana-4d}
\end{equation}
which is exactly Eq.~\eqref{eq:physical-majorana-phase-4d} with $s_1=0$ (and the coboundary $\mathrm{d}_{s_1}B_5^\gamma$ removed).
As a simple check, if $\omega_2=0$, only the Adem and Bockstein terms are left, and if $n_3=0$, the Majorana phase vanishes and only the complex fermion part is left.

\subsubsection{Anti-unitary symmetries}
\label{subsec:ca-antiunitary}

With anti-unitary symmetries, the lower obstruction function becomes
\begin{equation}
 \mathrm{d}n_4=\mathcal O_5^\gamma
 =\mathrm{Sq}^2n_3+\omega_2n_3+s_1\mathrm{Sq}^1n_3\pmod{2},
 \label{eq:ca-twisted-lower-fourdim}
\end{equation}
and we should use the twisted coboundary $\mathrm{d}_{s_1}=\mathrm{d}-2s_1\smile$ for the phases. The calculation is the same as above. Now there are three terms in the obstruction function, and their pairwise higher cups cancel the cross terms of the Steenrod square $\mathrm{Sq}^2$ of their sum, which explains the three mixed higher cups in Eq.~\eqref{eq:physical-majorana-phase-4d}. The Steenrod square $\mathrm{Sq}^2(s_1\mathrm{Sq}^1n_3)$ of the new term is canceled by the anti-unitary Cartan cochain $\zeta_{1,4}(s_1,\mathrm{Sq}^1n_3)$, and the twisted coboundary of the $1/4$ phase gives the last term $s_1^2\beta^+n_3$ with the second carry $\beta^+n_3$ of Sec.~\ref{sec:majorana_phase}. These give all the $s_1$-dependent terms of Eq.~\eqref{eq:physical-majorana-phase-4d}, and the explicit calculation is given in Appendix~\ref{app:construction-details}. Note that the term $s_1(n_3\smile_1n_3)/2$ is a cocycle in this degree, so it can not be fixed by the closedness condition, and its coefficient is fixed by the physical calibration, namely by comparing with an independent calculation~\cite{RenFSPTAHSS}.

\textbf{Comparison with the lattice phase}
\label{subsec:ca-lattice-coordinate}
\label{app:majorana_projector_phase}
Finally, let us compare the above cochain formula with the lattice calculation in Sec.~\ref{sec:majorana_phase}.
There are two differences.
First, the Majorana phase calculated by the physical expectation value equals the cochain formula plus a coboundary $\mathrm{d}_{s_1}B_5^\gamma$, as in Eq.~\eqref{eq:physical-majorana-phase-4d}.
Here $B_5^\gamma$ is a fixed term expressed as a table instead of a formula, whose value on each 5-simplex depends only on the values of $n_3$, $\omega_2$ and $s_1$ there, and it is given in Ref.~\cite{RenFSPTAHSS}.
This is the reason why we cannot get a nice formula from our physical lattice calculation, because we only get a very complicated table for the physical result, and we do not know how to compress it into a formula.
Now after we compare our physical result with the mathematical formula, we can compress this complication into this unimportant $B_5^\gamma$ and throw away.
This coboundary can be removed by the coboundary transformation
\begin{equation}
 \nu_5\longmapsto\nu_5-B_5^\gamma[n_3].
 \label{eq:majorana-phase-redefinition-4d}
\end{equation}
Since $\nu_5$ is only determined by the equation $\mathrm{d}_{s_1}\nu_5=\mathcal O_6$, such a coboundary transformation, which shifts $\nu_5$ by a fixed function of the decorations, does not change the physics at all.
Second, the lattice calculation uses the operator order of the complex fermions in the $F$ move, which gives $\mathcal O_6^c$ and $\mathcal O_6^{c\gamma}$ in Eqs.~\eqref{eq:physical-complex-phase-4d} and \eqref{eq:physical-mixed-phase-4d}, while the cochain construction starts from the quadratic form $\tfrac12[\mathrm{Sq}^2n_4+\omega_2n_4]$.
By the Leibniz rule of the higher cup products (see Appendix~\ref{app:ca-lattice-details}), they differ by a coboundary,
\begin{equation}
 \begin{aligned}
 \mathcal O_6^c+\mathcal O_6^{c\gamma}
 ={}&\frac12\bigl[\mathrm{Sq}^2n_4+\omega_2n_4\bigr]\\
 &+\mathrm{d}_{s_1}\left(\frac12n_4\smile_4\mathrm{d}n_4\right).
 \end{aligned}
 \label{eq:ca-physical-upper-to-quadratic}
\end{equation}
Therefore, the twisted cocycle equation of the original $F$ move reads
\begin{equation}
 \begin{aligned}
 \mathrm{d}_{s_1}\nu_5
 ={}&\frac12\bigl[\mathrm{Sq}^2n_4+\omega_2n_4\bigr]
       +\mathcal O_6^\gamma\\
 &+\mathrm{d}_{s_1}\left(B_5^\gamma
                  +\frac12n_4\smile_4\mathrm{d}n_4\right)\pmod{1},
 \end{aligned}
 \label{eq:ca-total-physical-dictionary}
\end{equation}
where $\mathcal O_6^\gamma$ is the cochain formula above, and the last coboundary can be removed by $\nu_5\mapsto\nu_5-B_5^\gamma-\tfrac12n_4\smile_4\mathrm{d}n_4$, so the obstruction class is the same. Note that the closedness condition makes the total obstruction function a cocycle, while the comparison with the lattice calculation, namely the physical calibration, fixes its cohomology class, which cannot be told by the mathematical construction alone.

\subsubsection{General dimensions}
\label{subsec:ca-general-dimensions}
\label{app:majorana-general}

The above derivation does not use the dimension in an essential way, so the same calculation can be done in any dimension.
Consider an FSPT state in $(p+1)+1$D without the $p+ip$ decoration, so $p=2$ for $3+1$D and $p=3$ for $4+1$D.
As in Sec.~\ref{sec:intro-review}, the subscript of a decoration is its degree: $n_p\in C^p(G_b,\mathbb Z_2)$ is the Majorana chain decoration, $n_{p+1}\in C^{p+1}(G_b,\mathbb Z_2)$ is the complex fermion decoration, and $\nu_{p+2}\in C^{p+2}(G_b,U(1)_T)$ is the bosonic phase. For example, $n_2$ is the Majorana chain decoration in $3+1$D, while it is the $p+ip$ decoration in $4+1$D. The equations are
\begin{equation}
 \begin{gathered}
 \mathrm{d}n_p=0,\qquad \mathrm{d}n_{p+1}=\mathrm{Sq}^2_{\omega_2,s_1}(n_p)\pmod{2},\\
 \mathrm{d}_{s_1}\nu_{p+2}=\mathcal O_{p+3}.
 \end{gathered}
 \label{eq:ca-obstruction-tower-roadmap}
\end{equation}
The middle one is the fermion parity conservation, written with the twisted Steenrod square~\eqref{eq:twisted-sq2}, where $\mathrm{Sq}^2n_p=n_p\smile_{p-2}n_p$ and $\mathrm{Sq}^1n_p=n_p\smile_{p-1}n_p=[\beta n_p]_2$ for the closed $n_p$, and a higher cup product with a negative index is zero. For $p=0,1,2,3$, it gives exactly Eqs.~\eqref{eq:intro-1d-complex}, \eqref{eq:intro-2d-complex} with $n_0=0$, \eqref{eq:intro-3d-parity} with $n_1=0$, and \eqref{eq:parity conservation}, as we have seen in Table~\ref{tb:obstruction function correspondence}.

For the bosonic layer with $p\ge1$, we conjecture that the obstruction function is
\begin{equation}
 \mathcal O_{p+3}
 =\frac12\bigl[\mathrm{Sq}^2n_{p+1}+\omega_2\smile n_{p+1}\bigr]
 +\mathcal O_{p+3}^{\gamma}[n_p].
 \label{eq:ca-twisted-master}
\end{equation}
The first term is the complex fermion part in the quadratic form, where the Steenrod square $\mathrm{Sq}^2n_{p+1}=n_{p+1}\smile_{p-1}n_{p+1}+n_{p+1}\smile_p\mathrm{d}n_{p+1}$ contains the correction term as in Eq.~\eqref{eq:4d-ca-upper-residual}. The second term is the Majorana phase
\begin{widetext}
\begin{equation}
\begin{aligned}
 \mathcal O_{p+3}^{\gamma}[n_p]={}&\frac12\Bigl[\zeta_{2,p}(\omega_2,n_p)+\mathcal X_{p+3}(n_p)
 +(\mathrm{Sq}^2n_p)\smile_{p+1}(\omega_2\smile n_p)
 +(\mathrm{Sq}^2n_p)\smile_{p+1}(s_1\smile\mathrm{Sq}^1n_p)\\
 &\qquad+(\omega_2\smile n_p)\smile_{p+1}(s_1\smile\mathrm{Sq}^1n_p)
 +\zeta_{1,p+1}(s_1,\mathrm{Sq}^1n_p)
 +(\omega_2\smile_1s_1)\smile\mathrm{Sq}^1n_p
 +s_1\smile\mathrm{Sq}^2n_p
 +s_1^2\smile\beta^+n_p\Bigr]\\
 &+\frac{(-1)^p}{4}\Bigl[\omega_2\smile\beta n_p+(\beta n_p)\smile_{p-1}(\beta n_p)\Bigr],
\end{aligned}
\label{eq:pip-phase-closed-mc}
\end{equation}
\end{widetext}
where $\zeta_{2,p}$ and $\zeta_{1,p+1}$ are the Cartan cochains and $\mathcal X_{p+3}$ is the Adem cochain, defined by Eqs.~\eqref{eq:app-ca-cartan-homotopy}, \eqref{eq:app-ca-twisted-cartan-homotopy} and \eqref{eq:app-ca-adem-primitive} with a general degree $p$. They exist in any degree, since the Cartan formula and the Adem relation hold in any degree. As explained at the beginning of this section, they are fixed only up to cocycles, whose cohomology classes are fixed by the physical calibration, namely by comparing with the lattice calculations, or in other words, we can absorb the extra cocycles into them to make our formula look nice, except the cocycle $s_1\smile\mathrm{Sq}^2n_p$, which we write separately. For example, for $p=1$ the right-hand side of Eq.~\eqref{eq:app-ca-adem-primitive} vanishes, and the comparison with the $2+1$D formula gives $\mathcal X_4(n_1)=(\mathrm{Sq}^1n_1)\smile(\mathrm{Sq}^1n_1)$, which is the analog of the last term of $\mathcal X_6$ in Eq.~\eqref{eq:app-ca-x3}. The carries $\beta n_p=\mathrm{d}n_p/2$ and $\beta^+n_p=(\beta n_p+[\beta n_p]_2)/2$ are defined in the same way as for $n_3$ in Sec.~\ref{sec:majorana_phase}.

The calculation of closedness in Secs.~\ref{subsec:ca-unitary-master} and \ref{subsec:ca-antiunitary} does not depend on the degree. Namely, the three pairwise higher cups $\smile_{p+1}$ cancel the cross terms of the Steenrod square $\mathrm{Sq}^2\bigl(\mathrm{Sq}^2_{\omega_2,s_1}(n_p)\bigr)$, the Cartan and Adem cochains cancel the remaining Steenrod squares, and the $1/4$ terms cancel the Bockstein residuals as in Eq.~\eqref{eq:4d-ca-bockstein-residual}. So $\mathcal O_{p+3}$ is closed when the lower equations hold, and the calculation in a general degree is given in Appendix~\ref{app:ca-descent}. As in $4+1$D, the closedness condition does not fix the sign of the $1/4$ bracket, and the sign $(-1)^p$ is chosen to agree with the lattice calculations, namely $+$ in $3+1$D and $-$ in $4+1$D.

This alternating sign comes from our convention for the bosonic phase.
If we redefine $\widetilde{\nu}_{p+2}=(-1)^p\nu_{p+2}$, the sign $(-1)^p$ disappears, since the $1/2$ terms do not change modulo one when the whole obstruction function changes its sign.
Here we keep the convention of the lattice calculations, and its relation to suspension is given in Appendix~\ref{app:ca-suspension}.

Let us check that the conjecture gives back the cases calculated on the lattice.
For $p=3$, Eq.~\eqref{eq:pip-phase-closed-mc} is exactly the Majorana phase~\eqref{eq:physical-majorana-phase-4d} without $\mathrm{d}_{s_1}B_5^\gamma$, and Eq.~\eqref{eq:ca-twisted-master} is the right-hand side of Eq.~\eqref{eq:ca-total-physical-dictionary} without its last coboundary.
For $p=2$, Eq.~\eqref{eq:pip-phase-closed-mc} is exactly the Majorana phase~\eqref{eq:intro-3d-gamma-shared}, since the carry $\beta^-n_2$ of Eq.~\eqref{eq:intro_open_carry} equals $\beta n_2$ for $n_1=0$ and $\tfrac12s_1^2\beta^+n_2=\tfrac14s_1^2(\beta n_2+[\beta n_2]_2)$.
The complex fermion parts are related by the same Leibniz rule as Eq.~\eqref{eq:ca-physical-upper-to-quadratic},
\begin{equation}
 \begin{aligned}
 \mathcal O_5^c+\mathcal O_5^{c\gamma}
 ={}&\frac12\bigl[\mathrm{Sq}^2n_3+\omega_2n_3\bigr]\\
 &+\mathrm{d}_{s_1}\left(\frac12n_3\smile_3\mathrm{d}n_3\right).
 \end{aligned}
 \label{eq:ca-3d-upper-to-quadratic}
\end{equation}
For $p=1$, with the above $\mathcal X_4$, Eq.~\eqref{eq:ca-twisted-master} is the $2+1$D obstruction function~\eqref{eq:intro-2d-phase} plus the coboundary ${\mathrm{d}_{s_1}\bigl[\tfrac18n_1^3+\tfrac12(n_2\,\smile\,n_1+n_2\,\smile_2\,\mathrm{d}n_2)\bigr]}$, where ${n_1^3=n_1\smile n_1\smile n_1}$ is evaluated over the integers. Therefore, up to coboundaries that can be absorbed into the bosonic phase, Eqs.~\eqref{eq:ca-obstruction-tower-roadmap}--\eqref{eq:pip-phase-closed-mc} give back all the obstruction functions obtained by the lattice calculations in $2+1$D, $3+1$D and $4+1$D without the $p+ip$ decoration, and the details of these comparisons are given in Appendix~\ref{app:pip-cochains}.

\subsection{Integer \texorpdfstring{$p+ip$}{p+ip} decoration and the complex-fermion obstruction}
\label{app:pip-parity-construction}
\label{sec:pip-formulas}
\label{subsec:4d-majorana-obstruction}
\label{subsec:pip-parity-4d}
\label{subsec:pip-math-setup}

Now we move on to non-zero $p+ip$ decoration $n_2$.
Then the Majorana chain decoration $n_3$ is no longer closed, and in the following we will see that the second bit of the integer $n_2$ plays an important role.
For an integer $x$, its first two bits determine its value modulo four:
\begin{equation}
x=[x]_2+2\bigl[\lfloor x/2\rfloor\bigr]_2\pmod{4}.
 \label{eq:4d_binary_digits}
\end{equation}
Note that $x$ can be negative, and the floor function goes to negative numbers instead of truncated toward zero.
For example, $x=0,1,2,-1$ gives $([x]_2,\bigl[\lfloor x/2\rfloor\bigr]_2)=(0,0),(1,0),(0,1),(1,1)$.
For $p=1,2$, the twisted integer equation $\mathrm{d}_{s_1}n_p=0$ implies the following relation for the second bit
\begin{equation}
 \mathrm{d}\bigl[\lfloor n_p/2\rfloor\bigr]_2=[n_p]_2\smile_{p-1}[n_p]_2+s_1\smile[n_p]_2\pmod{2},
 \label{eq:4d_digit_differential}
\end{equation}
where $[n_p]_2\smile_{p-1}[n_p]_2=\mathrm{Sq}^1[n_p]_2$.

Similar to the Majorana phase in Sec.~\ref{app:general-obstruction-derivation}, let us derive the obstruction function $\mathcal O_5$ in $\mathrm{d}n_4=\mathcal O_5$ from its closedness.
Now the lower equations are $\mathrm{d}_{s_1}n_2=0$ and $\mathrm{d}n_3=[n_2]_2^2+\widetilde{\omega}_2[n_2]_2$ in Eq.~\eqref{eq: p+ip O4}, with $\widetilde{\omega}_2$ of Eq.~\eqref{eq:pip_physical_frame}.

We start with the Majorana part, which is the twisted Steenrod square $\mathrm{Sq}^2_{\omega_2,s_1}(n_3)$ of Eq.~\eqref{eq:twisted-sq2}, as in Sec.~\ref{subsec:ca-unitary-master}.
Since $n_3$ is no longer closed, the Steenrod squares in it are the open squares of Eq.~\eqref{eq:app-ca-open-square}, and their differential terms give the exchange part $\mathcal O_5^{\gamma\psi}$ of Eq.~\eqref{eq:pip_physical_O5_mixed}, while the other terms give $\mathcal O_5^\gamma$ of Eq.~\eqref{eq:pip_physical_O5_gamma}, up to a coboundary,
\begin{equation}
 \mathcal O_5^\gamma+\mathcal O_5^{\gamma\psi}
 =\mathrm{Sq}^2_{\omega_2,s_1}(n_3)+\mathrm{d}(n_3\smile_2n_3).
 \label{eq:pip-maintext-parity-identification}
\end{equation}
Its coboundary is
\begin{equation}
 \mathrm{d}\,\mathrm{Sq}^2_{\omega_2,s_1}(n_3)=\mathrm{Sq}^2_{\omega_2,s_1}(\mathrm{d}n_3)\pmod{2},
 \label{eq:4d-pip-open-square-boundary}
\end{equation}
since $\mathrm{d}\,\mathrm{Sq}^ku=\mathrm{Sq}^k(\mathrm{d}u)$ for the open squares [see Eq.~\eqref{eq:app-ca-square-boundary}].
Without the $p+ip$ decoration, we have $\mathrm{d}n_3=0$ and it vanishes.
Now it does not vanish, and the $p+ip$ part $\mathcal O_5^\psi$ in Eq.~\eqref{eq:pip_physical_d3} must cancel it, just as the Majorana phase cancels Eq.~\eqref{eq:4d-ca-upper-residual}.

Let us first look at the simplest case $s_1=\omega_2=0$, where $\mathrm{d}n_3=[n_2]_2^2$, and the right-hand side of Eq.~\eqref{eq:4d-pip-open-square-boundary} is $\mathrm{Sq}^2([n_2]_2^2)$. The Cartan cochain cancels it, since $\mathrm{d}\zeta_{2,2}([n_2]_2,[n_2]_2)=\mathrm{Sq}^2([n_2]_2^2)+([n_2]_2\smile_1[n_2]_2)^2$, and leaves $([n_2]_2\smile_1[n_2]_2)^2$. This is similar to the residual~\eqref{eq:4d-ca-bockstein-residual} of the closed Majorana decoration, where we needed a $1/4$ phase to cancel it. Here, it is canceled by the second bit of $n_2$, because $\mathrm{d}\bigl[\lfloor n_2/2\rfloor\bigr]_2=[n_2]_2\smile_1[n_2]_2$ by Eq.~\eqref{eq:4d_digit_differential}, so that $\bigl[\lfloor n_2/2\rfloor\bigr]_2\smile([n_2]_2\smile_1[n_2]_2)$ has the coboundary $([n_2]_2\smile_1[n_2]_2)^2$. In other words, the second bit of the integer $n_2$ plays the role of the $1/4$ phase. So in this case, the obstruction function is
\begin{equation}
 \begin{aligned}
 \mathcal O_5={}&n_3\smile_1n_3+\mathrm{d}n_3\smile_2n_3
       +\zeta_{2,2}([n_2]_2,[n_2]_2)\\
       &+\bigl[\lfloor n_2/2\rfloor\bigr]_2\smile([n_2]_2\smile_1[n_2]_2),
 \end{aligned}
 \label{eq:pip-O5-untwisted-four}
\end{equation}
where the first two terms are Eq.~\eqref{eq:pip-maintext-parity-identification} for $s_1=\omega_2=0$.

For general symmetries, the calculation is the same. Now $\mathrm{d}n_3=[n_2]_2^2+\widetilde{\omega}_2[n_2]_2$ has two terms, so the twisted Steenrod square in Eq.~\eqref{eq:4d-pip-open-square-boundary} has cross terms between them, which are canceled by the higher cups $[n_2]_2^2\smile_3(\widetilde{\omega}_2[n_2]_2)+s_1\bigl[[n_2]_2^2\smile_4(\widetilde{\omega}_2[n_2]_2)\bigr]$, as in Eq.~\eqref{eq:ca-five-cochain-polarization} one degree lower. The Steenrod squares $\mathrm{Sq}^2([n_2]_2^2)$ and $\mathrm{Sq}^2(\widetilde{\omega}_2[n_2]_2)$ of the two terms are canceled by the two Cartan cochains,
\begin{widetext}
\begin{equation}
 \begin{aligned}
 \mathrm{d}\zeta_{2,2}([n_2]_2,[n_2]_2)
   &={}\mathrm{Sq}^2([n_2]_2^2)+([n_2]_2\smile_1[n_2]_2)^2,\\
 \mathrm{d}\zeta_{2,2}(\widetilde{\omega}_2,[n_2]_2)
   &={}\mathrm{Sq}^2(\widetilde{\omega}_2[n_2]_2)
       +\widetilde{\omega}_2^2[n_2]_2
       +(\widetilde{\omega}_2\smile_1\widetilde{\omega}_2)([n_2]_2\smile_1[n_2]_2)
       +\widetilde{\omega}_2[n_2]_2^2.
 \end{aligned}
 \label{eq:4d-pip-parity-cartan-adem}
\end{equation}
\end{widetext}
The first line is the Adem relation $\mathrm{Sq}^2\mathrm{Sq}^2=\mathrm{Sq}^3\mathrm{Sq}^1$ on the input $[n_2]_2$, so $\zeta_{2,2}([n_2]_2,[n_2]_2)$ plays the role of the Adem cochain here.
Note that it has the same coboundary as $\mathcal X_5([n_2]_2)$ of Eq.~\eqref{eq:intro-3d-Adem-shared}, but they are different cochains.
After these cancellations, and using $\omega_2=\widetilde{\omega}_2+s_1^2$ modulo two, what remains is
\begin{widetext}
\begin{equation}
 ([n_2]_2\smile_1[n_2]_2)^2
 +(\widetilde{\omega}_2\smile_1\widetilde{\omega}_2)([n_2]_2\smile_1[n_2]_2)
 +s_1^2\bigl([n_2]_2^2+\widetilde{\omega}_2[n_2]_2\bigr)
 +s_1\bigl[\mathrm{Sq}^1([n_2]_2^2)+\mathrm{Sq}^1(\widetilde{\omega}_2[n_2]_2)\bigr].
 \label{eq:4d-pip-parity-remainder}
\end{equation}
As in the simplest case, these terms are canceled by the terms with the second bit, together with two more terms with $\omega_2, s_1$,
\begin{equation}
\begin{aligned}
 &\mathrm{d}\Bigl[(\widetilde{\omega}_2\smile_1\widetilde{\omega}_2+s_1\widetilde{\omega}_2)\bigl[\lfloor n_2/2\rfloor\bigr]_2
 +\bigl[(\widetilde{\omega}_2\smile_1\widetilde{\omega}_2)\smile_1s_1+s_1(s_1\smile_1\widetilde{\omega}_2)\bigr][n_2]_2\Bigr]\\
 &\quad=(\widetilde{\omega}_2\smile_1\widetilde{\omega}_2)\operatorname{Sq}^1[n_2]_2
 +s_1\widetilde{\omega}_2\operatorname{Sq}^1[n_2]_2
 +s_1(\widetilde{\omega}_2\smile_1\widetilde{\omega}_2)[n_2]_2+s_1^2\widetilde{\omega}_2[n_2]_2,
\end{aligned}
\label{eq:4d-pip-background-cancellation}
\end{equation}
\begin{align}
 &\mathrm{d}\Bigl[\bigl[\lfloor n_2/2\rfloor\bigr]_2([n_2]_2\smile_1[n_2]_2)+s_1\bigl[\lfloor n_2/2\rfloor\bigr]_2[n_2]_2\Bigr]\nonumber\\
 &\quad=([n_2]_2\smile_1[n_2]_2)^2+s_1\bigl[[n_2]_2([n_2]_2\smile_1[n_2]_2)+([n_2]_2\smile_1[n_2]_2)[n_2]_2\bigr]+s_1^2[n_2]_2^2.
 \label{eq:4d-pip-digit-cancellation}
\end{align}
\end{widetext}
These identities follow from Eq.~\eqref{eq:4d_digit_differential} and the Leibniz rule~\eqref{eq:app-ca-cupi-differential}, and their right-hand sides add up to Eq.~\eqref{eq:4d-pip-parity-remainder}.
Collecting the higher cups, the Cartan cochains and these terms, we get exactly the $p+ip$ part $\mathcal O_5^\psi$ in Eq.~\eqref{eq:pip_physical_O5_pure}.
Therefore, we have $\mathrm{d}\mathcal O_5=0$ whenever the lower equations hold.
Note that this is the closedness of the complete $\mathcal O_5$, while $\mathcal O_5^\psi$ alone is not closed.
The same calculation can be done for the integer decoration in a general degree, which is given in Appendix~\ref{app:pip-common-form}.

\subsection{Bosonic obstruction with \texorpdfstring{$p+ip$}{p+ip} decoration}
\label{app:phase-comparison}
\label{subsec:pip-phase-4d}

Finally, let us construct the bosonic obstruction function $\mathcal O_6$ with the $p+ip$ decoration.
Different from $\mathcal O_4^\psi$ and $\mathcal O_5$, we do not get this part from our physical lattice construction, since we do not have a fixed-point wave function for the $p+ip$ layers so that it is technically hard to compute the Berry phase.
Instead, we only derive its mathematical form from the closedness condition in the same way as the Majorana phase in Sec.~\ref{app:general-obstruction-derivation}, and the cohomology class that the closedness condition can not decide is fixed by the physical calibration at the end of this subsection.

Roughly speaking, we start with the complex fermion part and cancel its coboundary step by step: the cross terms by higher cups, the Majorana part by the Majorana phase, and the rest by the $p+ip$ terms, where the integer carries need some care.
As in Eq.~\eqref{eq:pip-intro-general-equations}, the result has six parts, where the superscripts $c$, $\gamma$ and $\psi$ denote the complex fermions, the Majorana chains and the $p+ip$ layers.

\textbf{Complex fermion parts}
We start with the complex fermion part $\tfrac12[\mathrm{Sq}^2n_4+\omega_2n_4]$, whose coboundary is $\tfrac12[\mathrm{Sq}^2(\mathrm{d}n_4)+\omega_2\mathrm{d}n_4]$ as in Eq.~\eqref{eq:4d-ca-upper-residual}.
Now $\mathrm{d}n_4=\mathcal O_5$ contains the $p+ip$ part $\mathcal O_5^\psi$ of Eq.~\eqref{eq:pip_physical_O5_pure}, and by Eq.~\eqref{eq:pip-maintext-parity-identification}, with the twisted Steenrod square of Eq.~\eqref{eq:twisted-sq2},
\begin{equation}
 \mathrm{d}n_4=\mathrm{Sq}^2_{\omega_2,s_1}(n_3)+\mathcal O_5^\psi+\mathrm{d}(n_3\smile_2n_3)\pmod{2}.
 \label{eq:4d-pip-upper-split}
\end{equation}
Since the Steenrod square $\mathrm{Sq}^2$ is not linear, $\mathrm{Sq}^2(\mathrm{d}n_4)$ consists of the Steenrod squares $\mathrm{Sq}^2\bigl(\mathrm{Sq}^2_{\omega_2,s_1}(n_3)\bigr)$ and $\mathrm{Sq}^2\mathcal O_5^\psi$ of the Majorana part and the $p+ip$ part, together with their cross terms. As in Eq.~\eqref{eq:ca-five-cochain-polarization}, the cross terms are canceled by the higher cup $\tfrac12\mathrm{Sq}^2_{\omega_2,s_1}(n_3)\smile_4\mathcal O_5^\psi$, and the coboundary $\mathrm{d}(n_3\smile_2n_3)$ is treated in the same way. Since the two parts are not closed separately, this leaves a few terms with $\mathrm{d}n_3$, which we collect at the end. Then we put the complex fermions in the operator order of the $F$ move as in Eq.~\eqref{eq:ca-physical-upper-to-quadratic} (see Appendix~\ref{app:pip-rephasings}), and get the three complex fermion parts. The first two are Eqs.~\eqref{eq:intro-4d-O6-c} and \eqref{eq:intro-4d-O6-cgamma} with $\mathrm{d}n_4=\mathcal O_5$, which also hold for anti-unitary symmetries, and the third one is
\begin{equation}
 \begin{aligned}
\mathcal{O}_6^{c\psi}
=\frac12\Big[&
 (\mathcal{O}_5^\gamma+\mathcal{O}_5^{\gamma\psi})
                                      \smile_4\mathcal{O}_5^\psi\\
 &+\mathcal{O}_5^\psi\smile_4
           (\mathcal{O}_5^\gamma+\mathcal{O}_5^{\gamma\psi})
 +\mathcal{O}_5^\psi\smile_4\mathcal{O}_5^\psi\\
 &+(n_3\smile_2n_3)\smile_2(n_3\smile_2n_3)+\omega_2(n_3\smile_3\mathrm{d}n_3)\\
 &+[\beta^-n_3]_2\smile_2[\beta^-n_3]_2\\
 &+(n_3\smile_2n_3)\smile_3\mathrm{d}(n_3\smile_2n_3)\\
 &+\mathrm{d}(n_3\smile_2n_3)\smile_4(\mathcal{O}_5^\gamma+\mathcal{O}_5^{\gamma\psi})\Big].
\end{aligned}
 \label{eq:4d_O6_cpsi}
\end{equation}
Here $\mathcal O_5^\gamma$, $\mathcal O_5^{\gamma\psi}$ and $\mathcal O_5^\psi$ are the three parts of $\mathcal O_5$ in Eqs.~\eqref{eq:pip_physical_O5_gamma}--\eqref{eq:pip_physical_O5_pure}, and $[\beta^-n_3]_2$ is the parity of the carry $\beta^-n_3$ of Eq.~\eqref{eq:intro_open_carry}. Its first three terms complete $\mathcal O_6^{c\gamma}$ into $\tfrac12\mathrm{d}n_4\smile_4\mathrm{d}n_4$, so that the complex fermion parts add up to $\tfrac12[\omega_2n_4+n_4\smile_2n_4+\mathrm{d}n_4\smile_3n_4+\mathrm{d}n_4\smile_4\mathrm{d}n_4]$, the same form as without the $p+ip$ decoration. The remaining terms depend only on $n_3$, and they come from the coboundary $\mathrm{d}(n_3\smile_2n_3)$ in Eq.~\eqref{eq:4d-pip-upper-split} and the operator ordering. If $n_2=0$, we have $\mathcal O_5^\psi=0$, $\mathrm{d}n_3=0$ and $[\beta^-n_3]_2=n_3\smile_2n_3$, so $\mathcal O_6^{c\psi}=0$, and the first two parts reduce to Eqs.~\eqref{eq:physical-complex-phase-4d} and \eqref{eq:physical-mixed-phase-4d}.

\textbf{Majorana part}
In the coboundary of the complex fermion part, the terms with only the Majorana part are
\begin{equation}
 \frac12\Bigl[\mathrm{Sq}^2\bigl(\mathrm{Sq}^2_{\omega_2,s_1}(n_3)\bigr)+\omega_2\mathrm{Sq}^2_{\omega_2,s_1}(n_3)\Bigr],
 \label{eq:pip-phase-majorana-target}
\end{equation}
and they are canceled by the Majorana phase, as in Sec.~\ref{app:general-obstruction-derivation}.
For a closed Majorana decoration, the Majorana phase is Eq.~\eqref{eq:physical-majorana-phase-4d}: its $1/2$ part cancels Eq.~\eqref{eq:pip-phase-majorana-target} up to the Bockstein residual~\eqref{eq:4d-ca-bockstein-residual}, which is canceled by its $1/4$ part.
Now $n_3$ is not closed, and we write the right-hand side of Eq.~\eqref{eq: p+ip O4} with its $0,1$ values as the $\mathbb Z_2$-valued cochain
\begin{equation}
 \mathcal O_4=[\mathrm{d}n_3]_2
 =\bigl[[n_2]_2^2+\widetilde{\omega}_2[n_2]_2\bigr]_2,
 \label{eq:pip-phase-checked-obstruction}
\end{equation}
which is closed.
When $\mathcal O_4\neq0$, the formula~\eqref{eq:pip-phase-closed-mc} can not be used directly, and we continue its $1/2$ part to an open $n_3$ in two steps, while the $1/4$ part is treated separately below with the integer carries.

First, we complete Eq.~\eqref{eq:pip-phase-majorana-target} into a cocycle.
For an open $n_3$, Eq.~\eqref{eq:pip-phase-majorana-target} is no longer closed, and by Eq.~\eqref{eq:4d-pip-open-square-boundary}, its coboundary is the same expression with $n_3$ replaced by $\mathcal O_4$.
Since $\mathcal O_4$ is closed, this coboundary is canceled by that of the $1/2$ part of the Majorana phase of $\mathcal O_4$ itself, namely Eq.~\eqref{eq:pip-phase-closed-mc} with $p=4$, up to the Bockstein residual of $\mathcal O_4$.
Since $\mathcal O_4=\mathrm{d}n_3$ modulo two, this residual is in turn the coboundary of a few terms with $\mathrm{Sq}^1n_3$.
Adding these terms, we get a $\mathbb Z_2$-valued 7-cocycle, which vanishes for $n_3=0$.

Second, we write this 7-cocycle as a coboundary, by interpolating $n_3$ from zero.
For each 6-simplex $\Delta$, consider the prism $\Delta\times[0,1]$, whose boundary consists of the bottom $\Delta\times\{0\}$, the top $\Delta\times\{1\}$ and the side $(\partial\Delta)\times[0,1]$.
On a simplex of the prism, we take the decoration to be $n_3$ of its projection to $\Delta$ if its first vertex is on the top, and zero otherwise, so it is $n_3$ on the top and zero on the bottom, and we take the backgrounds to be those of $\Delta$.
Then we evaluate the 7-cocycle on the 7-simplices of the prism, and their sum modulo two gives a 6-cochain on $\Delta$.
Its coboundary on a 7-simplex $\Delta'$ is the sum over the side of the prism over $\Delta'$, since the prisms over the faces of $\Delta'$ make up this side.
On the other hand, the sum of a cocycle over the whole boundary of the prism vanishes modulo two, so the sum over the side equals the sum over the top and the bottom, namely the 7-cocycle at $n_3$, since it vanishes at zero.
This is the Stokes formula of the prism.
Therefore, the coboundary of this 6-cochain is the 7-cocycle, and $\tfrac12$ of it is the $1/2$ part of the Majorana phase for an open $n_3$, which cancels Eq.~\eqref{eq:pip-phase-majorana-target}.
Its explicit formula is given in Appendix~\ref{app:pip-continuation}.

After a coboundary transformation as in Eq.~\eqref{eq:majorana-phase-redefinition-4d}, namely shifting $\nu_5$ by a fixed 5-cochain (see Appendix~\ref{app:pip-rephasings}), the result can be written in a short form with the carry $\beta^-n_3$ of Eq.~\eqref{eq:intro_open_carry}, where $\mathrm{d}n_3$ in the numerator is evaluated over the integers before the $0,1$ lift of $\mathcal O_4$ is subtracted:
\begin{widetext}
\begin{equation}
 \begin{aligned}
\mathcal{O}_6^\gamma
={}&\frac12\Big[
 \zeta_{2,3}(\omega_2,n_3)+\mathcal X_6(n_3)
 +(n_3\smile_1n_3)\smile_4(\omega_2n_3)
 +(n_3\smile_1n_3)\smile_4(s_1[\beta^-n_3]_2)\\
&\qquad+(\omega_2n_3)\smile_4(s_1[\beta^-n_3]_2)
 +\zeta_{1,4}(s_1,[\beta^-n_3]_2)
 +(\omega_2\smile_1s_1)[\beta^-n_3]_2
 +s_1(n_3\smile_1n_3)\Big]\\
&-\frac14\Big[
 \omega_2\beta^-n_3
 +(\beta^-n_3)\smile_2(\beta^-n_3)\Big]
 +\frac14s_1^2(\beta^-n_3+[\beta^-n_3]_2).
\end{aligned}
 \label{eq:4d_O6_gamma}
\end{equation}
\end{widetext}
Here $\zeta_{2,3}$ and $\zeta_{1,4}$ are the Cartan cochains of Eqs.~\eqref{eq:intro-zeta23} and \eqref{eq:app-ca-zeta1-words}, $\mathcal X_6$ is the Adem cochain of Eq.~\eqref{eq:app-ca-x3}, and the last term is the term $\tfrac12s_1^2\beta^+n_3$ of Eq.~\eqref{eq:physical-majorana-phase-4d} with $\beta n_3$ replaced by $\beta^-n_3$.
For $n_2=0$, we have $\beta^-n_3=\beta n_3$, and this is just Eq.~\eqref{eq:physical-majorana-phase-4d}.
Since the closed formula is used one degree higher, the coboundary of this phase also contains the Majorana phase $\mathcal O_7^\gamma[\mathcal O_4]$, namely Eq.~\eqref{eq:pip-phase-closed-mc} with $p=4$ evaluated on $\mathcal O_4$ instead of $n_p$, where the Cartan and Adem cochains for $p=4$ are given in Appendix~\ref{app:ca-full-x4}.
We collect it at the end together with the other terms with $\mathcal O_4$.

\textbf{Majorana--$p+ip$ part}
The additional terms of the continuation form the Majorana--$p+ip$ part
\begin{equation}
 \begin{aligned}
\mathcal{O}_6^{\gamma\psi}
={}&\frac12\Big[\mathcal W_6[n_3]
 +(\mathcal{O}_5^\gamma+\mathcal{O}_5^{\gamma\psi})\smile_4\mathcal{O}_5^\psi\Big]\\
&-\frac14\Big[(\beta^-n_3)\smile_3\beta\mathcal O_4
 +\mathcal O_4\smile_1n_3-n_3\smile_1\mathcal O_4\Big].
\end{aligned}
 \label{eq:4d_O6_gammapsi}
\end{equation}
Here $\mathcal W_6[n_3]$ is a fixed $\mathbb Z_2$-valued 6-cochain, which is a sum of $1{,}897$ word products of $n_3$, $\mathcal O_4$, $\omega_2$ and $s_1$, evaluated by the cutting rule of Sec.~\ref{sec:intro_notation}, and it vanishes as a whole when $\mathcal O_4=0$.
However, it is a very long table, which we can not write as a nice formula, so we give it in our GitHub repository~\cite{RenFSPTAHSS}.
The second term is the higher cup that cancels the cross terms between the Majorana part and the $p+ip$ part of $\mathrm{d}n_4$, as mentioned above.
In the $1/4$ bracket, $\beta\mathcal O_4=\mathrm{d}\mathcal O_4/2$ is the Bockstein of $\mathcal O_4$, and the cups are the signed integer cups of the $0,1$ values of $n_3$ and $\mathcal O_4$.
The first $1/4$ term is needed for the integer carries below, while $\mathcal W_6[n_3]$ and the last two terms are what the continuation leaves after the coboundary transformation above.

\textbf{Integer carries}
The $1/4$ terms need more care.
For a closed $n_3$, those in Eq.~\eqref{eq:4d_O6_gamma} cancel the Bockstein residual~\eqref{eq:4d-ca-bockstein-residual}, because $\mathrm{d}(\beta n_3)=0$.
Now the integer coboundary $\mathrm{d}n_3$ is the $0,1$ lift of $\mathcal O_4$ plus $2\beta^-n_3$, so
\begin{equation}
 \mathrm{d}(\beta^-n_3)=-\beta\mathcal O_4.
 \label{eq:pip-phase-open-carry-derivative}
\end{equation}
With the signed Leibniz rule~\eqref{eq:app-ca-integral-cupi-differential} and $\mathrm{d}\omega_2=2\beta\omega_2$, the $1/4$ bracket of Eq.~\eqref{eq:4d_O6_gamma} then has the coboundary
\begin{equation}
 \begin{aligned}
 &\mathrm{d}\Bigl\{-\frac14\bigl[\omega_2\beta^-n_3+(\beta^-n_3)\smile_2(\beta^-n_3)\bigr]\Bigr\}\\
 &\quad=\frac14\bigl[\omega_2\beta\mathcal O_4+\beta\mathcal O_4\smile_2(\beta^-n_3)\\
 &\qquad\quad+(\beta^-n_3)\smile_2\beta\mathcal O_4\bigr]\pmod{\frac12},
 \end{aligned}
 \label{eq:pip-phase-majorana-carry-boundary}
\end{equation}
where $(\mathrm{mod}\ \tfrac12)$ means that we only keep the $1/4$ terms here, and the $1/2$ terms are treated together with the others.
The terms with $\beta^-n_3$ are canceled by the first $1/4$ term of $\mathcal O_6^{\gamma\psi}$, since
\begin{equation}
 \begin{aligned}
 &\mathrm{d}\bigl[(\beta^-n_3)\smile_3\beta\mathcal O_4\bigr]
 =-\beta\mathcal O_4\smile_3\beta\mathcal O_4\\
 &\quad+(\beta^-n_3)\smile_2\beta\mathcal O_4-\beta\mathcal O_4\smile_2(\beta^-n_3).
 \end{aligned}
\end{equation}
So the $1/4$ terms of $\mathcal O_6^\gamma$ and $\mathcal O_6^{\gamma\psi}$ leave $\tfrac14[\omega_2\beta\mathcal O_4+\beta\mathcal O_4\smile_3\beta\mathcal O_4]$, which depends only on $n_2$ through $\mathcal O_4$, and is the $1/4$ part of $\mathcal O_7^\gamma[\mathcal O_4]$ mentioned above. It is canceled by a complementary carry from the $p+ip$ layer,
\begin{equation}
 \beta_4^\psi
 =\frac{\mathcal O_4-n_2^2-\widetilde{\omega}_2n_2}{2},
 \label{eq:pip-phase-K4}
\end{equation}
where the numerator is computed over the integers and is even on every simplex.
Its coboundary is
\begin{equation}
 \mathrm{d}\beta_4^\psi
 =\beta\mathcal O_4-(\beta_{s_1}\widetilde{\omega}_2)n_2,
 \label{eq:pip-phase-carry-derivatives}
\end{equation}
where $\beta_{s_1}\widetilde{\omega}_2=\mathrm{d}_{s_1}\widetilde{\omega}_2/2$ is the twisted Bockstein of $\widetilde{\omega}_2$.
Namely, $\beta\mathcal O_4$ cancels in the sum of the two carries, $\beta^-n_3+\beta_4^\psi=(\mathrm{d}n_3-n_2^2-\widetilde{\omega}_2n_2)/2$, whose coboundary does not depend on $n_3$.
Then we take the $1/4$ phase of the $p+ip$ carry, whose first two terms are those of the $1/4$ bracket of Eq.~\eqref{eq:4d_O6_gamma} with $\beta^-n_3$ replaced by $\beta_4^\psi$, and whose last two terms contain the two parts of $\mathrm{d}\beta_4^\psi$.
By Eq.~\eqref{eq:pip-phase-carry-derivatives} and the signed Leibniz rule, its coboundary is
\begin{widetext}
\begin{equation}
 \begin{aligned}
 &\mathrm{d}\Bigl\{\frac14\Bigl[\omega_2\beta_4^\psi+\beta_4^\psi\smile_2\beta_4^\psi
 +\beta\mathcal O_4\smile_3\beta_4^\psi
 -\beta_4^\psi\smile_3\bigl((\beta_{s_1}\widetilde{\omega}_2)n_2\bigr)\Bigr]\Bigr\}\\
 &\quad=\frac14\bigl[\omega_2\beta\mathcal O_4-\beta\mathcal O_4\smile_3\beta\mathcal O_4\bigr]
 +\frac14\bigl[\bigl((\beta_{s_1}\widetilde{\omega}_2)n_2\bigr)\smile_3\bigl((\beta_{s_1}\widetilde{\omega}_2)n_2\bigr)
 -\omega_2(\beta_{s_1}\widetilde{\omega}_2)n_2\bigr]\pmod{\frac12}.
 \end{aligned}
 \label{eq:pip-phase-pip-carry-boundary}
\end{equation}
\end{widetext}
Its first bracket cancels the above $\tfrac14[\omega_2\beta\mathcal O_4+\beta\mathcal O_4\smile_3\beta\mathcal O_4]$ up to the $1/2$ term $\tfrac12\omega_2\beta\mathcal O_4$, and the second bracket is canceled in the pure $p+ip$ part below.

\textbf{Pure $p+ip$ part}
What remains depends only on $(n_2,\omega_2,s_1)$, namely the terms $\tfrac12[\mathrm{Sq}^2\mathcal O_5^\psi+\omega_2\mathcal O_5^\psi]$ with only the $p+ip$ part in the coboundary of the complex fermion part, the terms with $\mathcal O_4$ collected above, and the second bracket of Eq.~\eqref{eq:pip-phase-pip-carry-boundary}.
They are canceled by the pure $p+ip$ part
\begin{widetext}
\begin{equation}
 \begin{aligned}
\mathcal{O}_6^\psi
={}&\frac12\bigl[y_6[n_2;\omega_2,s_1]+s_1\mathcal{O}_5^\psi\bigr]
 +\frac14\Bigl[\omega_2\beta_4^\psi+\beta_4^\psi\smile_2\beta_4^\psi
 +\beta\mathcal O_4\smile_3\beta_4^\psi
 -\beta_4^\psi\smile_3\bigl((\beta_{s_1}\widetilde{\omega}_2)n_2\bigr)\Bigr]\\
 &-\frac14\Bigl[
 \smile_{12132434}
 ([\beta_{s_1}\widetilde{\omega}_2]_2,
  [\beta_{s_1}\widetilde{\omega}_2]_2,[n_2]_2,[n_2]_2)
 +\bigl[\lfloor (\beta_{s_1}\widetilde{\omega}_2)/2\rfloor\bigr]_2
       ([n_2]_2\smile_1[n_2]_2)\\
 &\qquad +(s_1[\beta_{s_1}\widetilde{\omega}_2]_2)\bigl[\lfloor n_2/2\rfloor\bigr]_2
 +s_1([\beta_{s_1}\widetilde{\omega}_2]_2\smile_1s_1)[n_2]_2
 \Bigr]_2
 +\frac18\widetilde{\omega}_2n_2^2
   +\frac1{16}\mathfrak P_{s_1}(\widetilde{\omega}_2)n_2+\frac1{12}n_2^3.
\end{aligned}
 \label{eq:pip-phase-pure6}
\end{equation}
\end{widetext}
The first $1/4$ bracket is the $1/4$ phase of the $p+ip$ carry in Eq.~\eqref{eq:pip-phase-pip-carry-boundary}.
The next bracket and the two terms after it cancel the second bracket of Eq.~\eqref{eq:pip-phase-pip-carry-boundary} up to $1/2$ terms.
Here the word $\smile_{12132434}$ is evaluated by the cutting rule of Sec.~\ref{sec:intro_notation}, the whole bracket is first reduced modulo two and its $0$ or $1$ value is used, and $\mathfrak P_{s_1}(\widetilde{\omega}_2)$ is the Pontryagin square~\eqref{eq:intro-pontryagin} of $\widetilde{\omega}_2$ with the twisted differential,
\begin{equation}
 \mathfrak P_{s_1}(\widetilde{\omega}_2)
 =\widetilde{\omega}_2\widetilde{\omega}_2
  +\widetilde{\omega}_2\smile_1\mathrm{d}_{s_1}\widetilde{\omega}_2\quad\text{in }\mathbb Z,
 \label{eq:4d_background_pontryagin}
\end{equation}
whose exact integer value, not only its value modulo four, is used in the $1/16$ term.
Each term of the bracket contains $\beta_{s_1}\widetilde{\omega}_2$, and the coboundaries of $\tfrac18\widetilde{\omega}_2n_2^2$ and $\tfrac1{16}\mathfrak P_{s_1}(\widetilde{\omega}_2)n_2$ are proportional to $\beta_{s_1}\widetilde{\omega}_2$, because $\mathrm{d}_{s_1}\widetilde{\omega}_2=2\beta_{s_1}\widetilde{\omega}_2$ and $\mathrm{d}_{s_1}n_2=0$.
So when $\beta_{s_1}\widetilde{\omega}_2=0$, the bracket vanishes, and these two terms are cocycles, so that their coefficients are not fixed by the closedness condition, as for the cocycle $n_2^3/12$ below.
The term $\tfrac12s_1\mathcal O_5^\psi$ comes from the coboundary transformation above, whose shift of $\nu_5$ also contains $\tfrac12s_1n_4$, with the twisted coboundary $\tfrac12s_1\mathcal O_5$.

After these cancellations, the remaining coboundary is $1/2$ times a $\mathbb Z_2$-valued 7-cochain.
It is canceled by the $\mathbb Z_2$-valued correction $y_6$, whose coboundary is twice the remaining coboundary,
\begin{widetext}
\begin{equation}
 \begin{aligned}
 \mathrm{d}y_6=\biggl[&
  2\mathrm{d}_{s_1}\Bigl(\mathcal O_6^\psi\big|_{y_6=0}-\frac12s_1\mathcal O_5^\psi
   +\frac14\omega_2\mathcal O_4
   +\frac12\mathcal O_4\smile_1
       (\mathrm{Sq}^1\omega_2+s_1\omega_2)\Bigr)\\
  &+\mathcal O_5^\psi\smile_3\mathcal O_5^\psi
       +\mathrm{Sq}^2_{\omega_2,s_1}(\mathcal O_4)\smile_4\mathcal O_5^\psi
       +\omega_2\mathcal O_5^\psi
  +2\mathcal O_{7}^{\gamma}[\mathcal O_4]
 \biggr]_2\pmod{2}.
 \end{aligned}
 \label{eq:4d-pip-binary-completion-equation}
\end{equation}
\end{widetext}
Here $\mathcal O_6^\psi|_{y_6=0}$ is Eq.~\eqref{eq:pip-phase-pure6} with $y_6=0$, and all phase terms take their rational values in the formulas, before the reduction modulo one. The first term is twice the coboundary of $\mathcal O_6^\psi$ without $\tfrac12y_6$ and $\tfrac12s_1\mathcal O_5^\psi$. Here $\tfrac12s_1\mathcal O_5^\psi$ is left out because it is a part of $\tfrac12s_1\mathcal O_5=\mathrm{d}_{s_1}(\tfrac12s_1n_4)$, which is closed as a whole. The next three terms are the terms with only $\mathcal O_5^\psi$ in $\mathrm{Sq}^2(\mathrm{d}n_4)+\omega_2\mathrm{d}n_4$ of the complex fermion part, where $\mathrm{d}\mathcal O_5^\psi=\mathrm{Sq}^2_{\omega_2,s_1}(\mathcal O_4)$ by Sec.~\ref{app:pip-parity-construction}. The last term, together with $\tfrac14\omega_2\mathcal O_4+\tfrac12\mathcal O_4\smile_1(\mathrm{Sq}^1\omega_2+s_1\omega_2)$, is the remaining coboundary of the Majorana parts, which depends on $n_3$ only through $\mathcal O_4$, as mentioned below Eq.~\eqref{eq:4d_O6_gamma}. Since the $1/4$ terms cancel as above, the bracket is an integer, so the right-hand side is a $\mathbb Z_2$-valued 7-cochain of $(n_2,\omega_2,s_1)$ alone. It is a cocycle, since it is twice the coboundary of the other terms, so Eq.~\eqref{eq:4d-pip-binary-completion-equation} fixes $y_6$ only up to a cocycle, and we take the particular solution constructed in Appendix~\ref{app:pip-phase-evaluation}. Similar to $\mathcal W_6[n_3]$, this $y_6$ is a very long table: on a 6-simplex, it is a sum of $458{,}647$ products of the values of $s_1$, $\omega_2$ and the first three bits of $n_2$, and we give it in our GitHub repository~\cite{RenFSPTAHSS}. With all these, the complete obstruction function satisfies
\begin{equation}
 \mathrm{d}_{s_1}\mathcal O_6=0\pmod{1}
 \label{eq:4d-terminal-closure}
\end{equation}
whenever the lower equations hold.

\textbf{Physical calibration}
Finally, let us explain how the formula is completely fixed, namely the physical calibration of the terms not fixed by closedness.
The closedness condition determines $\mathcal O_6$ only up to cocycles, and adding a cocycle can change the cohomology class of $\mathcal O_6$ obstruction function.
For the complex fermion and Majorana chain parts, these cocycles are fixed by comparing with the physical lattice calculation, as in Sec.~\ref{app:general-obstruction-derivation}.
For the $p+ip$'s bosonic obstruction function, we do not have a physical lattice calculation, and such cocycles enter in three places: the cocycle in $y_6$, the cocycle $n_2^3/12$, since the twisted Leibniz rule and $\mathrm{d}_{s_1}n_2=0$ give $\mathrm{d}_{s_1}(n_2^3)=0$, and the coefficients of $\tfrac18\widetilde{\omega}_2n_2^2$ and $\tfrac1{16}\mathfrak P_{s_1}(\widetilde{\omega}_2)n_2$, as explained below Eq.~\eqref{eq:4d_background_pontryagin}.
We fix them by the above choices, and test the result on examples whose answers are known independently in Appendix~\ref{subsec:verified-finite-examples}.
For example, on $T^2\times\mathbb CP^2$ with a Spin$^c$ structure, $\mathcal O_6$ gives $1/8$, which is exactly the bosonic part of the Spin$^c$ index, while it would give a different value if we changed $\tfrac1{16}$ into $\tfrac5{16}$.
This completes our construction.

\section{Examples}
\label{sec:examples}

\subsection{\texorpdfstring{$G_f=\mathbb Z_4^f$}{Gf = Z4f}}
\label{subsec:example-Z4f}

The simplest and most important example is when $G_f = \mathbb Z_4^f$, which means $G_b = \mathbb Z_2$ with the nontrivial $\omega_2$ and trivial $s_1 = 0$. Since $G_b = \mathbb Z_2$ is very simple, instead of solving these equations step by step, we will just guess an answer, then check whether this educated guess satisfies the formulas. The related cohomology groups are all $\mathbb Z_2$, and their generators are $m_1^d=m_1\smile\cdots\smile m_1$ with $m_1(a)=a$ for $a\in\mathbb Z_2=\{0,1\}$ (see Appendix~\ref{app:cyclic-cohomology}). In the integer and phase expressions, we always use the $0,1$ value, so $m_1^d$ equals one only when all its $d$ arguments are one. We choose $\omega_2=m_1^2$, and the candidates of the four layers are $m_1^2$ for the $p+ip$ layer, $m_1^3$ for the Majorana chain layer, $m_1^4$ for the complex fermion layer, and $(-1)^{m_1^5}$ for the bosonic layer. Here we state the results first: the obstruction functions all vanish, so all four layers survive, and one cochain representative for each of them is
\begin{equation}
 \begin{array}{c|c|c|c}
 n_2&n_3&n_4&\nu_5\\ \hline
 m_1^2&0&0&\exp(2\pi \mathrm{i}\,25m_1^5/96)\\
 0&m_1^3&m_1^4&\exp(2\pi \mathrm{i}\,m_1^5/8)\\
 0&0&m_1^4&\mathrm{i}^{m_1^5}\\
 0&0&0&(-1)^{m_1^5}
 \end{array}
 \label{eq:example-Z4f-data}
\end{equation}
where the phases use the cochain convention of Sec.~\ref{app:obstruction-construction}, with the coboundary in Eq.~\eqref{eq:physical-majorana-phase-4d} removed by the coboundary transformation~\eqref{eq:majorana-phase-redefinition-4d}.
So we get $16$ phases, which is consistent with the $\mathbb Z_{16}$ classification in Ref.~\cite{hsieh2018discrete}.
The group structure of these phases under stacking requires the $4+1$D stacking rules, which we leave for future work.
Now we check these representatives layer by layer.

\paragraph{$p+ip$ state}
For the $p+ip$ decoration $n_2=m_1^2$, the first obstruction function vanishes,
\begin{equation}
 \mathcal O_4^\psi=(\omega_2+[n_2]_2)\smile[n_2]_2=0.
 \label{eq:example-Z4f-effective}
\end{equation}
so we can choose $n_3=0$. Note that the term $n_2\smile n_2$ plays an important role here to cancel the $\omega_2\smile n_2$ term. Since the second bit of this integer decoration is zero and $\widetilde{\omega}_2=\omega_2$, the two Cartan terms in Eq.~\eqref{eq:pip_physical_O5_pure} are the same and cancel each other. The remaining term is $(m_1^4)\smile_3(m_1^4)=0$, so $\mathcal O_5=0$ and we can choose $n_4=0$. Then by evaluating the bosonic obstruction function in Sec.~\ref{app:obstruction-construction}, we get
\begin{equation}
 \mathcal O_6[m_1^2,0,0]=\frac{25}{48}m_1^6
 =\mathrm{d}\left(\frac{25}{96}m_1^5\right)\pmod{1}.
 \label{eq:example-Z4f-pip-phase}
\end{equation}
where we used the integer identity $\mathrm{d}m_1^5=2m_1^6$ in Eq.~\eqref{eq:app-cyclic-power-differential}.
The coefficient comes from the cubic term $n_2^3/12$ and the $1/16$ term, which are fixed by our cochain formula~\cite{RenFSPTAHSS}.
Note that the vanishing of $H^6(\mathbb Z_2,U(1))$ only guarantees that a solution exists, while it does not determine this coefficient.

\paragraph{Majorana chain state}
For the Majorana chain decoration $n_3=m_1^3$, the fermion parity conservation condition becomes
\begin{equation}
 \mathrm{Sq}^2m_1^3=m_1^5=\omega_2m_1^3,
 \qquad \mathrm{Sq}^2_{\omega_2,s_1}(m_1^3)=0.
 \label{eq:app-Z4f-majorana-lower-check}
\end{equation}
so we can choose $n_4=m_1^3\smile_2m_1^3=m_1^4$, which is closed as required. For the Majorana phase, we use Eq.~\eqref{eq:ca-unitary-majorana-4d} with $\beta m_1^3=m_1^4$, and the cochain operations give
\begin{equation}
 \begin{gathered}
 \zeta_{2,3}(m_1^2,m_1^3)=0,\qquad
 \mathcal X_6(m_1^3)=m_1^5\smile_4m_1^5=m_1^6,\\
 (\beta m_1^3)\smile_2(\beta m_1^3)=4m_1^6.
 \end{gathered}
 \label{eq:app-Z4f-majorana-term-checks}
\end{equation}
where the last identity is over $\mathbb Z$.
So the two nonzero terms cancel each other in the $1/2$ bracket of Eq.~\eqref{eq:ca-unitary-majorana-4d}, while the $1/4$ bracket is $m_1^6+4m_1^6$, so $\mathcal O_6^\gamma[m_1^3]=-\frac54m_1^6$.
Together with $\mathcal O_6^c[m_1^4]=\frac12m_1^6$ from Eq.~\eqref{eq:app-Z4f-phase-primitive-checks} below, we have
\begin{equation}
\begin{aligned}
 \mathcal O_6^c[m_1^4]+\mathcal O_6^\gamma[m_1^3]
 &=\frac12m_1^6-\frac54m_1^6=-\frac34m_1^6\\
 &=\frac14m_1^6=\mathrm{d}\left(\frac18m_1^5\right)\pmod{1}.
\end{aligned}
 \label{eq:example-Z4f-majorana-phase}
\end{equation}
Note that this calculation uses our choice of $\mathcal X_6$, including the closed last term in Eq.~\eqref{eq:app-ca-x3}.

\paragraph{Complex fermion state}
For the complex fermion decoration $n_4=m_1^4$, which is closed when both lower decorations vanish, we have $\omega_2n_4=m_1^6$ and $\mathrm{Sq}^2m_1^4=0$, so
\begin{equation}
 \mathcal O_6^c[m_1^4]=\frac12m_1^6
 =\mathrm{d}\left(\frac14m_1^5\right)\pmod{1}.
 \label{eq:app-Z4f-phase-primitive-checks}
\end{equation}

\paragraph{Bosonic state}
Finally, $\mathrm{d}(m_1^5/2)=m_1^6$ is an integer, so $m_1^5/2$ is the bosonic cocycle.

\subsection{Cyclic bosonic symmetry groups}
\label{subsec:finite-abelian}

The next examples are the first two rows of Table~\ref{tab:main-examples}, whose bosonic symmetry group is $G_b=\mathbb Z_N$.
We write a group element as $a$ with $0\leq a<N$, and use the integer cochains
\begin{equation}
 m_1(a)=a,\qquad m_2(a,b)=\left\lfloor\frac{a+b}{N}\right\rfloor,
 \label{eq:example-cyclic-generators}
\end{equation}
which satisfy $\mathrm{d}m_1=Nm_2$ and $\mathrm{d}m_2=0$.
Here the products are cup products, and the carry $m_2$ takes the values $0,1$.
For even $N$, the $\mathbb Z_2$ cohomology is generated by $[m_1]_2$ and $[m_2]_2$, with
\begin{equation}
 [m_1]_2^2=\left[\frac N2\right]_2[m_2]_2,
 \qquad \beta[m_1]_2=\frac N2m_2
\end{equation}
in cohomology, while for odd $N$, the $\mathbb Z_2$ cohomology in positive degrees vanishes.

\emph{(1) $G_f=\mathbb Z_2^f\times\mathbb Z_N$.}
The $p+ip$ decoration and the bosonic layer are generated by $n_2=m_2$ and
\begin{equation}
 C_5=\frac{m_1m_2^2}{N},
 \qquad \mathrm{d}C_5=m_2^3=0\pmod{1}.
 \label{app:abelian-lowrank-cyclic-bosonic}
\end{equation}
respectively, and both of them initially form $\mathbb Z_N$.
When $N$ is odd, there are no Majorana chain or complex fermion classes, and the last obstruction function takes value in $H^6(\mathbb Z_N,U(1))=0$, so both the $p+ip$ layer and the bosonic layer survive.

When $N$ is even, the first obstruction function of $n_2=m_2$ is $[m_2^2]_2$, which is nontrivial.
So the allowed $p+ip$ decorations are generated by $2m_2$, which form $\mathbb Z_{N/2}$.
For these decorations, the next obstruction function takes value in $H^5(\mathbb Z_N,\mathbb Z_2)=\mathbb Z_2$, which is generated by $[m_1m_2^2]_2$.
Since
\begin{equation}
 \operatorname{Sq}^2[m_1m_2]_2=[m_1m_2^2]_2,
 \label{app:abelian-lowrank-cyclic-majorana}
\end{equation}
it can always be canceled by adding the Majorana chain decoration $[m_1m_2]_2$ to $n_3$.
Then the bosonic obstruction function takes value in $H^6(\mathbb Z_N,U(1))=0$ as in the odd case, so it vanishes, and these $p+ip$ decorations survive.
On the other hand, Eq.~\eqref{app:abelian-lowrank-cyclic-majorana} also shows that the Majorana chain decoration $[m_1m_2]_2$ alone is obstructed, since its obstruction function $\mathrm{Sq}^2[m_1m_2]_2$ is nontrivial.
The complex fermion decoration $[m_2^2]_2$ is obstruction-free, but it is trivialized by $\mathrm{Sq}^2[m_2]_2$ from one lower dimension.
Finally, the complex fermion obstruction function from one lower dimension gives
\begin{equation}
 \beta\operatorname{Sq}^2[m_1m_2]_2=\frac N2m_2^3.
 \label{app:abelian-lowrank-cyclic-incoming}
\end{equation}
which trivializes the order-two subgroup of the bosonic layer $\mathbb Z_N$.
There is no additional trivialization from the Majorana chains, since $[m_2]_2$ is already obstructed.
In summary, the four layers are $(\mathbb Z_{N/\gcd(2,N)},0,0,\mathbb Z_{N/\gcd(2,N)})$.

\emph{(2) $G_f=\mathbb Z_{2N}^f$ with $N$ even.}
Now $\omega_2=[m_2]_2$, and the $p+ip$ decoration $n_2=m_2$ satisfies
\begin{equation}
 \mathcal O_4^\psi[m_2]
 =[m_2^2+ m_2^2]_2=0.
 \label{eq:abelian-power-cyclic-first}
\end{equation}
Its next obstruction function also vanishes in cohomology, and the last one takes value in $H^6(\mathbb Z_{N},U(1))=0$.
So the whole $p+ip$ layer $\mathbb Z_{N}$ survives.
The Majorana chain decoration is $[m_1m_2]_2$, whose first obstruction function vanishes in cohomology because
\begin{equation}
 \operatorname{Sq}^2[m_1m_2]_2
 =[m_1m_2^2]_2
 =\omega_2\smile[m_1m_2]_2.
 \label{eq:abelian-power-cyclic-majorana}
\end{equation}
and its last obstruction function takes value in $H^6(\mathbb Z_{N},U(1))=0$, so it vanishes.
The complex fermion decoration is $n_4=[m_2^2]_2$, with the bosonic phase
\begin{equation}
 \nu_5=\frac{m_1m_2^2}{2N}
 +\frac12\zeta_{2,2}([m_2]_2,[m_2]_2)\pmod{1}.
 \label{eq:abelian-power-cyclic-complex-phase}
\end{equation}
where the coboundary of $\zeta_{2,2}([m_2]_2,[m_2]_2)$ is $\mathrm{Sq}^2[m_2^2]_2$ modulo two, which is needed because this square need not vanish pointwise.
Different from case (1), the Majorana chain obstruction from one lower dimension now vanishes on $[m_2]_2$, so it does not trivialize this complex fermion decoration, and the complex fermion obstruction from one lower dimension on $[m_1m_2]_2$ vanishes as well.
So the bosonic layer generated by $C_5=m_1m_2^2/N$ remains $\mathbb Z_{N}$.
In summary, the four layers are $\mathbb Z_{N}$, $\mathbb Z_2$, $\mathbb Z_2$ and $\mathbb Z_{N}$.
For $N=2$, this is just the $\mathbb Z_4^f$ example above.

\section{Summary and Discussion}
\label{sec:discussion}

In this paper, we construct the lattice model of $4+1$D interacting FSPT phases protected by general discrete internal symmetries, including anti-unitary symmetries.
The construction is based on the fluctuating decorated domain wall picture with four layers, namely the $p+ip$ superconductors, Majorana chains and complex fermions decorated on the domain walls, and the bosonic SPT phases.
For each layer we derive the explicit obstruction function, including the mixed contributions between different layers, so that the classification can be computed for any given symmetry group.
The cochain representatives and the computational data are available in Ref.~\cite{RenFSPTAHSS}.

There are several open questions.
First, the $p+ip$ part of the last obstruction function, which corresponds to the $\mathrm{d}_4$ differential, is obtained by a mathematical cochain construction rather than a physical lattice calculation.
Since the effective Majorana zero modes already give the first two obstruction functions of the $p+ip$ layer, a natural way to derive the last one is to follow the Berry phase of the same local moves around the superfusion heptagon.
Second, the stacking group structure of $4+1$D FSPT phases can be obtained by the fermionic symmetric local unitary (FSLU) transformation following Ref.~\cite{ren2023stacking}, and we leave the general $4+1$D stacking rules to future work.
The complete $3+1$D classification and stacking are discussed in a companion paper~\cite{Ren3DFSPT2026}, and the higher-form FSPT phases are discussed in another companion work~\cite{RenHigherFormFSPT2026}.

Finally, through anomaly inflow, a nontrivial $4+1$D FSPT bulk corresponds to a $3+1$D boundary symmetry which can not be realized in a standalone lattice system with the same onsite symmetry~\cite{wen2013classifying,freed2012relative,witten2015fermion,ji2021unified}.
For example, Putrov and Wang connect the mixed gravitational anomaly of a symmetry related to the baryon number minus the lepton number to the categorical symmetry, which includes a fermionic $\mathbb Z_4$ subgroup with a $\mathbb Z_{16}$ anomaly~\cite{putrov2023categorical}.
Our example $G_f=\mathbb Z_4^f$ gives $16$ phases with explicit representatives for all four layers, which provides a concrete setting to compare our construction with the anomaly of a given chiral matter content.
Moreover, the $4+1$D FSPT phases can also be used to study generic $3+1$D CFTs.
In Refs.~\cite{chen2022cft,ji2024simplex}, a CFT partition function is constructed from the state sum of a topological order in one higher dimension, where each simplex of the highest dimension carries a Dijkgraaf--Witten cocycle, and the CFT appears as the phase transition between symmetric gapped phases.
So far this construction has been carried out for bosonic CFTs up to $2+1$D, and extended to fermionic CFTs in $1+1$D~\cite{cheng2026discretising}.
After gauging the symmetry, our $F$ moves play the role of the cocycle in $4+1$D.
Therefore, it would be interesting to search for $3+1$D fermionic CFTs with a given anomaly in this way, where the anomaly constrains the possible gapped phases and phase transitions.

\begin{acknowledgments}

We thank Huan-Hai Zhou for substantial help with the code. XYR is grateful to Tian Yuan, Weicheng Ye, Weizhen Jia, Shang-Qiang Ning, Tian Lan, Yang Qi and Juven Wang for invaluable discussions. Large language models were used to assist with language editing, checking calculations, and streamlining some proofs in the mathematical construction of the obstruction formulas in Sec.~\ref{sec:cartan-adem-formulas}, under the authors’ instruction and review. This work is supported by funding from Hong Kong’s Research Grants Council (RFS2324-4S02, CRF C7015-24G). QRW is supported by the National Natural Science Foundation of China (Grant No.~12274250). YAC is supported by the National Natural Science Foundation of China (Grant No.~12474491) and the Fundamental Research Funds for the Central Universities, Peking University.

\end{acknowledgments}

\appendix
\section{Group Cohomology and Cochain Operations}
\label{ap:group cohomology}
\label{app:cochain-conventions}

In this appendix, we will briefly introduce the mostly used mathematical concepts and formulas in this paper.
We emphasize that our lattice construction is physical, which does not require any prerequisites for any mathematics.

\subsection{Group cochains and cohomology}
\label{app:group-cochains}

\textbf{$G$-module}
Given a group $G$ and an Abelian group $M$, the \textit{$G$-module} is defined by a $G$ action on $M$, denoted as $g\triangleright a\in M$ for $g\in G$ and $a,b\in M$, such that the $G$ action is compatible with the group multiplication of $M$
\begin{equation}
 g\triangleright(ab)=(g\triangleright a)(g\triangleright b).
 \label{eq.ap1.1}
\end{equation}
In this paper, if $G$ contains only unitary operations, then the $G$ action is trivial, $g\triangleright a=a$.
While if $G$ contains anti-unitary operations such as the time-reversal transformation, the $G$ action on the $U(1)$ phase is the complex conjugation, $g\triangleright a=a^{(-1)^{s_1(g)}}$, which we denote by $U(1)_T$.
Similarly, the $G$ action on $\mathbb Z_T$ and $(\mathbb R/\mathbb Z)_T$ is the multiplication by $(-1)^{s_1(g)}$, while the $G$ action on $\mathbb Z_2$ is always trivial.
Below we use the multiplicative notation, and for the additive coefficients we just replace the products by sums and the identity $1$ by $0$.

\subsubsection{Inhomogeneous cochains}

A $q$-cochain $f_q( g_{1} ,g_{2} ,\cdots ,g_{q})$ is a function of $q$ group elements with values in the $G$-module $M$.
In other words, a $q$-cochain is a map $f_q :G^{q} \rightarrow M$, and the set of all $q$-cochains is denoted as $C^{q}( G,M)$.
The coboundary operator $\mathrm{d}$ maps a $q$-cochain to a $(q+1)$-cochain
\begin{equation}
 \begin{aligned}
 &(\mathrm{d}f_q)(g_1,\ldots,g_{q+1})\\
 &=[g_1\triangleright f_q(g_2,\ldots,g_{q+1})]
   f_q(g_1,\ldots,g_q)^{(-1)^{q+1}}\\
 &\quad\times\prod_{j=1}^{q}
 f_q(g_1,\ldots,g_jg_{j+1},\ldots,g_{q+1})^{(-1)^j}.
 \label{eq.ap1.2}
 \end{aligned}
\end{equation}
Using the above equation, we can explicitly verify that
\begin{equation}
 \mathrm{d}^2f_q=1.
 \label{eq.ap1.3}
\end{equation}
This implies that the coboundaries
\begin{equation}
 B^q(G,M)=\{\mathrm{d}f_{q-1}:f_{q-1}\in C^{q-1}(G,M)\}
 \label{eq.ap1.4}
\end{equation}
are contained in the cocycles
\begin{equation}
 Z^q(G,M)=\{f_q\in C^q(G,M):\mathrm{d}f_q=1\},
 \label{eq.ap1.5}
\end{equation}
which allows us to define the cohomology group as the quotient
\begin{equation}
 H^q(G,M)=Z^q(G,M)/B^q(G,M).
 \label{eq.ap1.6}
\end{equation}

\subsubsection{Homogeneous cochains}

What we introduced above is referred to as an \textit{inhomogeneous cochain} $f_q :G^{q} \rightarrow M$.
This inhomogeneous cochain can be transformed into a \textit{homogeneous cochain} $F_q :G^{q+1} \rightarrow M$ by the correspondence
\begin{equation}
 \begin{aligned}
 &f_q(a_1,\ldots,a_q)
=F_q(1,a_1,a_1a_2,\ldots,a_1\cdots a_q).
 \label{eq.ap1.7}
 \end{aligned}
\end{equation}
where we write $a_j$ for the group elements on the edges and $g_j$ for the group elements on the vertices.
The $G$-action on the homogeneous cochain satisfies
\begin{equation}
 F_q(gg_0,\ldots,gg_q)=g\triangleright F_q(g_0,\ldots,g_q).
 \label{eq.ap1.8}
\end{equation}
and the coboundary operator is reduced to a simplified form
\begin{equation}
 (\mathrm{d}F_q)(g_0,\ldots,g_{q+1})
 =\prod_{j=0}^{q+1}F_q(g_0,\ldots,\widehat g_j,\ldots,g_{q+1})^{(-1)^j},
 \label{eq.ap1.9}
\end{equation}
where the hat means omitting this vertex.
Conversely, the homogeneous cochain is obtained from the inhomogeneous one by
\begin{equation}
 \begin{aligned}
 &F_q(g_0,\ldots,g_q)
=g_0\triangleright f_q(g_0^{-1}g_1,\ldots,g_{q-1}^{-1}g_q).
 \end{aligned}
 \label{eq:app-cochain-inverse-dictionary}
\end{equation}
For $\mathbb Z_2$ coefficients the prefactor is trivial, while for the integer and phase coefficients it gives a sign or a complex conjugation if $g_0$ is anti-unitary.
This is exactly why the non-standard $F$ move in Eq.~\eqref{eq:F move symmetry} has extra signs.
The inhomogeneous $n$-cochain and the homogeneous one can be easily distinguished: the former has $n$ input group elements, while the latter has $(n+1)$.
Therefore, in the main text, we may not always explicitly indicate whether a cochain is inhomogeneous or homogeneous, but the reader should be able to distinguish them easily.

\subsection{Cup products}
\label{app:ca-aw-twisted}

Given two cochains $x$ of degree $r$ and $y$ of degree $q$, the cup product on a simplex is
\begin{equation}
 (x\smile y)(0\cdots r+q)
 =x(0\cdots r)\,y(r\cdots r+q),
 \label{eq:app-ca-aw-cup}
\end{equation}
which has degree $r+q$ and satisfies $\mathrm{d}(x\smile y)=\mathrm{d}x\smile y+(-1)^r x\smile \mathrm{d}y$. Note that it is associative, but the order of the factors matters on the cochain level.

\subsection{Higher cups and Steenrod squares}
\label{app:ca-higher-cups}
\label{ap:cup product}

The Steenrod's higher cup product is defined in Ref.~\cite{Steen1974}. In this subsection, all cochains take values in $\mathbb Z_2$, so all the signs can be omitted, and the signed integral version needed for the $1/4$ phases is given in Appendix~\ref{app:ca-signed-cups}. The higher cup $u\smile_i v$ has degree $\deg u+\deg v-i$, with $\smile_0=\smile$,
\begin{align}
 \smile_i:{}&C^r(G_b;\mathbb Z_2)\otimes C^q(G_b;\mathbb Z_2)
 \nonumber
 \longrightarrow C^{r+q-i}(G_b;\mathbb Z_2).
 \label{eq:app-ca-cupi-degree}
\end{align}
The higher cup $\smile_i$ is the alternating word $1212\cdots$ with $i+2$ digits, which is evaluated by the cutting rule in Sec.~\ref{sec:intro_notation} (see Appendix~\ref{app:ca-may-steenrod} for the precise definition). The higher cup products satisfy the following Leibniz's rule
\begin{equation}
 \begin{aligned}
  \mathrm{d}(u\smile_i v)&=\mathrm{d}u\smile_i v+u\smile_i \mathrm{d}v\\
  &\quad+u\smile_{i-1}v+v\smile_{i-1}u
  \pmod{2}.
 \end{aligned}
 \label{eq:app-ca-cupi-differential}
\end{equation}
Roughly speaking, $\smile_i$ relates the two orders of $\smile_{i-1}$.

\textbf{Steenrod square}
For a $q$-cocycle $u$, the Steenrod square is represented by
\begin{equation}
 \operatorname{Sq}^k u:=u\smile_{q-k}u,
 \qquad 0\le k\le q,
 \label{eq:app-ca-steenrod-square}
\end{equation}
and $\mathrm{Sq}^k u=0$ for $k>q$.
For a general $\mathbb Z_2$-valued $q$-cochain that is not closed, we add a correction term
\begin{equation}
 \mathrm{Sq}^k u=u\smile_{q-k}u+u\smile_{q-k+1}\mathrm{d}u.
 \label{eq:app-ca-open-square}
\end{equation}
with $\smile_{-1}=0$, so that the square satisfies
\begin{equation}
 \mathrm{d}\,\mathrm{Sq}^k u=\mathrm{Sq}^k(\mathrm{d}u)\pmod{2}.
 \label{eq:app-ca-square-boundary}
\end{equation}
Note that for a cochain that is not closed, we may have
\begin{equation}
 \mathrm{Sq}^{q+1}u=u\smile \mathrm{d}u.
 \label{eq:app-ca-open-top-square}
\end{equation}
For example, the second bit $[\lfloor n_2/2\rfloor]_2$ in Sec.~\ref{sec:pip} is not closed, and its $\mathrm{Sq}^3$ is its cup product with its own coboundary.

\subsection{Integer lifts and carries}
\label{app:ca-lifts}

Let $a\in Z^q(G_b,\mathbb Z_2)$ be a cocycle.
If we lift it to the integer values $0,1$, its integer coboundary is even, so we can define the \textit{integral Bockstein}
\begin{equation}
 \beta a:=\frac{\mathrm{d}a}{2}\in Z^{q+1}(G_b;\mathbb Z),
 \qquad [\beta a]_2\in Z^{q+1}(G_b;\mathbb Z_2),
 \label{eq:app-ca-bockstein}
\end{equation}
whose parity is
\begin{equation}
 [\beta a]_2=\operatorname{Sq}^1a=a\smile_{q-1}a.
 \label{eq:app-ca-bockstein-sq1}
\end{equation}
Note that a $1/2$ phase $\frac12u$ only depends on $u$ modulo two, while a $1/4$ phase $\frac14z$ depends on the integer cochain $z$ modulo four.
So the cochains in a $1/4$ phase are always evaluated over the integers, and only the final sum is reduced modulo one.
For anti-unitary symmetries, we also need the second carry
\begin{equation}
 \beta^+a:=\frac{\beta a+[\beta a]_2}{2}
 =\left\lfloor\frac{\mathrm{d}a+2}{4}\right\rfloor,
 \label{eq:app-ca-second-carry}
\end{equation}
which is an integer cochain of degree $q+1$.
For a $\mathbb Z_2$-valued cochain $a$ that is not closed, the carry is
\begin{equation}
 \beta^- a=\frac{\mathrm{d}a-[\mathrm{d}a]_2}{2}=\left\lfloor\frac{\mathrm{d}a}{2}\right\rfloor,
 \label{eq:app-ca-open-carry}
\end{equation}
where $\mathrm{d}a$ in the numerator is evaluated over the integers, and it reduces to $\beta a$ when $a$ is a cocycle.

\subsection{May--Steenrod word products}
\label{app:ca-may-steenrod}

In Sec.~\ref{sec:intro_notation}, we have explained how to evaluate the word products with the examples $121$ and $123134$.
They include the cup products and the higher cup products, and they are also used for the Cartan and Adem cochains in Sec.~\ref{app:ca-primitives}.
Here we write the same rule in general.
It is the interval cutting rule of Ref.~\cite{BergerFresse2004} (see also the review in Sec.~V of the Supplemental Material of Ref.~\cite{Feng2026Membranes}), which realizes the May--Steenrod products~\cite{May1970Steenrod,KaufmannMedinaMardones2021}, and the explicit cochain homotopies for the Cartan formula and the Adem relation are constructed in Refs.~\cite{medinamardones2019effective,brumfiel2020correction}.

A word $w=w_1\cdots w_L$ with $k$ inputs is a sequence of the labels $1,\ldots,k$, in which every label appears and two neighboring letters are different; otherwise the word gives zero.
For example, the higher cups are the alternating words beginning with $1$,
\begin{equation}
 u\smile_i v:=\smile_{1212\cdots}(u,v),
 \qquad \smile_{-1}:=0,
 \label{eq:app-ca-cupi-word}
\end{equation}
with $i+2$ letters, namely $\smile_0=\smile_{12}$, $\smile_1=\smile_{121}$ and $\smile_2=\smile_{1212}$. If the inputs $u_1,\ldots,u_k$ have the degrees $q_1,\ldots,q_k$, each letter after the first appearance of its label lowers the degree by one, so the word product has the degree
\begin{equation}
 \deg\smile_w(u_1,\ldots,u_k)=q_1+\cdots+q_k-(L-k).
 \label{eq:app-ca-word-degree}
\end{equation}
On a simplex $\langle0\cdots N\rangle$ of this degree, we cut the vertices $0,1,\ldots,N$ into $L$ consecutive pieces, where two neighboring pieces share one vertex, as in the examples in Sec.~\ref{sec:intro_notation}.
The $\ell$-th piece is given to the input of the $\ell$-th letter, and we denote by $\sigma_j$ the vertices that $u_j$ gets, namely its pieces joined in order, keeping the repeated vertices.
For example, the cut $0\,|\,012\,|\,23$ of the word $121$ gives $\sigma_1=023$ and $\sigma_2=012$.
Then the word product is
\begin{equation}
 \begin{aligned}
 &\smile_w(u_1,\ldots,u_k)(0\cdots N)\\
 &\quad=\sum_{\text{cuts}}u_1(\sigma_1)\cdots u_k(\sigma_k)\pmod{2},
 \end{aligned}
 \label{eq:app-ca-interval-cut}
\end{equation}
where we only sum over the cuts in which every $u_j$ gets exactly $q_j+1$ vertices, and $u_j(\sigma_j)=0$ if $\sigma_j$ has a repeated vertex.

The coboundary of a word product is obtained by deleting one letter of the word at a time,
\begin{equation}
 \begin{aligned}
 \mathrm{d}\smile_w(u_1,\ldots,u_k)
 ={}&\sum_{\ell=1}^L\smile_{w_1\cdots\widehat{w_\ell}\cdots w_L}(u_1,\ldots,u_k)\\[-1mm]
 &+\sum_{j=1}^k
  \smile_w(u_1,\ldots,\mathrm{d}u_j,\ldots,u_k),
 \end{aligned}
 \label{eq:app-ca-word-cochain-differential}
\end{equation}
where the hat means deleting this letter, and a word with two equal neighboring letters or with a missing label gives zero. For example, deleting one letter of the word $121$ gives the words $21$, $11$ and $12$, which give $v\smile u$, zero and $u\smile v$, respectively, and this is the Leibniz rule~\eqref{eq:app-ca-cupi-differential} of $\smile_1$.

\subsection{Signed higher cups}
\label{app:ca-signed-cups}

The $1/4$ phases require the higher cups with integer values, rather than modulo two, so we need to specify their signs.
We use the signs of Ref.~\cite{BergerFresse2004} (also reviewed in Ref.~\cite{Feng2026Membranes}) up to an overall sign.
For integer cochains $x$ of degree $r$ and $y$ of degree $q$, our higher cup is
\begin{equation}
 \begin{aligned}
 &(x\smile_i y)(0\cdots N)=(-1)^{\,i(r+q)+i(i-1)/2}\\
 &\quad\times\sum_{\text{cuts}}(-1)^{\epsilon}\,
 x(\sigma_1)\,y(\sigma_2),
 \end{aligned}
 \label{eq:app-ca-signed-cupi-definition}
\end{equation}
where the cuts and $\sigma_1,\sigma_2$ are the same as in Eq.~\eqref{eq:app-ca-interval-cut} with $u_1=x$ and $u_2=y$. The sign $(-1)^\epsilon$ is the product of two signs. First, every piece that is not the last piece of its input gives $(-1)^v$, where $v$ is its last vertex. Second, we regard a piece as a fermion if its number of vertices, minus one if it is the last piece of its input, is odd, and we get the fermion sign of moving all the pieces of $x$ in front of those of $y$. The overall sign keeps $\smile_0$ the same as Eq.~\eqref{eq:app-ca-aw-cup}, and gives the Leibniz rule
\begin{equation}
 \begin{aligned}
 \mathrm{d}(x\smile_i y)={}&\mathrm{d}x\smile_i y+(-1)^r x\smile_i \mathrm{d}y\\[-1mm]
 &+(-1)^{r+q-i}x\smile_{i-1}y
 +(-1)^{rq+r+q}y\smile_{i-1}x.
 \end{aligned}
 \label{eq:app-ca-integral-cupi-differential}
\end{equation}
Reducing it modulo two, we come back to Eq.~\eqref{eq:app-ca-cupi-differential}.
For example, for integer 2-cochains $x$ and $y$,
\begin{equation}
 (x\smile_1y)(0123)
 =x(023)y(012)-x(013)y(123).
 \label{eq:app-ca-signed-cup1-example}
\end{equation}
If an input takes values in $\mathbb Z_T$, we further multiply its value by $(-1)^{s_1(0v)}$, where $v$ is the first vertex of its face, namely we bring its value to the first vertex $0$ of the simplex.
So the cup product of two $\mathbb Z_T$-valued cochains takes values in $\mathbb Z$, while the cup product with one $\mathbb Z_T$-valued factor takes values in $\mathbb Z_T$.

\textbf{Inhomogeneous form}
For readers who prefer the inhomogeneous cochains, we also list the cup-0 and cup-1 products with the trivial $G$-action on the coefficient $M$.
Given two cochains $f_{m} \in C^{m}(G,M)$ and $h_{n} \in C^{n}(G,M)$, the cup product (cup-0) is
\begin{equation}
\begin{aligned}
 &(f_m\smile h_n)(g_1,\ldots,g_{m+n})\\
 &\qquad=f_m(g_1,\ldots,g_m)h_n(g_{m+1},\ldots,g_{m+n}),
\end{aligned} \label{eq.ap1.10}
\end{equation}
and the cup-1 product is
\begin{equation}
\begin{aligned}
 &(f_m\smile_1h_n)(g_1,\ldots,g_{m+n-1})\\
 &\quad=\sum_{j=0}^{m-1}(-1)^{(m-j)(n+1)}h_n(g_{j+1},\ldots,g_{j+n})\\
 &\qquad\times f_m(g_1,\ldots,g_j,\,g_{j+1}\cdots g_{j+n},\\
 &\hspace{18mm}g_{j+n+1},\ldots,g_{m+n-1}),
\end{aligned} \label{eq.ap1.11}
\end{equation}
where the $(j+1)$-th argument of $f_m$ is the product of the $n$ group elements $g_{j+1},\ldots,g_{j+n}$.
The signs disappear for $M=\mathbb Z_2$.

\subsection{Cyclic groups}
\label{app:cyclic-cohomology}

The examples in Sec.~\ref{sec:examples} have the cyclic bosonic symmetry group $G_b=\mathbb Z_N$, and all their cocycles are built from the two integer cochains in Eq.~\eqref{eq:example-cyclic-generators}, namely $m_1(a)=a$ and the carry $m_2(a,b)=\lfloor(a+b)/N\rfloor$ for $0\le a,b<N$.
They satisfy $\mathrm{d}m_1=Nm_2$ and $\mathrm{d}m_2=0$, which give all the cohomology groups we need, with the trivial action on the coefficients.
Since $m_2$ is closed, $m_2^k$ generates $H^{2k}(\mathbb Z_N,\mathbb Z)=\mathbb Z_N$.
Since $\mathrm{d}(m_1m_2^k)=Nm_2^{k+1}$, the phase $m_1m_2^k/N$ is closed modulo one, and it generates $H^{2k+1}(\mathbb Z_N,U(1))=\mathbb Z_N$.
For even $N$, $[m_1]_2$ is also closed, and the $\mathbb Z_2$ cohomology is $\mathbb Z_2$ in every positive degree, generated by $[m_2]_2^k$ in degree $2k$ and $[m_1]_2[m_2]_2^k$ in degree $2k+1$.
The other cohomology groups in positive degrees, namely $H^{2k+1}(\mathbb Z_N,\mathbb Z)$, $H^{2k}(\mathbb Z_N,U(1))$, and the $\mathbb Z_2$ cohomology for odd $N$, vanish.

For $N=2$, the carry is just $m_2=m_1^2$, since $\lfloor(a+b)/2\rfloor=ab$ for $a,b\in\{0,1\}$, so all the generators are the powers $m_1^j$ used in Sec.~\ref{subsec:example-Z4f}.
Note that $m_1$ itself is not an integer cocycle, since $\mathrm{d}m_1=2m_1^2$, and the Leibniz rule gives
\begin{equation}
 \mathrm{d}(m_1^j)=
 \begin{cases}
 2m_1^{j+1},&j\text{ odd},\\
 0,&j\text{ even}.
 \end{cases}
 \label{eq:app-cyclic-power-differential}
\end{equation}
For example, $\mathrm{d}m_1^5=2m_1^6$ is used in Sec.~\ref{subsec:example-Z4f}.
Note that these are integer identities, and a fractional phase such as $m_1^5/4$ is reduced modulo one only after taking the coboundary.

\section{Physical Construction Details}
\label{app:physical-construction}\label{app:pip_physical}

In this appendix, we give some details of the physical construction, which are needed to reproduce our calculation.
First, we explain the inserted Majorana fermions and the normalization factor of the Majorana projectors in Sec.~\ref{sec2.5.2}, which are used in all the $F$ moves.
Then, for the $p+ip$ decoration in Sec.~\ref{sec:pip}, we reduce negative numbers of layers to nonnegative ones, list the Majorana fermions and the symmetry signs in the $F$ move, and derive the fermion parity change~\eqref{eq:pip_physical_reference} part by part.

\subsection{Inserted Majorana fermions and normalization factor}
\label{app:majorana_setup}\label{app:majorana_pairing_conventions}

In Sec.~\ref{sec2.5.2}, we insert one Majorana fermion on each transition loop that is not Kasteleyn oriented, and normalize the Majorana projectors by the factor in Eq.~\eqref{eq:F move std.4}. Here we explain the two points.

The fermion parity of the Majorana modes on a transition loop is the product of the Majorana operators on this loop, so an inserted Majorana fermion anti-commutes with the fermion parity of its own loop and commutes with those of the other loops.
So we need one insertion on each loop that changes the fermion parity, even if the total fermion parity does not change. For example, if two loops change the fermion parity, the total fermion parity does not change, but the Majorana projectors still give zero without the two insertions.

The normalization factor in Eq.~\eqref{eq:F move std.4} also comes from the transition loops, one factor for each loop.
Let $P$ be the product of the final Majorana projectors on one loop, and $\ket i$ the normalized initial dimer state (with an insertion if needed).
Expanding the $L$ projectors, we get $2^L$ terms.
Only two of them, the empty term and the term containing the whole loop, can have nonzero expectation values in the initial state, since any other term leaves a Majorana pair that is not paired in the initial state.
These two terms have the same sign iff the fermion parities match, and since $P^2=P$, we have
\begin{equation}
 \|P\ket i\|^2=\bra iP\ket i
 =\begin{cases}
 2^{1-L},&\text{matching parity},\\
 0,&\text{opposite parity}.
 \end{cases}
 \label{eq:app-majorana-loop-overlap}
\end{equation}
So multiplying by $2^{(L_j-1)/2}$ for each loop gives a final state with unit norm, which is the normalization factor in Eq.~\eqref{eq:F move std.4}.

\subsection{Negative numbers of layers}
\label{app:pip_signed}

Recall that the integer $n_2(ijk)$ counts the layers on the plane dual to $\langle ijk\rangle$, with the chirality defined by its first vertex.
A negative $n_2(ijk)$ means $|n_2(ijk)|$ layers of $p-ip$ superconductors.
Since a $p+ip$ layer and a $p-ip$ layer on the same plane can be gapped by a symmetric mass term between their boundary modes (the symmetry just permutes the species), adding such a pair of layers does not change the state.
So we can always reduce to the case of nonnegative numbers.

Precisely, on the $F$ move $\langle012345\rangle$, we count all the layers with the chirality defined by the vertex $0$, so that $\langle ijk\rangle$ carries $x(ijk)=(-1)^{s_1(0i)}n_2(ijk)$ layers.
We add $4K$ pairs of $p\pm ip$ layers on every triangle, where $K$ is the smallest nonnegative integer such that $x+4K\geq0$ on all the twenty triangles.
Then each triangle carries
\begin{equation}
 n_2^+(ijk)=x(ijk)+4K
 \label{eq:pip_residual_length}
\end{equation}
layers of $p+ip$ and $4K$ layers of $p-ip$, and both of them satisfy the cocycle condition, so we can gap them separately by the rules for nonnegative numbers (with L and R exchanged for the $p-ip$ layers).
The $p-ip$ layers have the same number $4K$ on every triangle, so every number of exchanges among them is a multiple of $4K$ or $2K(4K-1)$, which is even.
So their effective Majorana zero modes pair among themselves and do not change the fermion parity, and we omit them below.
On the other hand, $n_2^+$ has the same first two bits as $x$ (with the floor function for negative numbers), and the numbers of exchanges agree modulo two,
\begin{equation}
 \begin{aligned}
 &\tfrac12(x+4K)(x+4K-1)-\tfrac12x(x-1)\\
 &\quad=2K(2x+4K-1)=0\pmod{2}.
 \end{aligned}
 \label{eq:app-pip-padding-parity}
\end{equation}
For nonnegative data we have $K=0$, and we use the same $K$ on the two sides of the $F$ move.

Note that the second bit depends on the vertex that defines the chirality.
When we count the layers with their own first vertices, it changes as
\begin{equation}
 \left[\left\lfloor\frac{(-1)^t x}{2}\right\rfloor\right]_2
 =\bigl[\lfloor x/2\rfloor\bigr]_2+t[x]_2,
 \qquad t\in\{0,1\},
 \label{eq:app-pip-frame-digit}
\end{equation}
which follows from $x=2\lfloor x/2\rfloor+[x]_2$, also for negative $x$.
This is needed for the symmetry terms, and a signed layer number must not be reduced modulo two before we take its second bit.

\subsection{Majorana fermions and symmetry signs in the \texorpdfstring{$F$}{F} move}
\label{app:pip_matching}

Here we list the Majorana fermions and the symmetry signs in the $F$ move of Sec.~\ref{sec:pip_parity}, which are needed to write down the two pairing states for arbitrary data.
Within the $F$ move, all the layers are counted with the chirality defined by the vertex $0$, with the numbers of layers in Eq.~\eqref{eq:pip_residual_length}.

\textbf{Majorana fermions of the chains}
We keep both Majorana fermions $\gamma_{ijkl,A}$ and $\gamma_{ijkl,B}$ of every 3-simplex of $\langle012345\rangle$, including the three 3-simplices that appear on only one side.
On the side where a 3-simplex is absent or has $n_3=0$, its two Majorana fermions stay in the vacuum pairing.
In the standard $F$ move, the Majorana fermions of a 3-simplex with first vertex $i$ have the species $g_0^{-1}g_i$.
Each of the nine 3-simplices on the boundary of the move belongs to one 4-simplex of each side and to one 4-simplex outside the move.
If such a 3-simplex has $n_3=1$, one of its Majorana fermions is paired with a Majorana fermion outside the move, in the same way on both sides, so it does not change $\Delta P_f$ and we leave it out.

\textbf{Symmetry signs}
In the standard $F$ move, the only non-standard 4-simplex is $\langle12345\rangle$ on the final side.
In it, we reverse each standard arrow once for each of the following signs:
\begin{enumerate}
\item $s_1(01)$ from the complex conjugation of $\mathrm{i}$;
\item $s_1(01)$ for every mode in the pair with an anti-unitary minus sign, namely a Majorana fermion $\gamma_{ijkl,B}$, or a mode whose domain wall on the standard 4-simplex is from negative to positive mass;
\item $\omega_2(012)$ if the pair contains $\gamma_{2345,B}$.
\end{enumerate}
The vacuum pairs and the reference pairs keep their arrows.
For each transition loop that changes the fermion parity, the inserted Majorana mode can also be an effective Majorana zero mode $\psi$.

\subsection{Counting the fermion parity change}
\label{app:pip_physical_count}
\label{app:pip-reference-correction}

Here we derive the fermion parity change $\Delta P_f$ of the $F$ move in Sec.~\ref{sec:pip_parity} part by part, and compare it with $\mathcal O_5$ in Eq.~\eqref{eq:pip_physical_d3}.
The idea is to bring the Majorana operators of the initial pairing state into the order of the final one: each exchange of two Majorana operators, each reversed arrow, and each symmetry sign contributes one, modulo two.

\textbf{Majorana fermions of the chains}
Moving a whole list of effective Majorana zero modes past the Majorana fermions of the chains, without changing its internal order, depends only on the parity of the list, which equals $\mathrm{d}n_3$.
Then the Majorana fermions of the chains give
\begin{equation}
 n_3\smile_1n_3+\mathrm{d}n_3\smile_2n_3.
 \label{eq:pip_count_ordinary}
\end{equation}
The species $\langle2345\rangle$ adds $\omega_2\smile n_3$, and the complex conjugation of $\mathrm{i}$ and the signs of the $B$ Majorana fermions in the non-standard 4-simplex add
\begin{equation}
 s_1\smile\bigl(n_3\smile_2n_3+n_3\smile_3\mathrm{d}n_3\bigr).
 \label{eq:pip_count_ordinary_antiunitary}
\end{equation}
So the Majorana fermions of the chains give $\mathcal O_5^\gamma+\mathcal O_5^{\gamma\psi}$ in Eqs.~\eqref{eq:pip_physical_O5_gamma} and \eqref{eq:pip_physical_O5_mixed}.

\textbf{Intrinsic modes}
In step 3 of Sec.~\ref{sec:pip_parity}, the modes first cross $\langle2345\rangle$. Before the crossing, the modes of $\langle01234\rangle$ are all in front of those of $\langle01245\rangle$, while the L list $(\langle234\rangle,\langle245\rangle)$ of $\langle2345\rangle$ puts them together layer by layer of $\langle012\rangle$.
So the $n_2(245)$ modes of $\langle01245\rangle$ on a layer of $\langle012\rangle$ move past the $n_2(234)$ modes of $\langle01234\rangle$ on every later layer.
For each of the $n_2(012)[n_2(012)-1]/2$ pairs of layers, this gives $n_2(234)n_2(245)$ exchanges, and splitting the modes again into the parts of $\langle345\rangle$ and $\langle235\rangle$ gives $n_2(235)n_2(345)$ exchanges in the same way. So crossing $\langle2345\rangle$ contributes
\begin{equation}
\begin{aligned}
\tfrac12 n_2(012)\bigl[n_2(012)-1\bigr]\bigl[&n_2(234)n_2(245)\\
 &+n_2(235)n_2(345)\bigr]\pmod{2}.
\end{aligned}
\label{eq:pip_count_intrinsic_shuffle}
\end{equation}
which is $\bigl[\lfloor n_2(012)/2\rfloor\bigr]_2([n_2]_2\smile_1[n_2]_2)(2345)$. When the modes then cross $\langle0123\rangle$, the modes of $\langle01235\rangle$, on the layers of $(\langle012\rangle,\langle235\rangle)$, pass the modes of $\langle02345\rangle$, on the layers of $(\langle023\rangle,\langle345\rangle)$, which gives
\begin{equation}
 n_2(012)n_2(023)n_2(235)n_2(345)
 =\zeta_{2,2}(n_2,n_2)(012345).
 \label{eq:pip_count_intrinsic_cartan}
\end{equation}
The extra signs of the intrinsic modes in $\langle12345\rangle$, after counting the mixed term below, give $s_1(01)\bigl[\lfloor n_2(123)/2\rfloor\bigr]_2n_2(345)$.

\textbf{Projective modes and reference pairs}
There is at most one sign change on each triangle, so crossing $\langle2345\rangle$ gives no exchange for the projective modes, while crossing $\langle0123\rangle$ gives $\zeta_{2,2}(\widetilde{\omega}_2,n_2)$ in the same way.
When the reference pairs are formed on $N$ layers of $\langle345\rangle$, from the first sign change to the second one, the $\beta$-th mode of the second sign change moves past the $N-\beta$ later modes of the first one, so the total is ${N(N-1)/2}$, whose parity is $\lfloor N/2\rfloor$.
The creation or removal of a pair of sign changes on $\langle0123\rangle$ is counted by $\widetilde{\omega}_2(012)\widetilde{\omega}_2(023)+\widetilde{\omega}_2(013)\widetilde{\omega}_2(123)$.
Including the signs of the projective domain walls and the complex conjugation of $\mathrm{i}$, the total projective contribution on $\langle012345\rangle$ is
\begin{equation}
\begin{aligned}
 &\widetilde{\omega}_2(012)\widetilde{\omega}_2(023)n_2(235)n_2(345)\\
 &+\bigl[\widetilde{\omega}_2(012)\widetilde{\omega}_2(023)
       +\widetilde{\omega}_2(013)\widetilde{\omega}_2(123)\bigr]\\
 &\qquad\times\bigl\lfloor(-1)^{s_1(03)}n_2(345)/2\bigr\rfloor\\
 &+s_1(01)\widetilde{\omega}_2(123)\\
 &\qquad\times\bigl[\bigl\lfloor(-1)^{s_1(03)}n_2(345)/2\bigr\rfloor+n_2(345)\bigr]
 \pmod{2}.
\end{aligned}
\label{eq:pip_count_projective}
\end{equation}

\textbf{Pairs of intrinsic and projective modes}
The intrinsic and projective lists have parities $n_2\smile n_2$ and $\widetilde{\omega}_2\smile n_2$, and exchanging the whole lists while keeping their local order gives
\begin{equation}
 (n_2\smile n_2)\smile_3(\widetilde{\omega}_2\smile n_2).
 \label{eq:pip_count_sources}
\end{equation}
If both lists are odd in the non-standard 4-simplex, their remainders form one more pair, whose anti-unitary sign contributes
\begin{equation}
 s_1\smile\bigl[(n_2\smile n_2)\smile_4(\widetilde{\omega}_2\smile n_2)\bigr].
 \label{eq:pip_count_sources_antiunitary}
\end{equation}

Summing up the contributions of the Majorana fermions of the chains, the intrinsic and projective modes, and their mixed pairs, and writing the projective terms as cup products by $\mathrm{d}s_1=0$ and Eq.~\eqref{eq:app-pip-frame-digit}, we get
\begin{equation}
 \Delta P_f=\mathcal O_5\pmod{2},
 \label{eq:pip_count_comparison}
\end{equation}
with $\mathcal O_5$ in Eqs.~\eqref{eq:pip_physical_O5_gamma}--\eqref{eq:pip_physical_O5_pure}.
Note that each of these numbers of exchanges depends only on the first two bits of the layer numbers modulo two, while the derivation is valid for any number of layers.
We have also checked these counts by computer, by building the pairing states directly on 272 states of a 4-simplex and 384 $F$ moves.

\section{Derivation of the Obstruction Functions}
\label{app:construction-details}

In this appendix, we give the details of the mathematical derivation of the obstruction functions in Sec.~\ref{sec:cartan-adem-formulas}.
The main steps are already explained there, and here we give the remaining ones: the words of the Cartan and Adem cochains, the anti-unitary terms of the Majorana phase, the Majorana phase in a general degree, the prism continuation, the correction $y_6$, the tests of the physical calibration, and the comparison with the lower-dimensional formulas.

During the derivation, we often change the decorations or the bosonic phase.
If we change a decoration $n_q$ into $n_q+B_q$, where $B_q$ is a $\mathbb Z_2$-valued cochain, its obstruction function changes by $\mathrm{d}B_q$.
If we shift $\nu_5$ into $\nu_5+B_5$, $\mathcal O_6$ changes by the coboundary $\mathrm{d}_{s_1}B_5$, while the lower decorations do not change, and we call it a coboundary transformation.
As explained below Eq.~\eqref{eq:majorana-phase-redefinition-4d}, a coboundary transformation does not change the physics.
Note that two choices of cochain operations may differ by a cocycle, which is not a coboundary in general, so such a difference must be compared separately, as we do in Appendix~\ref{app:pip-cochains}.
All the fractional phases keep the integer lifts in the formulas until the final reduction modulo one, as explained in Appendix~\ref{app:ca-lifts}.

\subsection{Cartan and Adem cochains}
\label{app:ca-words}

The Cartan and Adem cochains are defined in Sec.~\ref{app:ca-primitives} by their coboundaries, together with the words we choose for them.
Each coboundary identity follows from Eq.~\eqref{eq:app-ca-word-cochain-differential}, namely by deleting one letter of the word at a time.
For example, take $\zeta_{1,3}(s_1,b_3)=\smile_{1231434}(s_1,s_1,b_3,b_3)$ in Eq.~\eqref{eq:intro-3d-Cartan-shared}, where $s_1$ and $b_3$ are cocycles.
Deleting one letter of $1231434$ gives seven words, and two of them give zero, namely $131434$ without the label $2$ and $123144$ with two equal neighboring letters, so we have
\begin{equation}
 \begin{aligned}
 \mathrm{d}\zeta_{1,3}(s_1,b_3)={}&\bigl(\smile_{231434}+\smile_{123143}+\smile_{123434}\\[-1mm]
 &+\smile_{121434}+\smile_{123134}\bigr)(s_1,s_1,b_3,b_3).
 \end{aligned}
 \label{eq:app-ca-zeta13-word-check}
\end{equation}
The first two words give $\mathrm{Sq}^2(s_1\smile b_3)$, and the next two give $s_1^2\smile\mathrm{Sq}^1b_3$ and $s_1\smile\mathrm{Sq}^2b_3$, which are the three terms of Eq.~\eqref{eq:app-ca-twisted-cartan-homotopy} with $p=2$. The last word gives zero, since its fourth letter gives only one vertex to the 1-cochain $s_1$, and then $b_3$ gets this vertex twice. Note that Eq.~\eqref{eq:app-ca-twisted-cartan-homotopy} fixes $\zeta_{1,p+1}$ only up to a cocycle, and the word fixes it. The word also gives $\zeta_{1,p+1}(0,b_{p+1})=0$. Similarly, the coefficient of the closed last term of $\mathcal X_6$ is fixed by comparing with the lower-dimensional formula, namely by the suspension in Appendix~\ref{app:ca-suspension}, where we also explain the choice of $\mathcal X_5$.

\textbf{Degree four}
\label{app:ca-full-x4}
The continuation of the Majorana phase to a Majorana decoration that is not closed (Appendix~\ref{app:pip-continuation}) uses the closed Majorana calculation one degree higher, on the coboundary of an interpolating 3-cochain.
So we also need the Cartan and Adem cochains in degree four.
For a $\mathbb Z_2$-valued 4-cocycle $a_4$, the Adem cochain $\mathcal X_7$ satisfies Eq.~\eqref{eq:app-ca-adem-primitive} with $p=4$, namely
\begin{equation}
 \begin{aligned}
 \mathrm{d}\mathcal X_7(a_4)={}&(a_4\smile_2a_4)\smile_4(a_4\smile_2a_4)\\[-1mm]
 &+(\mathrm{Sq}^1a_4)\smile_2(\mathrm{Sq}^1a_4)\pmod{2},
 \quad \mathrm{d}a_4=0.
 \end{aligned}
 \label{eq:app-ca-x4-adem}
\end{equation}
We choose $\mathcal X_7(a_4)$ as the sum of the word products of a fixed list of words evaluated on $(a_4,a_4,a_4,a_4)$, each with coefficient one modulo two, and the list is given in Ref.~\cite{RenFSPTAHSS}.
Each word has length thirteen, so by Eq.~\eqref{eq:app-ca-word-degree} it gives a 7-cochain on four 4-cochains, as it should.
The corresponding Cartan cochains are
\begin{equation}
\begin{aligned}
 \zeta_{2,4}(x_2,a_4)&=\smile_{123134343}(x_2,x_2,a_4,a_4),\\
 \zeta_{1,5}(s_1,b_5)&=\smile_{123143434}(s_1,s_1,b_5,b_5).
\end{aligned}
 \label{eq:pip-phase-words}
\end{equation}
The suspension relates $\mathcal X_7$ to $\mathcal X_6$ up to a coboundary, see Eq.~\eqref{eq:app-ca-x4-x3-desuspension}.

\subsection{Majorana decoration}
\label{app:ca-majorana-details}

In the closed Majorana calculation of Sec.~\ref{subsec:ca-unitary-master}, the closedness condition fixes the $1/4$ terms up to their overall sign, together with the Cartan and Adem cochains, and they can not be changed separately.
Note also that in the second line of Eq.~\eqref{eq:ca-quarter-integer-boundaries}, both factors have the even degree four, so both lower cup terms in the signed Leibniz rule~\eqref{eq:app-ca-integral-cupi-differential} come with a plus sign.
In this subsection, we add the anti-unitary terms, compare the result with the lattice phase, and write the closed Majorana calculation in a general degree, which is needed for the $p+ip$ decoration.

\subsubsection{Anti-unitary symmetries}
\label{app:ca-antiunitary-details}

For anti-unitary symmetries, the lower obstruction function is Eq.~\eqref{eq:ca-twisted-lower-fourdim}.
When $\mathrm{d}n_3=0$, its three terms $\mathrm{Sq}^2n_3$, $\omega_2n_3$ and $s_1\mathrm{Sq}^1n_3$ are all 5-cocycles, so $\mathrm{d}\mathcal O_5^\gamma=0$, which is the integrability condition of $\mathrm{d}n_4=\mathcal O_5^\gamma$.
So Eq.~\eqref{eq:ca-five-cochain-polarization} applies to each pair of them, and all three pairs are needed, since one pair alone would leave the other two cross terms.
The remaining squares need the anti-unitary Cartan cochain with $b_4=\mathrm{Sq}^1n_3$,
\begin{equation}
 \begin{aligned}
 \mathrm{d}\zeta_{1,4}(s_1,\mathrm{Sq}^1n_3)
 ={}&\mathrm{Sq}^2(s_1\mathrm{Sq}^1n_3)\\
 &+s_1^2(\mathrm{Sq}^1n_3\smile_3\mathrm{Sq}^1n_3)\\
 &+s_1(\mathrm{Sq}^1n_3\smile_2\mathrm{Sq}^1n_3)\pmod{2},
 \end{aligned}
 \label{eq:ca-twisted-cartan-fourdim}
\end{equation}
which is Eq.~\eqref{eq:app-ca-twisted-cartan-homotopy} with $p=3$ for the 4-cocycle $b_4$.
Combining this identity with the twisted coboundary $\mathrm{d}_{s_1}$ of the $1/4$ terms in Eq.~\eqref{eq:ca-unitary-majorana-4d}, we get the anti-unitary terms of the Majorana phase,
\begin{widetext}
\begin{equation}
 \begin{aligned}
 &\mathcal O_6^\gamma[n_3]
 -\left.\mathcal O_6^\gamma[n_3]\right|_{s_1=0}
 =\frac12\Bigl[
 (n_3\smile_1n_3)\smile_4(s_1\mathrm{Sq}^1n_3)
 +(\omega_2n_3)\smile_4(s_1\mathrm{Sq}^1n_3)\\
 &\quad+\zeta_{1,4}(s_1,\mathrm{Sq}^1n_3)
 +(\omega_2\smile_1s_1)\mathrm{Sq}^1n_3
 +s_1(n_3\smile_1n_3)\Bigr]
 +\frac14s_1^2(\beta n_3+\mathrm{Sq}^1n_3)\pmod{1}.
 \end{aligned}
 \label{eq:ca-twisted-correction-fourdim}
\end{equation}
\end{widetext}
The last bracket uses the integer Bockstein $\beta n_3$ and the $0,1$ lift of $\mathrm{Sq}^1n_3=[\beta n_3]_2$, whose sum is even before the division.
So it is the term $\tfrac12s_1^2\beta^+n_3$ in Eq.~\eqref{eq:physical-majorana-phase-4d}, with the second carry $\beta^+$ of Eq.~\eqref{eq:app-ca-second-carry}.

\subsubsection{Comparison with the lattice phase}
\label{app:ca-lattice-details}

The lattice calculation in Sec.~\ref{sec:majorana_heptagon} uses the operator order of the complex fermions in the $F$ move, which gives $\mathcal O_6^c$ and $\mathcal O_6^{c\gamma}$ in Eqs.~\eqref{eq:physical-complex-phase-4d} and \eqref{eq:physical-mixed-phase-4d}.
On the other hand, the cochain construction starts from the quadratic form $\tfrac12[\mathrm{Sq}^2n_4+\omega_2n_4]$ in Eq.~\eqref{eq:4d-ca-upper-residual}.
The two forms are related by
\begin{equation}
 \begin{aligned}
 &\frac12\bigl(\mathrm{d}n_4\smile_3n_4+\mathrm{d}n_4\smile_4\mathrm{d}n_4\bigr)\\[-1mm]
 &\qquad=\frac12n_4\smile_3\mathrm{d}n_4
 +\mathrm{d}\left(\frac12n_4\smile_4\mathrm{d}n_4\right)
 \pmod{1},
 \end{aligned}
 \label{eq:ca-lattice-gauge-shift}
\end{equation}
which follows from the Leibniz rule~\eqref{eq:app-ca-cupi-differential}. Since the extra term of $\mathrm{d}_{s_1}$ on a $1/2$ phase is an integer, the same identity holds with $\mathrm{d}_{s_1}$. Adding the exponents of Eqs.~\eqref{eq:physical-complex-phase-4d} and \eqref{eq:physical-mixed-phase-4d}, and using the open square $\mathrm{Sq}^2n_4=n_4\smile_2n_4+n_4\smile_3\mathrm{d}n_4$ of Eq.~\eqref{eq:app-ca-open-square}, this identity gives Eq.~\eqref{eq:ca-physical-upper-to-quadratic}, which accounts for the two complex fermion factors in the heptagon equation and does not depend on the Majorana phase.

\subsubsection{Majorana phase in a general degree}
\label{app:ca-descent}

For the $p+ip$ decoration, we need the closed Majorana calculation one degree higher (see Sec.~\ref{subsec:pip-phase-4d}). So here we use the formula~\eqref{eq:pip-phase-closed-mc} for a $\mathbb Z_2$-valued $p$-cocycle $n_p$ of any degree, where by abuse of notation $n_p$ need not be a decoration. Here and below, $\mathrm{Sq}^2_{\omega_2,s_1}(a)=\mathrm{Sq}^2a+s_1\smile\mathrm{Sq}^1a+\omega_2\smile a$ is the twisted Steenrod square~\eqref{eq:twisted-sq2} of a $\mathbb Z_2$-valued cochain $a$ of any degree, and if $a$ is not closed, $\mathrm{Sq}^1a$ and $\mathrm{Sq}^2a$ in it are the open Steenrod squares~\eqref{eq:app-ca-open-square}. For example, with the $p+ip$ decoration, $\mathrm{Sq}^2_{\omega_2,s_1}(n_3)$ differs from $\mathcal O_5^\gamma+\mathcal O_5^{\gamma\psi}$ by $\mathrm{d}(n_3\smile_2n_3)$.

Since the prism continuation treats the $1/2$ part and the $1/4$ part of the Majorana phase differently, we write them separately,
\begin{equation}
 \begin{aligned}
 \mathcal O_{p+3}^{\gamma}[n_p]={}&\mathcal O_{p+3}^{\gamma,1/2}[n_p]\\[-1mm]
 &+\frac{(-1)^p}{4}\bigl[\omega_2\smile\beta n_p+(\beta n_p)\smile_{p-1}(\beta n_p)\bigr],
 \end{aligned}
 \label{eq:pip-phase-j}
\end{equation}
where the $1/2$ part $\mathcal O_{p+3}^{\gamma,1/2}[n_p]$ is the first term $\frac12[\cdots]$ of Eq.~\eqref{eq:pip-phase-closed-mc}. Note that its last term $\frac12s_1^2\smile\beta^+n_p$ depends on $\beta n_p$ modulo four, so it can not be written as a function of $\mathrm{Sq}^1n_p=[\beta n_p]_2$. The Cartan and Adem cochains for $p=2,3$ are given in Sec.~\ref{app:ca-primitives}, and those for $p=4$ in Appendix~\ref{app:ca-full-x4}.

The calculation of closedness in Sec.~\ref{subsec:ca-unitary-master} does not depend on the degree, and it gives
\begin{equation}
 \begin{aligned}
 &\mathrm{d}_{s_1}\mathcal O_{p+3}^{\gamma}[n_p]\\
 &\quad=-\frac12\bigl[\operatorname{Sq}^2\bigl(\mathrm{Sq}^2_{\omega_2,s_1}(n_p)\bigr)
                       +\omega_2\smile\mathrm{Sq}^2_{\omega_2,s_1}(n_p)\bigr]\mkern-9mu\pmod{1}.
 \end{aligned}
 \label{eq:pip-phase-closed-descent}
\end{equation}
On the other hand, if a $\mathbb Z_2$-valued $(p+1)$-cochain $n_{p+1}$ solves $\mathrm{d}n_{p+1}=\mathrm{Sq}^2_{\omega_2,s_1}(n_p)$, then as in Eq.~\eqref{eq:4d-ca-upper-residual},
\begin{equation}
 \begin{aligned}
 &\mathrm{d}_{s_1}\left\{\frac12\bigl[\mathrm{Sq}^2n_{p+1}+\omega_2\smile n_{p+1}\bigr]\right\}\\
 &\qquad=\frac12\bigl[\mathrm{Sq}^2\bigl(\mathrm{Sq}^2_{\omega_2,s_1}(n_p)\bigr)
                           +\omega_2\smile\mathrm{Sq}^2_{\omega_2,s_1}(n_p)\bigr],
 \end{aligned}
 \label{eq:ca-upper-descent-cancellation}
\end{equation}
where the Steenrod square of $n_{p+1}$ includes its correction term, and the twist does not change the coboundary of this $1/2$ phase.
Adding Eqs.~\eqref{eq:pip-phase-closed-descent} and \eqref{eq:ca-upper-descent-cancellation}, the obstruction function~\eqref{eq:ca-twisted-master} is closed in any degree, although its complex fermion part and its Majorana part are not closed separately.
For $p=3$, Eq.~\eqref{eq:ca-total-physical-dictionary} turns this into the closedness of $\mathcal O_6$ in the heptagon equation~\eqref{eq:O6 obstrution}.

\subsection{Bosonic obstruction function with \texorpdfstring{$p+ip$}{p+ip} decoration}
\label{app:pip-phase-details}

In this subsection, we give the details of the construction in Sec.~\ref{subsec:pip-phase-4d}, namely the prism continuation of the Majorana phase, the correction $y_6$, the coboundary transformations, and the tests of the physical calibration.

\subsubsection{Continuation of the Majorana phase}
\label{app:pip-continuation}

Here we give the explicit formula of the continuation of the Majorana phase explained in Sec.~\ref{subsec:pip-phase-4d}.

\textbf{Prism}
The prism over a simplex $[v_0\ldots v_r]$ has the vertices $v_i^0$ on the bottom and $v_i^1$ on the top, and it is divided into the $r+1$ simplices $[v_0^0\ldots v_j^0v_j^1\ldots v_r^1]$ with $j=0,\ldots,r$.
On a simplex of the prism, we take the decoration to be $n_3$ of its projection to the base if its first vertex is on the top, and zero otherwise,
\begin{equation}
 n_3^t(v_0^{t_0},\ldots,v_3^{t_3})=t_0\,n_3(v_0,\ldots,v_3),
 \qquad t_i\in\{0,1\},
 \label{eq:pip-phase-height-input}
\end{equation}
and we pull the backgrounds $\omega_2$ and $s_1$ back from the base.
A repeated vertex in the projection makes these inputs zero, but the repeated vertex is not deleted, and $\mathrm{d}n_3^t$ is the ordinary coboundary on the vertices of the prism.
Note that $\mathrm{d}n_3^t$ can be nonzero on a simplex whose projection to the base is degenerate, and so can the operations built from it, so such a simplex of the prism must not be dropped.
The sum of an $(r+1)$-cochain $F$ over the prism is
\begin{equation}
 (\tau F)(v_0\ldots v_r)
 =\sum_{j=0}^r F(v_0^0,\ldots,v_j^0,v_j^1,\ldots,v_r^1).
 \label{eq:pip-phase-prism}
\end{equation}

\textbf{Continuation}
Then the continuation is the $1/2$ phase
\begin{widetext}
\begin{equation}
\begin{aligned}
 T(n_3)=\tau\Bigl\{&\frac12\Bigl[ \mathrm{Sq}^2\bigl(\mathrm{Sq}^2_{\omega_2,s_1}(n_3^t)\bigr)+\omega_2\smile\mathrm{Sq}^2_{\omega_2,s_1}(n_3^t)
 + \mathrm{Sq}^3 \mathrm{Sq}^1n_3^t+s_1\smile \mathrm{Sq}^2 \mathrm{Sq}^1n_3^t\\
 &+\bigl(\mathrm{Sq}^1\omega_2+s_1\smile\omega_2\bigr)\smile \mathrm{Sq}^1n_3^t\Bigr]
 +\mathcal O_7^{\gamma,1/2}[\mathrm{d}n_3^t]\Bigr\}.
\end{aligned}
\label{eq:pip-phase-transgression}
\end{equation}
\end{widetext}
The phase in the braces is $1/2$ of the 7-cocycle of Sec.~\ref{subsec:pip-phase-4d}.
Its first two terms are Eq.~\eqref{eq:pip-phase-majorana-target}, its last term is the $1/2$ part of the Majorana phase of the 4-cocycle $\mathrm{d}n_3^t$, and the three terms with $\mathrm{Sq}^1n_3^t$ cancel the Bockstein residual of $\mathrm{d}n_3^t$.
By Eq.~\eqref{eq:pip-phase-closed-descent}, it is closed, so by the Stokes formula of the prism, the coboundary of $T(n_3)$ is this phase at $n_3$, and $T(n_3)$ is the $1/2$ part of the Majorana phase for an open $n_3$.

For a closed $n_3$, which is the case $n_2=0$, this continuation and the closed Majorana formula are different cochains, but they differ by a twisted coboundary.
Indeed, for $\mathrm{d}n_3=0$ their difference is
\begin{equation}
 T(n_3)+\mathcal O_6^{\gamma,1/2}[n_3]
 +\frac12n_3\smile\bigl(\mathrm{Sq}^1\omega_2+s_1\smile\omega_2\bigr)\pmod{1},
\end{equation}
which is $1/2$ of a $\mathbb Z_2$-valued cocycle in the class $[\operatorname{Sq}^3n_3+s_1^2\smile\operatorname{Sq}^1n_3+s_1\smile\omega_2\smile n_3]$. With the lower equation $\mathrm{d}n_4=\mathrm{Sq}^2_{\omega_2,s_1}(n_3)$, this class is $[\operatorname{Sq}^3n_3+s_1\smile\operatorname{Sq}^2n_3+s_1\smile \mathrm{d}n_4]$. For a $\mathbb Z_2$-valued cocycle $z$, the identity
\begin{equation}
 \mathrm{d}_{s_1}(z/4)=\tfrac12\bigl(\mathrm{Sq}^1z+s_1\smile z\bigr)\pmod{1}
\end{equation}
and $\operatorname{Sq}^1\operatorname{Sq}^2=\operatorname{Sq}^3$ in cohomology show that this difference is a twisted coboundary when the lower equations hold.
So the two cochains are related by a coboundary transformation.

The coboundary transformations in Appendix~\ref{app:pip-rephasings} bring the result into the short form~\eqref{eq:4d_O6_gamma}, and put the additional terms into $\mathcal O_6^{\gamma\psi}$ in Eq.~\eqref{eq:4d_O6_gammapsi}, without changing the lower decorations.

\subsubsection{Phase correction}
\label{app:pip-phase-evaluation}

In this subsubsection, we fix the solution $y_6$ of Eq.~\eqref{eq:4d-pip-binary-completion-equation}.
Its right-hand side does not contain $y_6$: if we put its phase terms over the denominator $16$, the numerator is divisible by $8$ before we take its parity, and the cocycle $n_2^3/12$ does not change it.
So below we simply write $\mathrm{d}y_6$ for this known right-hand side, which is a $\mathbb Z_2$-valued 7-cocycle of $(n_2,\omega_2,s_1)$.

Eq.~\eqref{eq:4d-pip-binary-completion-equation} determines $y_6$ only up to a cocycle, and a different solution may change the class of $\mathcal O_6$.
So we need one solution that is fixed once and for all, namely a fixed polynomial of the values of $s_1$, $\omega_2$ and $n_2$ on each 6-simplex, rather than a solution found simplex by simplex for given inputs.
We construct it by the standard Eilenberg--Zilber method~\cite{EilenbergZilber1953} in two steps.
First, we put $s_1$, $n_2$ and $\omega_2$ on three independent simplices, namely on the product of three simplices, where the same equation is solved by a fixed polynomial $y_6^{\mathrm{tot}}$ of their values.
Second, we bring the three simplices back to one 6-simplex by the same rule as the cup product: we cut the vertices $0\cdots6$ into three consecutive pieces, give them to $s_1$, $n_2$ and $\omega_2$, and evaluate $y_6^{\mathrm{tot}}$ on them.
The second step does not keep the equation exactly, and the difference is the coboundary of the Eilenberg--Zilber homotopy of $\mathrm{d}y_6$, which is a fixed sum of the values of $\mathrm{d}y_6$ on some 7-simplices of the product.
So $y_6$ is the sum of the evaluated $y_6^{\mathrm{tot}}$ and this homotopy term.
Neither term requires solving an equation during the evaluation, and both of them are given in our repository~\cite{RenFSPTAHSS}, where we also check that $y_6$ solves Eq.~\eqref{eq:4d-pip-binary-completion-equation} for all inputs.

Therefore the complete $\mathcal O_6$ in Eq.~\eqref{eq:pip-intro-general-equations} satisfies Eq.~\eqref{eq:4d-terminal-closure} whenever the lower equations hold, although its six parts are not closed separately.
Then $\nu_5$ can be solved iff the class of $\mathcal O_6$ vanishes, where we may still change $n_3$ and $n_4$ by the allowed choices.

\subsubsection{Coboundary transformations}
\label{app:pip-rephasings}

We do two coboundary transformations, in the following order.
As explained at the beginning of this appendix, each of them shifts $\nu_5$ by a 5-cochain and adds its twisted coboundary to $\mathcal O_6$.

\textbf{Order of the complex fermions}
The construction above pairs the complex fermions with the parities $\mathrm{Sq}^2_{\omega_2,s_1}(n_3)$ and $\mathcal O_5^\psi$. For the decoration $n_4$ of Eq.~\eqref{eq:pip_physical_d3}, whose coboundary is $\mathcal O_5=\mathrm{Sq}^2_{\omega_2,s_1}(n_3)+\mathrm{d}(n_3\smile_2n_3)+\mathcal O_5^\psi$ by Eq.~\eqref{eq:pip-maintext-parity-identification}, the complex fermion part is
\begin{equation}
 \begin{aligned}
 \frac12\bigl[&\mathrm{Sq}^2n_4+\omega_2n_4+\mathrm{Sq}^2_{\omega_2,s_1}(n_3)\smile_4\mathcal O_5^\psi\\
 &+\mathrm{Sq}^2(n_3\smile_2n_3)+\omega_2(n_3\smile_2n_3)\\
 &+\mathcal O_5\smile_4\mathrm{d}(n_3\smile_2n_3)\bigr].
 \end{aligned}
 \label{eq:4d_construction_cf}
\end{equation}
Then we put the complex fermions in the operator order of the $F$ move by
\begin{equation}
 \begin{aligned}
 \nu_5\longmapsto\nu_5+\frac12\bigl[&n_4\smile_4\mathrm{d}n_4+\mathrm{d}(n_3\smile_2n_3)\smile_5\mathcal O_5\\
 &+s_1(n_3\smile_2n_3)\bigr].
 \end{aligned}
 \label{eq:4d_operator_rephasing}
\end{equation}
Its twisted coboundary follows from Eq.~\eqref{eq:ca-lattice-gauge-shift} and $\mathrm{d}n_4=\mathcal O_5$, and it gives the complex fermion parts in Eqs.~\eqref{eq:intro-4d-O6-c}, \eqref{eq:intro-4d-O6-cgamma} and \eqref{eq:4d_O6_cpsi}, where $\mathcal O_5=\mathcal O_5^\gamma+\mathcal O_5^{\gamma\psi}+\mathcal O_5^\psi$ separates the $c\gamma$ and $c\psi$ terms.
The lower decorations do not change.

\textbf{The form of the Majorana phase}
The prism result is brought into the short form~\eqref{eq:4d_O6_gamma} by subtracting from $\nu_5$ a fixed 5-cochain of $n_3$, $\omega_2$ and $s_1$, together with $\tfrac12s_1n_4$.
As for $B_5^\gamma$ in Sec.~\ref{subsec:ca-antiunitary}, this 5-cochain only adds a coboundary that we can throw away, so we do not write it here.
Its twisted coboundary, added to the prism result, gives $\mathcal W_6[n_3]$ and the last two $1/4$ terms of $\mathcal O_6^{\gamma\psi}$ in Eq.~\eqref{eq:4d_O6_gammapsi}, for any $n_3$ and closed backgrounds.
The term $\tfrac12s_1n_4$ adds
\begin{equation}
 \mathrm{d}_{s_1}\frac{s_1n_4}{2}
 =\frac12s_1\bigl(\mathcal O_5^\gamma
           +\mathcal O_5^{\gamma\psi}+\mathcal O_5^\psi\bigr)\pmod{1},
 \label{eq:4d_compact_phase_upper_parity}
\end{equation}
whose last part is the term $\tfrac12s_1\mathcal O_5^\psi$ of the pure $p+ip$ part.

Each coboundary transformation above can be undone by subtracting the same 5-cochain.
They do not change the lower decorations or Eq.~\eqref{eq:4d-pip-binary-completion-equation}.
The cocycle $n_2^3/12$ is present before these changes and is not part of their coboundaries.

\subsubsection{Physical calibration of the bosonic phase}
\label{subsec:verified-finite-examples}

As explained in Sec.~\ref{subsec:pip-phase-4d}, the closedness condition does not fix the cocycles in the bosonic obstruction function of the $p+ip$ decoration.
We test our choices on the following three examples, by evaluating the complete $\mathcal O_6$ on explicit cycles for all the allowed choices of the lower decorations.
The cochains and the results of the evaluation are given in our repository~\cite{RenFSPTAHSS}.

\textbf{Dihedral group}
Let $G_b=D_4$ be the dihedral group of order eight, generated by a rotation $r$ and a reflection $t$, and let $x$ and $y$ be its two characters of degree one, with $x(r)=y(t)=1$ and $x(t)=y(r)=0$.
We take $s_1=0$, $\omega_2=y^2$, and the $p+ip$ decoration $n_2=\beta x$, namely the integral Bockstein~\eqref{eq:app-ca-bockstein} of $x$.
This decoration passes the first two obstructions, but its bosonic obstruction class is nontrivial after all the allowed changes of the lower decorations, so it is obstructed, while the other decoration $\beta y$ survives.
Note that this $G_b=D_4$ is different from the row $G_f=D_4$ in Table~\ref{tab:main-examples}, whose bosonic symmetry group is $\mathbb Z_2^2$.

\textbf{Anti-unitary Euler class}
Let $G_b=\mathbb Z_2^2$ with the two characters $x$ and $y$ of degree one, and take
\begin{equation}
 \begin{split}
 s_1&=x,\qquad \omega_2=x^2+xy+y^2,\\
 n_2(g,h)&=(x+y)(g)(-1)^{y(g)}y(h),
 \end{split}
 \label{eq:verified-euler-input}
\end{equation}
where $x+y$ is reduced modulo two before the integer product.
Namely, the group elements with $x=1$ are anti-unitary, and $\omega_2$ is the background of class AII.
This $n_2$ is the twisted Euler class of the two-dimensional real representation of $G_b$ whose two components change their signs according to $x+y$ and $y$, respectively, and $[n_2]_2=xy+y^2$.
For all four allowed choices of the Majorana decoration, the complete $\mathcal O_6$ vanishes on a basis of the six-dimensional cycles of $G_b$, so this decoration is not obstructed.
This answer is known independently.
After the change of basis $x_1=x+y$ and $x_2=y$, our $s_1$ and $\omega_2$ are the twisting data of the fermionic group $E_{0,2}$ of class AII in Ref.~\cite{debray2026unraveling}, and Corollary~4.21 there shows that the free fermions in $4+1$D give a $\mathbb Z_{16}$ subgroup of the interacting phases.
For $G_b=\mathbb Z_2^2$, the cohomology groups of all the four layers only have elements of order two, so an element of order $16$ must have a nonzero $p+ip$ layer.
Since $H^2(G_b,\mathbb Z_T)=\mathbb Z_2$ and $[n_2]_2\neq0$, this layer can only be our $n_2$, which therefore must not be obstructed.
On the other hand, if we add the cocycle $\tfrac12s_1^2\operatorname{Sq}^2[n_2]_2$ to $\mathcal O_6$, the obstruction becomes nontrivial, and it can not be removed by the allowed changes of the lower decorations.
So this test distinguishes our formula from the one with this cocycle added.

\textbf{Spin$^c$ index}
Our last test uses a charged fermion with the Spin$^c$ relation between its spin and charge.
Take the six-manifold $T^2\times\mathbb CP^2$, and let $A$ and $C_2$ be the integral classes with $\int_{T^2}A=\int_{\mathbb CP^2}C_2^2=1$, where $C_2$ modulo two is the second Stiefel--Whitney class of the manifold.
We take
\begin{equation}
 \begin{split}
 s_1&=0,\quad \omega_2=[C_2]_2,\quad n_2=2A,\quad n_3=0,\\
 n_4&=\bigl[\lfloor C_2/2\rfloor\bigr]_2\smile[A]_2 .
 \end{split}
\end{equation}
Here the factor two in $n_2=2A$ is because one complex fermion of charge one consists of two Majorana fermions, so each unit of the first Chern class $A$ decorates two $p+ip$ layers, and $\bigl[\lfloor C_2/2\rfloor\bigr]_2$ is the second bit of the integral cochain $C_2$.
On the other hand, the Spin$^c$ index of the Dirac operator coupled to $A$ is an integer, whose density is
\begin{equation}
 \begin{aligned}
 &\left[\widehat A\,\mathrm{e}^{C_2/2}(\mathrm{e}^A-1)\right]_6\\
 &\qquad=\frac{A^3}{6}+\frac{A^2C_2}{4}+\frac{AC_2^2}{8}
   -\frac{A\,p_1}{24},
 \end{aligned}
\end{equation}
where $\widehat A$ is the $\widehat A$-genus and $p_1=3C_2^2$ is the first Pontryagin class of the manifold.
Its bosonic part, namely the first three terms, integrates to $1/8$, and its gravitational part integrates to $-1/8$.
The exact evaluation of $\mathcal O_6$ on a triangulation of $T^2\times\mathbb CP^2$ gives $1/8$ modulo one, which is exactly the bosonic part, while it becomes $5/8$ if we change the coefficient $\tfrac1{16}$ of $\mathfrak P_{s_1}(\widetilde\omega_2)n_2$ in Eq.~\eqref{eq:pip-phase-pure6} into $\tfrac5{16}$.
Note that the gravitational part cancels this fractional value, so it is not an obstruction for this continuous symmetry, and this test only checks the normalization of our formula.

\subsection{Comparison with lower dimensions}
\label{app:pip-cochains}

In Sec.~\ref{app:majorana-general}, we conjectured the obstruction function in general dimensions, and claimed that it gives back the previous physical formulas in $2+1$D and $3+1$D.
In this subsection, we give the details of this comparison.
We first compare the formulas of Sec.~\ref{sec:intro-review} with previous papers and relate the $2+1$D formula to the lattice calculation, then explain how the Adem cochains $\mathcal X_5$, $\mathcal X_6$ and $\mathcal X_7$, and hence the Majorana phases, are related by suspension, and finally compare the $p+ip$ decoration in $3+1$D and $4+1$D, and write their parity obstruction functions in a common form.
Note that in this subsection, $n_2$ is the Majorana chain decoration in $3+1$D and the integer $p+ip$ decoration in $4+1$D, and the context tells them apart.

\subsubsection{Comparison with previous papers}
\label{app:previous-papers}

The classification equations in Sec.~\ref{sec:intro-review} come from previous papers, and some papers write them in different forms. Here we compare them one by one. Since a coboundary in an obstruction function can be removed by a coboundary transformation of the next layer, two forms are equivalent if they differ by a coboundary.

\textbf{$1+1$D}
Eqs.~\eqref{eq:intro-1d-majorana}--\eqref{eq:intro-1d-bosonic} are exactly Eqs.~(4.1)--(4.3) of Ref.~\cite{ren2023stacking}. For $n_0=0$, they reduce to the equations of Ref.~\cite{Wang2020}, which does not include the Majorana chain index. Refs.~\cite{bultinck2016fermionic,turzillo2017fermionic} describe the same phases by three invariants of fermionic matrix product states, which correspond to $n_0$, $n_1$ and $\nu_2$.

\textbf{$2+1$D}
For $n_0=0$, the equation of $n_2$ is the same as in Refs.~\cite{Wang2020,ren2023stacking}. The obstruction function $\mathcal O_4$ of Ref.~\cite{Wang2020} contains some terms that are not cup products, and Ref.~\cite{ren2023stacking} keeps its coboundary $\tfrac12\mathrm{d}(s_1n_2+n_2\smile_2\mathrm{d}n_2)$, which gives Eq.~\eqref{eq:app-phase-O4-raw} below. There we show that the short form of our $\mathcal O_4$, $\tfrac12\mathrm{Sq}^2n_2+\tfrac12\omega_2\smile n_2+\mathcal O_4^\gamma[n_1]$, equals Eq.~\eqref{eq:app-phase-O4-raw} plus the coboundary of $B_3$ in Eq.~\eqref{eq:app-phase-L3}, so it equals the $\mathcal O_4$ of Ref.~\cite{Wang2020} plus the coboundary of $\tfrac12s_1n_2+\tfrac14\mathcal O_3^\gamma$. For unitary $G_f=G_b\times\mathbb Z_2^f$, we have $\mathrm{d}n_2=0$ and $\mathcal O_4=\tfrac12n_2^2$, the same as in Ref.~\cite{Wang2018}, whose classification agrees with that of Ref.~\cite{cheng2015classification} by symmetry defects.

Ref.~\cite{barkeshli2021classification} uses the opposite branching structure. Reversing it means reading every word backwards, e.g., $n_1\smile\omega_2$ becomes $\omega_2\smile n_1$. Then their equation of $n_2$ agrees with Eq.~\eqref{eq:intro-2d-complex} up to a coboundary, with $n_0$ equal to twice their chiral central charge, and their Pontryagin square $\omega_2\omega_2-\omega_2\smile_1\mathrm{d}\omega_2$ becomes Eq.~\eqref{eq:intro-pontryagin}, since the reversal also flips the sign of the integer $\smile_1$. So their $p+ip$ phase becomes our $\mathcal O_4^\psi$. For $n_0=s_1=0$, Ref.~\cite{barkeshli2021classification} showed that their $\mathcal O_4$ agrees with that of Ref.~\cite{Wang2020} up to a coboundary. For $n_0\neq0$, we have checked that their $\mathcal O_4$ and ours give the same cohomology class for their example $G_f=D_4$, where all four layers are nonzero, and for $G_b=\mathbb Z_4\times\mathbb Z_2$. The equations of $n_1$ and $n_2$ with $n_0$ also appear in Ref.~\cite{Wang2020} as the trivialization of $3+1$D FSPT phases by $p+ip$ layers on the boundary, and they are reviewed in Ref.~\cite{ning2025classification}.

\textbf{$3+1$D}
For $n_1=0$, the equation of $n_3$ is the same as in Refs.~\cite{Wang2020,ning2025classification}, and it is $\mathrm{d}n_3=n_2^2$ of Ref.~\cite{Wang2018} for unitary $G_f=G_b\times\mathbb Z_2^f$. The first three parts of $\mathcal O_5$ are the obstruction function of Ref.~\cite{ning2025classification}, whose pure Majorana phase is given as a table. We have checked that our formula agrees with it up to a coboundary, which is too long to write down. Ref.~\cite{ning2025classification} also showed that it reduces to the results of Refs.~\cite{Wang2018,Wang2020} for unitary symmetries.
For nonzero $n_1$, Refs.~\cite{Wang2020,ning2025classification} write the equation of $n_2$ as $\mathrm{d}n_2=\omega_2\smile n_1+s_1\smile n_1\smile n_1$. By Eq.~\eqref{eq:4d_digit_differential} with $p=1$, it differs from Eq.~\eqref{eq:intro-3d-first} by the coboundary of $s_1\bigl[\lfloor n_1/2\rfloor\bigr]_2$, namely $n_2$ is shifted by $s_1\bigl[\lfloor n_1/2\rfloor\bigr]_2$. The other parts with $n_1$ do not appear in previous papers, and they are obtained in the same way as in $4+1$D, see Appendix~\ref{app:pip-dimensional-comparison}.

\subsubsection{Physical calibration of the \texorpdfstring{$2+1$D}{2+1D} phase}
\label{app:phase-O4-correction}
\label{app:ca-lower-dims}

The obstruction function of the lattice calculation in $2+1$D was obtained in Ref.~\cite{Wang2020}, and in Sec.~\ref{sec:intro-2d-classification} we write it in the short form~\eqref{eq:intro-2d-phase}. Let us explain how the two forms are related, which also explains the anti-unitary terms in Eq.~\eqref{eq:intro-O4-gamma-corrected}. Here $n_0=0$, all inputs are $\mathbb Z_2$-valued with $\mathrm{d}n_1=\mathrm{d}\omega_2=\mathrm{d}s_1=0$ and $\mathrm{d}n_2=\omega_2\smile n_1+s_1\smile n_1^2$, Eq.~\eqref{eq:intro-2d-complex}, and only the products that are explicitly lifted are integers.

\textbf{Complex fermion parts}
As in $4+1$D, the complex fermion parts $\mathcal O_4^c$ and $\mathcal O_4^{c\gamma}$ in Eqs.~\eqref{eq:O4-c-fixed} and \eqref{eq:O4-cgamma-fixed} differ from the Gu--Wen form by a coboundary,
\begin{equation}
 \begin{aligned}
 \mathcal O_4^c+\mathcal O_4^{c\gamma}
 ={}&\tfrac12\mathrm{Sq}^2n_2+\tfrac12\omega_2\smile n_2\\
 &+\mathrm{d}_{s_1}\bigl(\tfrac12 n_2\smile_2\mathrm{d}n_2\bigr),
 \end{aligned}
 \label{eq:app-phase-fixed-to-GW}
\end{equation}
since the coboundary of $n_2\smile_2\mathrm{d}n_2$ modulo two is $\mathrm{d}n_2\smile_2\allowbreak\mathrm{d}n_2+n_2\smile_1\mathrm{d}n_2+\mathrm{d}n_2\smile_1n_2$.

\textbf{The whole phase}
In our notation, the lattice phase of Ref.~\cite{Wang2020} reads
\begin{equation}
 \begin{aligned}
 &\frac12\bigl[\omega_2\smile n_2+n_2\smile n_2
                +n_2\smile_1\mathrm{d}n_2\bigr](01234)\\
 &\quad+\frac12\mathrm{d}(s_1\smile n_2+n_2\smile_2\mathrm{d}n_2)(01234)\\
 &\quad+\frac12\bigl[\omega_2(013)(\mathrm{d}n_2)(1234)
              +(\mathrm{d}n_2)(0124)(\mathrm{d}n_2)(0234)\bigr]\\
 &\quad-\frac14(\mathrm{d}n_2)(0123)\bigl[1-(\mathrm{d}n_2)(0124)\bigr]\pmod{1},
 \end{aligned}
 \label{eq:app-phase-O4-raw}
\end{equation}
where $\mathrm{d}n_2$ is evaluated modulo two on each tetrahedron, and the last exponent is reduced modulo two before it is multiplied by $-1/4$. Substituting the cocycle equations and using the Leibniz rule of the higher cups, we find that the short form $\tfrac12\mathrm{Sq}^2n_2+\tfrac12\omega_2\smile n_2+\mathcal O_4^\gamma[n_1]$ equals Eq.~\eqref{eq:app-phase-O4-raw} plus the twisted coboundary of
\begin{equation}
  B_3=\frac12n_2\smile_2\mathrm{d}n_2
 +\frac14\bigl(\omega_2\smile n_1+s_1\smile n_1\smile n_1\bigr).
 \label{eq:app-phase-L3}
\end{equation}
So the two forms are related by the coboundary transformation $\nu_3\mapsto\nu_3+B_3$. Since the term $\tfrac12n_2\smile_2\mathrm{d}n_2$ is the same as in Eq.~\eqref{eq:app-phase-fixed-to-GW}, the complex fermion parts keep their values, and only the Majorana phase changes, by the coboundary of $\tfrac14(\omega_2\smile n_1+s_1\smile n_1\smile n_1)$. One can also check directly that $\mathcal O_4^\gamma$ and the complex fermion parts have the same coboundary $\tfrac12[\mathrm{Sq}^2(\mathrm{d}n_2)+\omega_2\smile \mathrm{d}n_2]$, so the short form is closed, while its parts are not closed separately.

\textbf{The diagonal term}
\label{app:phase-O4-diagonal}
The general formula~\eqref{eq:ca-twisted-master} with $p=1$ contains the diagonal $1/4$ term $-\tfrac14(\beta n_1)\smile(\beta n_1)$, which matches the lattice values, while Eq.~\eqref{eq:intro-O4-gamma-corrected} does not contain it. To see why it can be removed, note that $\beta n_1=n_1\smile n_1$ and $\mathrm{d}(n_1\smile n_1\smile n_1)=2(\beta n_1)\smile(\beta n_1)$ over the integers, so
\begin{align}
 &\mathrm{d}_{s_1}\left(\frac18n_1\smile n_1\smile n_1\right)\nonumber\\
 &\quad=\frac14(\beta n_1)\smile(\beta n_1)-\frac14s_1\smile n_1\smile n_1\smile n_1.
 \label{eq:app-phase-diagonal-boundary}
\end{align}
For unitary symmetries, the diagonal term is a coboundary and can be removed alone. For anti-unitary symmetries, only the whole right-hand side can be removed, since the diagonal term alone has the twisted coboundary $-\tfrac12s_1\smile(\beta n_1)\smile(\beta n_1)$ and is not closed. So removing the diagonal term changes it into $-\tfrac14s_1n_1^3$, and the identity $-z/4=z/4+[z]_2/2\pmod{1}$ moves its minus sign into the $1/2$ bracket. For $p=1$, we also have $\beta^+n_1=\beta n_1$, and the Cartan cochain $\zeta_{1,2}(s_1,n_1^2)=\smile_{123143}(s_1,s_1,n_1^2,n_1^2)$ vanishes on every simplex. These steps turn Eq.~\eqref{eq:ca-twisted-master} with $p=1$ into Eq.~\eqref{eq:intro-O4-gamma-corrected}, which explains both the term $\tfrac12s_1n_1[\beta n_1]_2$ and the positive term $\tfrac14s_1n_1\beta n_1$ there. As a test, take $G_b=\mathbb Z_2^T$, $n_1=s_1$, $\omega_2=s_1^2$ and $n_2=0$. Then the lower obstruction function vanishes, and both the lattice phase and our phase vanish on $(T,T,T,T)$, while if we only removed the diagonal term, the remaining $1/4$ term would have the twisted coboundary $1/2$ on $T^5$.

\subsubsection{Suspension and the Adem cochains \texorpdfstring{$\mathcal X_5,\mathcal X_6,\mathcal X_7$}{X5, X6, X7}}
\label{app:ca-suspension}

The Adem cochains $\mathcal X_5$, $\mathcal X_6$ and $\mathcal X_7$ enter the Majorana phases in $3+1$D, $4+1$D and one dimension higher, and Eq.~\eqref{eq:app-ca-adem-primitive} fixes each of them only up to a cocycle.
Here we show that our choices are related to each other by suspension, which also fixes the coefficient of the last term of $\mathcal X_6$ in Eq.~\eqref{eq:app-ca-x3}.
All cochains here are $\mathbb Z_2$-valued.

\textbf{Suspension}
Suspension raises the degree of a cochain by one.
On a simplex $\langle0\cdots q\rangle$, we add a new vertex $\star$ after all the vertices, which gives the cone $\langle0\cdots q\star\rangle$, and for a cochain $u$ of positive degree $q$, we define its suspension $\mathsf s u$ by
\begin{equation}
 (\mathsf s u)(0\cdots q\star)=u(0\cdots q),
 \label{eq:app-ca-cochain-suspension}
\end{equation}
while $\mathsf s u$ vanishes on the simplices without $\star$. This is the usual suspension isomorphism of cohomology in positive degrees. Directly from the coboundary and the cutting rule, we have $\mathrm{d}(\mathsf s u)=\mathsf s(\mathrm{d}u)$ and $\mathsf s(u\smile_i v)=(\mathsf s u)\smile_{i+1}(\mathsf s v)$, namely the suspension raises the degrees and every higher cup index by one. More generally, in a word product of suspended inputs, every input must get the last vertex $\star$ exactly once. So if the last $k$ letters of a word with $k$ inputs contain every label once, the word product of the suspended inputs is the suspension of the shorter word without its last $k-1$ letters, and otherwise it vanishes. For example, the word $121$ of $\smile_1$ becomes the word $12$ of $\smile$, which is the rule $(\mathsf s u)\smile_1(\mathsf s v)=\mathsf s(u\smile v)$ above.

\textbf{The Adem cochains}
The words of $\mathcal X_{p+3}$ have four inputs of degree $p$, so by Eq.~\eqref{eq:app-ca-word-degree} they have $3p+1$ letters, namely $7$, $10$ and $13$ for $\mathcal X_5$, $\mathcal X_6$ and $\mathcal X_7$.
For a closed input $x$, the last term of $\mathcal X_6$ in Eq.~\eqref{eq:app-ca-x3} is also a sum of words,
\begin{equation}
 \begin{aligned}
 &(\mathrm{Sq}^1x)\smile_2(\mathrm{Sq}^1x)\\
 &\quad=\bigl(\smile_{1213412434}+\smile_{1213431234}+\smile_{1213434124}\\[-1mm]
 &\qquad+\smile_{1231414323}+\smile_{1232134143}+\smile_{1232141423}\\[-1mm]
 &\qquad+\smile_{1234212434}+\smile_{1234321234}+\smile_{1234342124}\bigr)\\[-1mm]
 &\qquad\ (x,x,x,x),
 \end{aligned}
 \label{eq:app-ca-x3-complete-word}
\end{equation}
so that $\mathcal X_6$ is a sum of thirteen words.
On the suspended input, only the words whose last four letters contain every label once survive.
Among the four words of $\mathcal X_6$ in Eq.~\eqref{eq:app-ca-x3}, this is only $1213243142$, and among the nine words above, these are $1213431234$, $1232141423$ and $1234321234$.
Deleting their last three letters, we get exactly the four words $1213243$, $1213431$, $1232141$ and $1234321$ of $\mathcal X_5$ in Eq.~\eqref{eq:intro-3d-Adem-shared}.
Therefore, with no extra coboundary,
\begin{equation}
 \mathcal X_6(\mathsf s n_2)=\mathsf s\bigl(\mathcal X_5(n_2)\bigr),
 \qquad \mathrm{d}n_2=0.
 \label{eq:app-ca-x2-x3-suspension}
\end{equation}
Since three of the four surviving words come from the last term of $\mathcal X_6$, this identity fails without this term, which fixes its coefficient.
Repeating the deletion once more, only the word $1234321$ survives, and it gives the cup product word $1234$, which is only a check.
Note that the Adem identity with $p=1$ does not determine the $2+1$D formula, including the cocycles in it, which are instead fixed in Appendix~\ref{app:phase-O4-correction}.

For $\mathcal X_7$, we use the sum of words of length thirteen in Appendix~\ref{app:ca-full-x4}, and the same deletion gives $\mathcal X_6$ only up to the coboundary of the suspension of a fixed 5-cochain $B_5(n_3)$,
\begin{equation}
 \mathcal X_7(\mathsf s n_3)=\mathsf s\bigl(\mathcal X_6(n_3)\bigr)
 +\mathrm{d}\bigl(\mathsf sB_5(n_3)\bigr),
 \qquad \mathrm{d}n_3=0,
 \label{eq:app-ca-x4-x3-desuspension}
\end{equation}
where $B_5(n_3)$ is given in Ref.~\cite{RenFSPTAHSS}.
In the phase, this difference is $\mathrm{d}\bigl(\tfrac12B_5(n_3)\bigr)$ modulo one, which is removed by a coboundary transformation, namely shifting the bosonic phase by $\tfrac12B_5(n_3)$.
Therefore $\mathcal X_5$, $\mathcal X_6$ and $\mathcal X_7$ are compatible with suspension: the first step holds exactly, and the second one up to a coboundary.

\textbf{Suspension of the Majorana phase}
The suspension also relates the Majorana phases in $3+1$D and $4+1$D, Eqs.~\eqref{eq:intro-3d-gamma-shared} and \eqref{eq:intro-4d-O6-gamma}, with $s_1=0$ and without the $p+ip$ decoration.
Here only $n_2$ is suspended, while $\omega_2$ is not. In these words, $\omega_2$ never gets the last vertex $\star$, so it only takes its values on the vertices of the original simplex.
For a closed $n_2$, we have $\beta(\mathsf s n_2)=\mathsf s(\beta n_2)$, and the signed cutting rule~\eqref{eq:app-ca-signed-cupi-definition} gives
\begin{equation}
 (\mathsf s\beta n_2)\smile_2(\mathsf s\beta n_2)
 =\mathsf s\bigl((\beta n_2)\smile_1(\beta n_2)\bigr)
 \label{eq:app-ca-carry-suspension}
\end{equation}
over the integers.
Together with Eq.~\eqref{eq:app-ca-x2-x3-suspension}, the other words are also suspended one by one, e.g., $\zeta_{2,3}(\omega_2,\mathsf s n_2)=\mathsf s\,\zeta_{2,2}(\omega_2,n_2)$, and we get
\begin{equation}
 \mathcal O_6^\gamma(\mathsf s n_2)
 =-\mathsf s\bigl(\mathcal O_5^\gamma(n_2)\bigr)\pmod{1}.
 \label{eq:app-ca-majorana-suspension}
\end{equation}
The minus sign is the alternating sign $(-1)^p$ of the $1/4$ terms in Eq.~\eqref{eq:pip-phase-closed-mc}, and in the convention $\widetilde{\nu}_5=-\nu_5$ of Sec.~\ref{subsec:ca-general-dimensions}, the suspension maps the Majorana phase in $3+1$D exactly to that in $4+1$D.

\subsubsection{Comparison with \texorpdfstring{$3+1$D}{3+1D}}
\label{app:pip-dimensional-comparison}
\label{subsec:pip-parity-3d}

The $p+ip$ decoration in $3+1$D can be treated in the same way as in $4+1$D, with all the degrees lowered by one. Namely, the $p+ip$, Majorana chain and complex fermion decorations are $n_1$, $n_2$ and $n_3$ instead of $n_2$, $n_3$ and $n_4$, and the fermion parity conservation is $\mathrm{d}n_3=\mathcal O_4$ instead of $\mathrm{d}n_4=\mathcal O_5$. In $3+1$D, we have $\mathrm{d}_{s_1}n_1=0$ over the integers and $\mathrm{d}n_2=\widetilde{\omega}_2\smile n_1$ modulo two, Eq.~\eqref{eq:intro-3d-first}, and the parity obstruction function of Eqs.~\eqref{eq:intro-3d-parity}--\eqref{eq:intro-pip-pure-1} is
\begin{equation}
 \begin{aligned}
 \mathcal O_4={}&
 n_2\smile n_2+\omega_2\smile n_2
 +s_1\smile(n_2\smile_1n_2)\\
 &+\mathrm{d}n_2\smile_1n_2+s_1\smile(n_2\smile_2\mathrm{d}n_2)
 +\mathcal O_4^\psi[n_1],
 \end{aligned}
 \label{eq:pip-native-O4}
\end{equation}
where $\mathcal O_4^\psi[n_1]$ in Eq.~\eqref{eq:intro-pip-pure-1} contains only $n_1$ and the backgrounds.
Its closedness is shown in the same way as in Sec.~\ref{app:pip-parity-construction}: the Steenrod square of $\mathrm{d}n_2=\widetilde{\omega}_2n_1$ is canceled by the higher cups and the Cartan cochain, the remaining Bockstein term is canceled by the second bit of $n_1$ by Eq.~\eqref{eq:4d_digit_differential}, and the last bracket of $\mathcal O_4^\psi$ corrects the order of the background cups.
Note that the closedness only says that $\mathcal O_4$ is a cocycle, and $\mathrm{d}n_3=\mathcal O_4$ can be solved only if its class $[\mathcal O_4]$ vanishes.

\subsubsection{A general form of the parity obstruction functions}
\label{app:pip-common-form}
\label{app:pip-operations}
\label{subsec:pip-unified}

The calculations in $3+1$D and $4+1$D can be written in one formula for an integer decoration $n_p$ of any degree $p$.
In this subsubsection, $n_p$ is the integer decoration, $n_{p+1}$ the Majorana chain decoration and $n_{p+2}$ the complex fermion decoration, and $\mathcal O_{p+3}$ denotes the obstruction function in $\mathrm{d}n_{p+2}=\mathcal O_{p+3}$, so $p=1,2$ give $\mathcal O_4$ and $\mathcal O_5$ above.
The lower equations are $\mathrm{d}_{s_1}n_p=0$, Eq.~\eqref{eq:4d_digit_differential}, and
\begin{equation}
 \mathrm{d}n_{p+1}=\operatorname{Sq}^2[n_p]_2+\widetilde{\omega}_2\smile[n_p]_2,
 \label{eq:app-pip-proof-inputs}
\end{equation}
with $\operatorname{Sq}^2[n_1]_2=0$ and $\operatorname{Sq}^2[n_2]_2=[n_2]_2\smile[n_2]_2$.

\textbf{Cochain operations}
Besides the Cartan cochain $\zeta_{2,p}$ and the higher cups, we need three more operations, all of which are simple for $p=1,2$.
First, the Adem cochain $\mathcal X_{p+3}^\psi$ satisfies
\begin{equation}
 \mathrm{d}\mathcal X_{p+3}^\psi([n_p]_2)=\operatorname{Sq}^2\operatorname{Sq}^2[n_p]_2
 +\operatorname{Sq}^1[n_p]_2\smile_{p-2}\operatorname{Sq}^1[n_p]_2,
 \label{eq:app-pip-adem}
\end{equation}
and we take $\mathcal X_4^\psi=0$, $\mathcal X_5^\psi=\zeta_{2,2}([n_2]_2,[n_2]_2)$, $\mathcal X_6^\psi=\mathcal X_6$ and $\mathcal X_7^\psi=\mathcal X_7$.
The superscript $\psi$ only reminds us that $\mathcal X_5^\psi$ is different from $\mathcal X_5$ of the Majorana phase, although they have the same coboundary.
For larger degrees, Eq.~\eqref{eq:app-pip-adem} fixes $\mathcal X_{p+3}^\psi$ only up to cocycles, and such cochains can be constructed by the algorithms of Ref.~\cite{brumfiel2020correction}.
Second, the Cartan cochain of $\mathrm{Sq}^3$ is $\zeta^{(3)}_{1,1}=0$ and, for $p\ge2$,
\begin{equation}
 \zeta^{(3)}_{1,p}(s_1,[n_p]_2)
 =\smile_{13234\,3434\cdots}(s_1,s_1,[n_p]_2,[n_p]_2),
 \label{eq:app-pip-cartan3-word}
\end{equation}
where the word has $p-2$ letters after $13234$, alternating $3,4$ and starting with $3$, namely $13234$, $132343$, $1323434$, and so on.
Its coboundary is
\begin{equation}
 \mathrm{d}\zeta^{(3)}_{1,p}(s_1,[n_p]_2)
 =\operatorname{Sq}^3(s_1[n_p]_2)+s_1^2\operatorname{Sq}^2[n_p]_2
 +s_1\operatorname{Sq}^3[n_p]_2,
 \label{eq:app-pip-cartan3}
\end{equation}
and for $p=2$ it is $s_1\smile([n_2]_2\smile_1s_1)\smile[n_2]_2$. Third, $\chi_p([n_p]_2)$ is a $\mathbb Z_2$-valued cochain that comes from the signs of the cuts of the signed higher cup $[n_p]_2\smile_{p-2}[n_p]_2$ in Appendix~\ref{app:ca-signed-cups}. Namely, each cut contributes the product of the values of $[n_p]_2$ on its two faces, and $\chi_p$ is the sum of the products of all pairs of these contributions, plus the contributions of the cuts with a minus sign, modulo two. Since $z(z-1)/2=\lfloor z/2\rfloor$ modulo two for any integer $z$, taking the carry of the signed sum of the cuts gives
\begin{align}
 &\mathrm{d}\bigl([n_p]_2\smile_{p-1}\operatorname{Sq}^1[n_p]_2+\chi_p([n_p]_2)\bigr)\nonumber\\
 &\quad=(\operatorname{Sq}^1\operatorname{Sq}^2+\operatorname{Sq}^3)[n_p]_2.
 \label{eq:app-pip-chi-boundary}
\end{align}
There is no cut for $p=1$ and one positive cut for $p=2$, so $\chi_1=\chi_2=0$.

\textbf{The common formula}
By abuse of notation, $n_p$ below means its parity $[n_p]_2$ when it enters a cup product, a Steenrod square or a cochain operation, while its second bit $[\lfloor n_p/2\rfloor]_2$ is a separate input.
For a cochain that is not closed, the Steenrod squares include the correction term in Eq.~\eqref{eq:app-ca-open-square}, and higher cups with a negative index vanish.
Then the parity obstruction function is, modulo two,
\begin{widetext}
\begin{equation}
\begin{aligned}
 \mathcal O_{p+3}={}&
 \mathrm{Sq}^2(n_{p+1})+s_1\smile \mathrm{Sq}^1(n_{p+1})+\omega_2\smile n_{p+1}
 +\mathcal X_{p+3}^\psi(n_p)+\zeta_{2,p}(\widetilde{\omega}_2,n_p)\\
 &+(\operatorname{Sq}^2n_p)\smile_{p+1}(\widetilde{\omega}_2\smile n_p)
 +s_1\smile\bigl[(\operatorname{Sq}^2n_p)\smile_{p+2}(\widetilde{\omega}_2\smile n_p)\bigr]
 +\mathrm{Sq}^3\bigl[\lfloor n_p/2\rfloor\bigr]_2\\
 &+([n_p]_2\smile_{p-1}[n_p]_2)\smile_{p-1}(s_1\smile n_p)
 +\zeta^{(3)}_{1,p}(s_1,n_p)
 +s_1\smile\bigl[n_p\smile_{p-1}([n_p]_2\smile_{p-1}[n_p]_2)+\chi_p(n_p)+\operatorname{Sq}^2n_p\bigr]\\
 &+(\widetilde{\omega}_2\smile_1\widetilde{\omega}_2+s_1\smile\widetilde{\omega}_2)\smile \bigl[\lfloor n_p/2\rfloor\bigr]_2
 +\bigl[(\widetilde{\omega}_2\smile_1\widetilde{\omega}_2)\smile_1s_1
 +s_1\smile(s_1\smile_1\widetilde{\omega}_2)\bigr]\smile n_p .
\end{aligned}
\label{eq:pip-native-uniform}
\end{equation}
\end{widetext}
In the two degrees needed in this paper, the operations are
\begin{equation}
 \begin{array}{c|cc}
 &p=1&p=2\\ \hline
 \mathcal X_{p+3}^\psi&0&\zeta_{2,2}(n_2,n_2)\\
 \zeta^{(3)}_{1,p}(s_1,n_p)&0&s_1\smile(n_2\smile_1s_1)\smile n_2\\
 \chi_p&0&0\\
 \mathrm{Sq}^3(\bigl[\lfloor n_p/2\rfloor\bigr]_2)&0&\bigl[\lfloor n_2/2\rfloor\bigr]_2\smile \mathrm{d}\bigl[\lfloor n_2/2\rfloor\bigr]_2
 \end{array}
 \label{eq:pip-native-truncations}
\end{equation}
For $p=2$, Eq.~\eqref{eq:pip-native-uniform} differs from $\mathcal O_5$ of Eq.~\eqref{eq:pip_physical_d3} by a coboundary: in the Majorana part by $\mathrm{d}(n_3\smile_2n_3)$, as in Eq.~\eqref{eq:pip-maintext-parity-identification}, and in the $p+ip$ part by the coboundary of a fixed polynomial of $s_1$ and $n_2$, which also enters the stacking rule of the $p+ip$ layers in Ref.~\cite{RenFSPTAHSS}. For $p=1$, it differs from Eq.~\eqref{eq:pip-native-O4} by the coboundary
\begin{equation}
 \mathrm{d}\bigl[(([n_1]_2\smile[n_1]_2)\smile_1s_1)\smile n_1+n_2\smile_1n_2\bigr].
 \label{eq:pip-native-endpoint-shift}
\end{equation}
So in $(p+2)+1$ dimensions, the equations of the three fermionic decorations are $\mathrm{d}_{s_1}n_p=0$, Eq.~\eqref{eq:app-pip-proof-inputs} and $\mathrm{d}n_{p+2}=\mathcal O_{p+3}$.
For $p>2$, we only conjecture that the cocycles in Eq.~\eqref{eq:pip-native-uniform} are the correct ones, since they must be fixed by the physical calibration, and we do not claim a classification in all dimensions from this pattern.

\textbf{Closedness of the common formula}
\label{app:pip-native-proof}
The closedness is the same calculation as in Sec.~\ref{app:pip-parity-construction} in a general degree.
We take the coboundary of Eq.~\eqref{eq:pip-native-uniform} modulo two, using the lower equation~\eqref{eq:app-pip-proof-inputs} and Eq.~\eqref{eq:app-ca-square-boundary}.
First, the complex fermion part, the two higher cups, the Cartan cochain and the Adem cochain leave
\begin{widetext}
\begin{equation}
 \begin{aligned}
 &\mathrm{d}\Bigl[\mathrm{Sq}^2n_{p+1}+s_1\mathrm{Sq}^1n_{p+1}
 +\omega_2n_{p+1}+\mathcal X_{p+3}^\psi([n_p]_2)
 +\zeta_{2,p}(\widetilde{\omega}_2,[n_p]_2)\\
 &\qquad+(\operatorname{Sq}^2[n_p]_2)\smile_{p+1}(\widetilde{\omega}_2[n_p]_2)
 +s_1\bigl[(\operatorname{Sq}^2[n_p]_2)\smile_{p+2}(\widetilde{\omega}_2[n_p]_2)\bigr]\Bigr]\\
 &\quad=\operatorname{Sq}^3\operatorname{Sq}^1[n_p]_2
 +(\widetilde{\omega}_2\smile_1\widetilde{\omega}_2)\operatorname{Sq}^1[n_p]_2
 +s_1^2\operatorname{Sq}^2[n_p]_2+s_1^2\widetilde{\omega}_2[n_p]_2
 +s_1\operatorname{Sq}^1\operatorname{Sq}^2[n_p]_2
 +s_1\operatorname{Sq}^1(\widetilde{\omega}_2[n_p]_2).
 \end{aligned}
 \label{eq:app-pip-first-residual}
\end{equation}
Second, the last line of Eq.~\eqref{eq:pip-native-uniform} has the coboundary
\begin{equation}
 \begin{aligned}
 &\mathrm{d}\Bigl[(\widetilde{\omega}_2\smile_1\widetilde{\omega}_2+s_1\widetilde{\omega}_2)\bigl[\lfloor n_p/2\rfloor\bigr]_2
 +\bigl[(\widetilde{\omega}_2\smile_1\widetilde{\omega}_2)\smile_1s_1
 +s_1(s_1\smile_1\widetilde{\omega}_2)\bigr][n_p]_2\Bigr]\\
 &\quad=(\widetilde{\omega}_2\smile_1\widetilde{\omega}_2)\operatorname{Sq}^1[n_p]_2
 +s_1\widetilde{\omega}_2\operatorname{Sq}^1[n_p]_2
 +s_1(\widetilde{\omega}_2\smile_1\widetilde{\omega}_2)[n_p]_2
 +s_1^2\widetilde{\omega}_2[n_p]_2,
 \end{aligned}
 \label{eq:app-pip-background-residual}
\end{equation}
which is Eq.~\eqref{eq:4d-pip-background-cancellation} in degree $p$, and the background terms cancel by the Cartan formula for $\operatorname{Sq}^1(\widetilde{\omega}_2[n_p]_2)$.
Third, the remaining terms $\operatorname{Sq}^3\operatorname{Sq}^1[n_p]_2+s_1^2\operatorname{Sq}^2[n_p]_2+s_1\operatorname{Sq}^1\operatorname{Sq}^2[n_p]_2$ are canceled by the terms with the second bit, since $\mathrm{d}\bigl[\lfloor n_p/2\rfloor\bigr]_2=\operatorname{Sq}^1[n_p]_2+s_1[n_p]_2$, together with Eqs.~\eqref{eq:app-pip-cartan3} and \eqref{eq:app-pip-chi-boundary},
\begin{equation}
 \begin{aligned}
 &\mathrm{d}\Bigl[\mathrm{Sq}^3\bigl[\lfloor n_p/2\rfloor\bigr]_2
 +(\operatorname{Sq}^1[n_p]_2)\smile_{p-1}(s_1[n_p]_2)
 +\zeta^{(3)}_{1,p}(s_1,[n_p]_2)
 +s_1\bigl[[n_p]_2\smile_{p-1}(\operatorname{Sq}^1[n_p]_2)
 +\chi_p([n_p]_2)\bigr]\Bigr]\\
 &\quad=\operatorname{Sq}^3\operatorname{Sq}^1[n_p]_2
 +s_1^2\operatorname{Sq}^2[n_p]_2
 +s_1\operatorname{Sq}^1\operatorname{Sq}^2[n_p]_2.
 \end{aligned}
 \label{eq:app-pip-final-residual}
\end{equation}
\end{widetext}
The remaining term $s_1\operatorname{Sq}^2[n_p]_2$ in Eq.~\eqref{eq:pip-native-uniform} is a cocycle.
Therefore every term of the coboundary appears twice, and $\mathrm{d}\mathcal O_{p+3}=0$ modulo two.
This shows the closedness for the given cochain operations, but it does not fix a cocycle that may be added.

Finally, let us check the two low degrees.
For $p=1$, we have $\operatorname{Sq}^2[n_1]_2=\mathcal X_4^\psi=\mathrm{Sq}^3\bigl[\lfloor n_1/2\rfloor\bigr]_2=\zeta^{(3)}_{1,1}=\chi_1=0$, and the remaining terms with the integer decoration give
\begin{equation}
 [n_1]_2^2\smile(s_1[n_1]_2)+s_1\smile[n_1]_2^{\smile3}
 =\mathrm{d}\bigl[([n_1]_2^2\smile_1s_1)\smile[n_1]_2\bigr],
 \label{eq:app-pip-p1-exact-truncation}
\end{equation}
while reversing the order of the mixed higher cup adds $\mathrm{d}(n_2\smile_1n_2)$. For $p=2$, we have $\operatorname{Sq}^2[n_2]_2=[n_2]_2^2$, $\mathrm{Sq}^3\bigl[\lfloor n_2/2\rfloor\bigr]_2=\bigl[\lfloor n_2/2\rfloor\bigr]_2\smile \mathrm{d}\bigl[\lfloor n_2/2\rfloor\bigr]_2$ by Eq.~\eqref{eq:app-ca-open-top-square}, $\zeta^{(3)}_{1,2}=s_1([n_2]_2\smile_1s_1)[n_2]_2$ and $\chi_2=0$. With these substitutions and the coboundaries above, Eq.~\eqref{eq:pip-native-uniform} gives back the two formulas~\eqref{eq:pip-native-O4} and \eqref{eq:pip_physical_d3}.

\bibliography{apssamp}

\end{document}